\documentclass[letterpaper, 12pt]{article}
\def\MYTITLE{Price Elasticities in Mixed Logit Demand Models}
\def\MYKEYWORDS{discrete choice, demand, BLP, instruments, differentiated products, natural field experiments}
\usepackage{atpaper}
\usepackage{atmath}

\usepackage{array}
\usepackage{accents}

\DeclareMathOperator{\Cu}{\mathbb{K}}

\newcommand{\Rsq}{\textsc{r}^{2}}

\newcommand{\Expt}{\mathcal{E}}

\newcommand{\Covt}{\mathcal{C}}

\newcommand{\Expf}{\Exp^{f}}
\newcommand{\Varf}{\Var^{f}}

\newcommand{\Exph}{\Exp^{h}}
\newcommand{\Varh}{\Var^{h}}
\newcommand{\Covh}{\Cov^{h}}
\newcommand{\Cuh}{\Cu^{h}}

\newcommand{\hcross}{h^{\times}}
\newcommand{\Exphcross}{\Exp^{\hcross}}

\newcommand{\etabar}{\bar{\eta}}
\newcommand{\epsilonbar}{\bar{\epsilon}}
\newcommand{\etaquad}{\eta_{\textsc{q}}}
\newcommand{\epsilonquad}{\epsilon_{\textsc{q}}}
\newcommand{\etabarquad}{\bar{\eta}_{\textsc{q}}}
\newcommand{\etacross}{\eta^{\times}}

\newcommand{\epsilonbarquad}{\bar{\epsilon}_{\textsc{q}}}
\newcommand{\iotadep}{\iota^{\textsc{dep}}}
\newcommand{\iotascp}{\iota^{\textsc{scp}}}
\newcommand{\stker}{\mathcal{K}}
\newcommand{\stkerh}{\stker^{h}}
\newcommand{\hnum}{h^{\textsc{num}}}
\newcommand{\hden}{h^{\textsc{den}}}
\newcommand{\Covjsh}{\mathfrak{c}}
\newcommand{\relerr}{\textsc{err}}
\newcommand{\mc}{\textsc{mc}}
\newcommand{\upp}{\textsc{upp}}
\newcommand{\divr}{\textsc{div}}  %

\newcommand{\lhs}{\textsc{lhs}}
\newcommand{\inc}{\textsc{inc}}

\newcommand{\zbase}{\dot{z}}
\newcommand{\wald}{\textsc{wald}}

\newcommand{\iv}{\textsc{iv}}
\newcommand{\etaarc}{\breve{\eta}}
\newcommand{\ivest}{\widehat{\iv}}
\newcommand{\mlivest}{\widehat{\iv}^{\textsc{ml}}}
\newcommand{\Sigmahat}{\widehat{\Sigma}}
\newcommand{\Sigmaivhat}{\widehat{\Sigma}^{\textsc{iv}}}
\newcommand{\Sigmamlhat}{\widehat{\Sigma}^{\textsc{ml}}}

\newcommand{\coefvar}{\textsc{cv}}
\newcommand{\epsub}{\epsilon_{\textsc{ub}}}
\newcommand{\fc}[1]{\accentset{\bullet}{#1}}
\newcommand{\fs}{\textsc{fs}}

\title{\MYTITLE%
  \thanks{
    We are grateful to Linqi Zhang for sharing the list of papers used in her survey on empirical applications of discrete choice demand models.
    Matt Backus,
    Kevin Chen,
    Chris Conlon,
    Jacob Dorn,
    JP Dub\'{e},
    Jeff Gortmaker,
    Ben Handel,
    Phil Haile,
    Sukjin Han,
    Alessandro Iaria,
    Julien Monardo,
    Olivia Natan,
    Aviv Nevo,
    Ariel Pakes,
    \'{A}ureo de Paula,
    and
    Jesse Shapiro
    provided helpful comments.
    Joe Campbell made contributions to an early version of this project.
    Sheyan Lalmohammed provided outstanding research assistance.
  }
}
\author{
  \begin{tabular}{>{\centering\arraybackslash}p{4.5cm} >{\centering\arraybackslash}p{5.0cm} >{\centering\arraybackslash}p{4.5cm}}
    \normalsize Ariel Goldszmidt\footnote{Kenneth C. Griffin Department of Economics, University of Chicago.} &
    \normalsize Lancelot Henry de Frahan\footnote{Kenneth C. Griffin Department of Economics, University of Chicago.} &
    \normalsize John A. List\footnote{Kenneth C. Griffin Department of Economics, University of Chicago; NBER.} \\[10pt]
    \normalsize Magne Mogstad\footnote{Kenneth C. Griffin Department of Economics, University of Chicago; Statistics Norway; NBER.} &
    \normalsize Ian Muir\footnote{Walmart.} &
    \normalsize Alexander Torgovitsky\footnote{Kenneth C. Griffin Department of Economics, University of Chicago.} \\[10pt]
  \end{tabular}
}

\date{October 23, 2026}
\begin{document}

\pagenumbering{roman}
\maketitle
\thispagestyle{empty}

\abstract{
  \noindent
  Logit demand models with constant coefficients are known to produce stylized own-price elasticities.
  We show that commonly used random coefficient (mixed) logit models often inherit a version of this property.
  This implies that the marginal costs, markups, and merger effects produced by these models can be largely driven by functional form, rather than data.
  We apply our results to estimate the demand for toothpaste using a large-scale natural field experiment and find that commonly used mixed logit models are difficult to reconcile with nonparametric estimates.
  We discuss the consequences of our findings for empirical research.
}

\newpage
\pagenumbering{arabic}

\onehalfspacing%

\section{Introduction}%
\label{sec:intro}

Discrete choice demand models are central to empirical work in industrial organization and related fields.
While recent work has explored the possibility of using flexible nonparametric models \citep[for example,][]{berryhaile2014e, compiani2022q, tebalditorgovitskyyang2023e}, logit-based models remain by far the most widely used due to their ability to handle large numbers of products.
Since the pioneering work of \cite{berry1994trjoe} and \citet[][``BLP'']{berrylevinsohnpakes1995e}, it has become common to use mixed (random coefficient) logit models to circumvent the well-known negative implications of the standard (constant coefficient) logit model for cross-price elasticities.

In this paper, we investigate the \emph{own}-price elasticities produced by mixed logit demand models.
Standard logit models are known to produce stylized own-price elasticities that are well-approximated by linear functions of own price when the market shares for inside products are small \citep[][Section 3.2.1]{gandhinevo2021hoio}.
We show that mixed logit models with independent random coefficients often lead to own-price elasticities that are well-approximated by \emph{quadratic} functions of own price when the inside-product choice probabilities for individual consumer types are small.

This quadratic relationship is restrictive in two ways.
First, two products in the same market that have the same price will have the same own-price elasticity, regardless of differences in their other observed or unobserved characteristics.
Second, own-price elasticities vary with counterfactual price changes in a stylized quadratic manner.
Both restrictions come from the model, rather than the data.
The implication is that while common specifications of mixed logit models may help create more flexible cross-price elasticities, they still lead to own-price elasticities that are largely driven by modeling assumptions, the same as in the standard logit model.

These implications can be partially overcome by incorporating correlation between random coefficients on price and non-price characteristics.
We document that this type of correlation is rarely explicitly estimated in practice, although sometimes it arises as an unexpected by-product of incorporating demographic heterogeneity.
We show that incorporating correlation can relax the first aspect of the quadratic restriction by loosening the functional relationship between own-price elasticities and price.
However, it does not change the quadratic shape of this function.

We provide theoretical results that explain how the structure of the logit model produces this phenomenon.
The theory is based on a connection between the mixed logit model and exponential tilting.
This connection shows that own-price elasticities are approximately functions of the characteristics with random coefficients if type-specific choice probabilities are small.
An implication is that mixed logit specifications with only a random price coefficient create particularly stylized own-price elasticities.
Adding random coefficients that are independent does little to help because the exponential tilting structure together with independence creates an approximate factorization that attenuates the role of non-price characteristics in own-price elasticities.
In all cases, classical properties of exponential families imply that own-price elasticities are smooth (analytic) functions of price, making them often well-approximated by quadratic functions.
We also provide a theoretical explanation for why \emph{cross}-price elasticities behave differently and still exhibit a first-order role for both price and non-price characteristics, even with independent random coefficients.

We illustrate our theoretical findings with empirical evidence from eight applications.
This includes the original application of \cite{berrylevinsohnpakes1995e} to the demand for automobiles in the US and a more recent application by \cite{griecomurryyurukoglu2024qje} to the same topic, as well as applications to the demand for automobiles in France \citep{dhaultfoeuilledurrmeyerfevrier2019troes} and China \citep{li2018troes}.
Other applications are to liquor \citep{miraveteseimthurk2020aejm}, Medicare Advantage plans \citep{vatter2025e}, and painkillers \citep{bjornerstedtverboven2016aejae}.
We also use the synthetic cereal data created by \cite{nevo2000joe&ms}---which was modeled after \cite{nevo2001e}---to consider alternative data generating processes in which the approximations suggested by our theory perform well, as well as ones in which they start to break down.

Our findings have implications for analyses of market power, which frequently use estimated own-price elasticities as ingredients to infer marginal costs, markups, and merger effects.
We use the synthetic cereal data to show that markups largely inherit the functional form properties of the particular logit model the researcher chooses to use.
Then we consider a merger analysis styled after \cite{nevo2000joe&ms}.
We show that, within a market, the price effects of merging the ownership of two products can often be determined simply by their prices, blind to their other observed and unobserved characteristics.
Only correlated random coefficients reliably break this functional relationship.

In the final part of the paper, we assess the empirical evidence for the suitability of the mixed logit model in an application to the demand for toothpaste.
We use data from a natural field experiment that resulted when a large national US retailer randomly assigned prices in over four thousand stores.\footnote{
  \cite{campbellgoldszmidtetal2026wp} use this data to estimate continuous choice product-space demand models that involve many different product categories.
}
This data is unusual because its large scale and strong, randomly assigned price variation allow us to construct product-specific linear instrumental variable (IV) estimates with a high degree of statistical precision.
We show that these linear IV estimates have nonparametric interpretations as weighted averages of arc semi-elasticities.
We develop a directed specification test of the mixed logit model based on its ability to reproduce these nonparametrically justified weighted averages.
We find that mixed logit models in which the quadratic own-price elasticity relationship is strong cannot reproduce these weighted averages.
More surprisingly, we find that this remains true even in the flexible mixed logit specifications that have correlated random coefficients.
Our findings suggest that even when using correlated random coefficients, the mixed logit model may have insufficient flexibility to capture heterogeneity in own-price elasticities across products with similar prices.

The organization of this paper is as follows.
In Section \ref{sec:model}, we introduce notation and definitions for the class of logit models we study.
We also report the results of our survey of the specifications used in the empirical literature and review prior discussions of how mixed logit elasticities relate to those from standard logit models.
Section \ref{sec:own-elasticities} contains our main theoretical and empirical results about own-price elasticities.
Section \ref{sec:cross-elasticities} explains how these results relate to cross-price elasticities.
Section \ref{sec:implications} illustrates the implication that these results can have for analyzing market power.
Section \ref{sec:toothpaste} contains our application to toothpaste demand using data from a large national US retailer.
Section \ref{sec:conclusion} concludes with implications of our results for empirical researchers and recommendations for practice.
Proofs are in the appendices.

\section{Logit Demand Models}%
\label{sec:model}

This section contains a definition of the mixed logit model and a discussion of how it is applied in practice and described in theory.

\subsection{Model}
\label{sec:model:model}

\cite{berry1994trjoe} studied a family of discrete choice demand models with indirect utility
\begin{align}
  \label{eq:linear_utility}
  \alpha_{i}p_{jt} + \beta_{i}'r_{jt} + \gamma'c_{jt} + \xi_{jt} + \varepsilon_{ijt},
\end{align}
where $i$ indexes an individual in market $t = 1,\ldots,T$ and $j = 0,1,\ldots,J$ indexes a product.
The researcher observes the price $p_{jt}$ and non-price characteristics $(r_{jt}, c_{jt})$ associated with product $j$ in market $t$.
They do not observe $\xi_{jt}$, which collects unobserved characteristics of the product and market, including market-level demand shocks, nor do they observe the idiosyncratic preference shock $\varepsilon_{ijt}$.
Option $j = 0$ is an outside option that is normalized to have indirect utility $\varepsilon_{i0t}$ for all $i$ and $t$.

The observable characteristics of product $j$ are $(p_{jt}, r_{jt}, c_{jt})$, which we have broken up into three components: (i) price $p_{jt}$, which is the characteristic for which we want to consider elasticities; (ii) characteristics $r_{jt}$ that have random coefficients $\beta_{i}$ which can vary with $i$; and (iii) characteristics $c_{jt}$ that have non-random (constant) coefficients $\gamma$.
The distinction between $r_{jt}$ and $c_{jt}$ will be important ahead.
None of $\alpha_{i}$, $\beta_{i}$, or $\gamma$ are observed by the researcher.

The family of logit models that we consider comes from combining \eqref{eq:linear_utility} with the assumption that $\varepsilon_{ijt}$ follows a type I extreme value distribution, independently across individuals, products, and all variables in the model.
This implies the type-specific choice probabilities
\begin{align}
  \pi_{jt}(\alpha_{i}, \beta_{i})
  \equiv
  \frac{
    \exp\left(
      \alpha_{i}p_{jt} + \beta_{i}'r_{jt} + \gamma'c_{jt}
      + \xi_{jt}
    \right)
  }{
    \sum_{k=0}^{J}
    \exp\left(
      \alpha_{i}p_{kt} + \beta_{i}'r_{kt} + \gamma'c_{kt}
      + \xi_{kt}
    \right)
  }.
  \label{eq:shares-individual}
\end{align}
Integrating the type-specific choice probabilities over the distribution of preference parameters (types) creates market-level shares
\begin{align}
  s_{jt}
  \equiv
  \int \pi_{jt}(\alpha, \beta)\, dF_{t}(\alpha, \beta)
  \equiv
  \Exp[\pi_{jt}(\alpha, \beta)],
  \label{eq:shares-market}
\end{align}
where $F_{t}$ is the distribution of $(\alpha, \beta)$ in market $t$ and we use $\Exp$ to represent expectation over $(\alpha, \beta)$ while suppressing the superfluous $i$ subscripts.
We focus on market-level demand applications in which the researcher observes $s_{jt}$, but not the choices or characteristics of individual consumers.

Constructing the market-level shares \eqref{eq:shares-market} requires taking a stance on the distribution $F_{t}$ of the preference parameters $(\alpha, \beta)$.
The \emph{standard logit} model assumes that $\alpha$ and $\beta$ are both constant (deterministic) parameters within a market, in which case $r_{jt}$ is empty and all non-price characteristics enter through $c_{jt}$.
In this case the market-level shares \eqref{eq:shares-market} are the same as the type-specific choice probabilities \eqref{eq:shares-individual}.
The \emph{mixed logit} or \emph{random coefficient logit} model allows $\alpha$ and $\beta$ to be random variables, usually with the assumption that $F_{t}$ belongs to a parametric class of distributions, such as multivariate normal.
This model was proposed by \cite{berry1994trjoe} and implemented by \citet[][``BLP'']{berrylevinsohnpakes1995e}.

Our analysis is centered on within-market comparisons across products.
Whether or how $F_{t}$ varies across markets $t$ is not relevant for this analysis.
However, demographic interactions between product characteristics are a common source of cross-market variation, and how these interactions are implemented does have important implications for the within-market structure of $F_{t}$.
We return to this point in Section \ref{sec:ml-correlated}.

Our analysis is about the flexibility of the mixed logit model for \emph{given} parameter values, not about how these parameter values are determined.
In this sense, our results are not related to the discussions of identification in \cite{berryhaile2014e} or of the choice of instruments in \cite{reynaertverboven2014joe} or \cite{gandhihoude2023wp}.
Our results also apply equally well to ``micro BLP'' applications that use moments from additional data sources, as applied by \cite{petrin2002jope} and \cite{berrylevinsohnpakes2004jope}, and recently discussed by \cite{berryhaile2024e} and \cite{conlongortmaker2025joe}.
The one point of intersection is that by exploiting more or better variation, these methods can help researchers estimate more flexible mixed logit models that break out of the inflexible properties highlighted by our results.\footnote{
  \cite{mcfaddentrain2000joae} developed theoretical results which show that the mixed logit model has the potential to be quite flexible if rich specifications are used.
  This is not inconsistent with our analysis or our empirical results, which are about the specifications that researchers commonly use in practice, rather than the specifications that are theoretically possible.
}

\subsection{A survey of empirical work}
\label{sec:model:survey}

Table \ref{tab:survey} reports the results of a survey on the use of logit models of demand.
The survey covers a collection of $29$ papers assembled by \cite{zhang2026}, which were published between 2018 and 2026 in \emph{Econometrica}, \emph{Journal of Political Economy}, \emph{American Economic Review}, \emph{The Review of Economic Studies}, or \emph{The Quarterly Journal of Economics}.
We drop four papers: three that do not include price as a product characteristic and one that uses a non-standard two-stage model.
The remaining $25$ papers are classified according to whether and how they use random coefficients for their main specification and at least once in any specification in the main text or appendices.
Appendix \ref{sec:survey-details} contains more details on the sample and classification rules.

The first row of Table \ref{tab:survey} shows that logit models without random coefficients are used for the main results in a minority of papers, although they are still frequently used in comparison or supplemental specifications.
Random coefficients are used for the main results in $20$ of the $25$ papers.
Among these $20$ papers, $18$ use a random coefficient on price.
Four papers \emph{only} have a random coefficient on price, a specification which we show ahead is particularly stylized.

\tab%
{exhibits/statistics/tabular.tex}%
{tab:survey}%
{Survey of mixed logit specifications used in empirical work}%
{
  See Appendix \ref{sec:survey-details} for details.
  The survey starts with the same set of papers used by \cite{zhang2026}.
  We are grateful to Linqi Zhang for sharing these papers with us.
  The superscripts in number of products indicate how we inferred them.
  If available, we report $m$ as the per-market maximum number of products.
  If not available, we report $a$ for the per-market mean number of products, and $t$ for the total number of products across markets.
  In one case we found no usable figure, recorded as n.r.\@
}

Since \cite{berrylevinsohnpakes1999taer}, a common way to include income in a specification is to make the price coefficient $\alpha_{i} = \bar{\alpha}/\inc_{i}$, where $\inc_{i}$ is drawn from a market-level distribution of income.\footnote{
  This specification is intended to approximate one that replaces price with $\log(\inc_{i} - p_{j})$ as in \cite{berrylevinsohnpakes1995e}.
  \citet[][footnote 98]{conlongortmaker2020trjoe} discuss how the log specification can lead to ``a host of problems.''
}
For the purposes of our analysis, this is like having a random coefficient, except that the shape of the distribution is set to external data up to the estimated constant coefficient parameter $\bar{\alpha}$.

Seven of the papers in our survey use similar specifications to interact the same demographics (or joint draws of different demographics) with both the price and non-price random coefficients.
This induces a within-market correlation between the price and non-price random coefficients.
We label these specifications ``correlated only through demographics'' because they do not contain a free parameter whose role is to produce correlation; the correlation is a by-product of the estimated demographic loadings.
As we show in Section \ref{sec:ml-correlated}, this correlation can have the unexpected benefit of making own-price elasticities more flexible.\footnote{
  Of the seven papers, only \cite{bourreausunverboven2021aer} discusses the correlation induced by demographics.
  They do not discuss its implications for own-price elasticities.
}

The label ``correlated through unobservables'' means a freely estimated off-diagonal element in the covariance matrix of the random coefficients.
This is much rarer, perhaps because it is notoriously difficult to estimate.
The only such paper in our survey is \cite{crawfordshcherbakovshum2019aer}, which had two characteristics (price and quality) with a correlated bivariate normal specification for their random coefficients.

The own-price elasticity approximations we derive in Section \ref{sec:own-elasticities} rely on type-specific choice probabilities for the inside products being small in a stochastic sense.
The last column of Table \ref{tab:survey} shows the number of products for each paper, grouped by the specification used for their main results.
While the number of products is not always possible to infer from the paper and can vary across markets, the general pattern is clear: most applications use more than twenty products, and many use more than that.
With this many products, inside product shares and type-specific choice probabilities tend to be small, so that these approximations tend to be accurate.
Indeed, it is exactly this ability to scale in the number of products that makes logit-based models so attractive for discrete choice demand estimation \citep{hausmanwise1978e, train2009discrete}.

\subsection{Discussions of mixed logit elasticities}
\label{sec:model:discussions}

The mixed logit model is often described as solving the problem of stylized elasticities in the standard logit model.
For example, in discussing the own-price elasticities of the standard logit, \citet[][pp. 78--79]{gandhinevo2021hoio} write
\begin{quotation}
  \em
  Therefore, the own-price elasticities are proportional to price: the lower the price, the lower the
  elasticity (in absolute value). \ldots The key is not whether this pattern is correct or not but that it is driven completely by modeling assumptions and not informed in any meaningful way by the data.
\end{quotation}
They go on to explain that for the mixed logit model
\begin{quotation}
  \em
  Therefore, own price elasticities are not driven solely by functional form, but by the heterogeneity in the price sensitivity across consumers who purchase the various products.
\end{quotation}
Our results ahead show that in the most common mixed logit specifications at typical parameter values, the own-price elasticities are approximately quadratic in own price; the shape is still largely driven by functional form.

Textbooks often discuss cross-price elasticities while not discussing own-price elasticities.
See, for example, \citet[][Section 6.4]{train2009discrete} or \citet[][Section 3.2.3.2]{hortacsujoo2023}.
This may be a result of the emphasis placed on cross-prices in the influential papers by \cite{berry1994trjoe} and \cite{berrylevinsohnpakes1995e}.
Whatever the cause, the effect has been a lack of attention to the properties of own-price elasticities in the mixed logit model.
Our results are consistent with textbook discussions of cross-price elasticities, but show that often-unmet conditions are required for the mixed logit to produce flexible own-price elasticities.

The earliest scrutiny of mixed logit own-price elasticities that we have found is in an unpublished manuscript by \cite{davis2005wp}.
\citet[][pg. 19]{davis2005wp} expresses concern that the mixed logit model constrains ``\ldots own- and particularly cross-price elasticities in a fashion somewhat reminiscent, if not so absolutely, of \ldots'' the standard logit model.
A similar concern was expressed more recently by \citet[][pg. 138]{bjornerstedtverboven2016aejae}:
\begin{quotation}
  \em
  The price elasticities of different products are quasi-linearly increasing in prices: if product A is twice as expensive as product B, it also tends to have a price elasticity that is twice as high. This property does not only hold in the logit and nested logit model; it may also be present to some extent in the random coefficient logit model.
\end{quotation}
Davis' theoretical arguments are different from ours, relying on bounds of the own-price elasticities that he acknowledges ``appear not to be anything like tight'' (pg. 20).
Davis' Figures 1 and 3 exhibit the quadratic shape that our results show occurs quite broadly, but he does not comment on it.
More recently, \cite{birchallmohapatraverboven2024roeas} also observed this quadratic shape and did comment on it, describing it as ``U-shaped,'' but did not provide a theoretical explanation.
Our results provide this explanation, as well as an explanation for why the Box-Cox transformation suggested by \cite{birchallmohapatraverboven2024roeas} leads to a different shape but preserves the functional relationship between own-price elasticities and own prices.

A recent series of papers by \cite{miraveteseimthurk2023ijoio, miraveteseimthurk2024wp, miraveteseimthurk2025wp} has shown that mixed logit models can create a restrictive link between elasticities and the curvature of demand, depending on how they are specified.
Whereas these papers focus on the curvature of demand for a given product, our focus is on the restrictions these models impose on own-price elasticities, both within products as prices change and across products with different prices and characteristics.
Curiously, the quadratic shape predicted by our results is evident in Figure 4a of \cite{miraveteseimthurk2023a}, although the authors do not comment on it, and the figure was removed in a subsequent draft \citep{miraveteseimthurk2025wp}.

\section{Own-Price Elasticities}%
\label{sec:own-elasticities}

The own-price elasticity for product $j$ in market $t$ can be computed from \eqref{eq:shares-individual}--\eqref{eq:shares-market} to be
\begin{align}
  \epsilon^{\star}_{jt}(\bm{p}_{t}, \bm{r}_{t}, \bm{c}_{t}, \bm{\xi}_{t})
  \equiv
  \frac{\partial s_{jt}}{\partial p_{jt}}\frac{p_{jt}}{s_{jt}}
  =
  \frac{
    \Exp[\alpha p_{jt}\left(1-\pi_{jt}(\alpha, \beta)\right)\pi_{jt}(\alpha, \beta)]
  }{
    \Exp[\pi_{jt}(\alpha, \beta)]
  }
  \equiv
  p_{jt}\eta^{\star}_{jt}(\bm{p}_{t}, \bm{r}_{t}, \bm{c}_{t}, \bm{\xi}_{t}),
  \label{eq:own-price-elasticity}
\end{align}
where $\bm{p}_{t}, \bm{r}_{t}, \bm{c}_{t},$ and $\bm{\xi}_{t}$ are vectors that collect the characteristics of all products in the market---which enter through the choice probabilities $\pi_{jt}(\alpha, \beta)$---and $\eta^{\star}_{jt}$ is the corresponding own-price semi-elasticity function.\footnote{
  The following results can also be applied to elasticities with respect to characteristics other than price.
  We focus on price for concreteness and because price elasticities play a special role in the downstream purposes for which discrete choice demand models are often used (see Section \ref{sec:implications}).
}
In this section, we review the properties of \eqref{eq:own-price-elasticity} for the standard logit model before deriving new approximations to \eqref{eq:own-price-elasticity} for the mixed logit model.
The results that we derive concern elasticities within any given market $t$, rather than across markets, so we suppress the $t$ subscript for brevity.
Our derivations focus on the semi-elasticity $\eta^{\star}_{j}$.
Implications for the elasticities $\epsilon^{\star}_{j}$ follow directly from multiplying by price.\footnote{
  \label{fn:transformations}
  Price transformations $\psi(p_{j})$ are sometimes used in place of $p_{j}$ in \eqref{eq:linear_utility}.
  For example, \cite{li2018troes}, which is one of our applications ahead, uses $\psi(p_{j}) = \log(p_{j})$, while \cite{birchallmohapatraverboven2024roeas} use a Box-Cox transformation $\psi(p_{j}) = (p_{j}^{\lambda} - 1)/\lambda$.
  All of our results apply to such specifications with $\psi(p_{j})$ playing the role of $p_{j}$.
  Translating the results into elasticities follows by noting that
  \begin{align*}
    \check{\eta}_{j}^{\star}(\bm{p}, \bm{r}, \bm{c}, \bm{\xi})
    \equiv
    \frac{\partial s_{j}}{\partial \psi(p_{j})}
    \frac{1}{s_{j}}
    =
    \frac{\partial s_{j}}{\partial p_{j}}\frac{p_{j}}{s_{j}}
    \frac{1}{\psi'(p_{j})p_{j}}
    \equiv
    \epsilon_{j}^{\star}(\bm{p}, \bm{r}, \bm{c}, \bm{\xi})
    \frac{1}{\psi'(p_{j})p_{j}},
  \end{align*}
  where $\psi$ is assumed differentiable with $\psi'(p_{j}) \neq 0$.
  In particular, if $\check{\eta}_{j}^{\star}(\bm{p}, \bm{r}, \bm{c}, \bm{\xi})$ is well-approximated by a function of $\psi(p_{j})$, as several of our results ahead will imply, then $\epsilon^{\star}_{j}(\bm{p}, \bm{r}, \bm{c}, \bm{\xi})$ is also well-approximated by that function scaled by $\psi'(p_{j})p_{j}$.
}

\subsection{Standard logit}
\label{sec:standard-logit}

When $\alpha$ and $\beta$ are non-random, $\pi_{j}(\alpha, \beta) = s_{j}$ is also non-random and \eqref{eq:own-price-elasticity} reduces to
\begin{align}
  \epsilon^{\star}_{j}(\bm{p}, \bm{r}, \bm{c}, \bm{\xi})
  \equiv
  p_{j}
  \eta^{\star}_{j}(\bm{p}, \bm{r}, \bm{c}, \bm{\xi})
  =
  p_{j}\left(
    \alpha
    -
    \alpha s_{j}
  \right)
  \approx
  p_{j}\alpha
  \qquad
  \text{if $s_{j} \approx 0$.}
  \label{eq:standard-logit-op}
\end{align}
\citet[][pp. 88--90]{gandhinevo2021hoio} highlight the approximation in \eqref{eq:standard-logit-op}, which holds when the share of product $j$ is small, so that $s_{j} \approx 0$.
They argue that \eqref{eq:standard-logit-op} reveals an unattractive property of the logit model.
Their argument has two components.
First, if $\alpha$ has the expected negative sign, then \eqref{eq:standard-logit-op} implies that higher-priced products are more elastic, an implication which may or may not be true depending on the context.
Second, \eqref{eq:standard-logit-op} is only a function of the price of product $j$.
It does not depend on other characteristics of product $j$ nor on the characteristics of other products $k$ in the market.

The second property is particularly unattractive for demand analysis with differentiated products.
Suppose that a breakfast cereal market includes Post Raisin Bran, Kellogg's Raisin Bran, and Lucky Charms, all with small market shares so that \eqref{eq:standard-logit-op} is an accurate approximation.
Suppose that all three products sell for the same price.
Then \eqref{eq:standard-logit-op} implies that Post Raisin Bran has the same own-price elasticity as Lucky Charms, even though it has a close competitor in Kellogg's Raisin Bran with other similar observed non-price characteristics.

\subsection{The anatomy of mixed logit elasticities}
\label{sec:mixed-logit-anatomy}

It is more difficult to interpret \eqref{eq:own-price-elasticity} in a mixed logit model because $\alpha$ and $\beta$ are random.
The following proposition shows that the semi-elasticity in \eqref{eq:own-price-elasticity} turns out to have a structure that is similar to \eqref{eq:standard-logit-op}.
\begin{proposition}
  \label{prop:ml-deterministic-function}
  Own-price semi-elasticities in the mixed logit model satisfy
  \begin{align*}
    \eta^{\star}_{j}(\bm{p}, \bm{r}, \bm{c}, \bm{\xi})
    =
    \eta(p_{j}, r_{j})
    +
    \iotascp_{j}
    \qquad
    \text{where}
    \qquad
    \iotascp_{j}
    \equiv
    -\Exp\left[
      \alpha
      \frac{
        \pi_{j}(\alpha, \beta)^{2}
      }{
        \Exp[\pi_{j}(\alpha, \beta)]
      }
    \right],
  \end{align*}
  and $\eta(p_{j}, r_{j})$ is a function that only depends on $(p_{j}, r_{j})$ for any given market.
\end{proposition}

Proposition \ref{prop:ml-deterministic-function} follows from decomposing \eqref{eq:own-price-elasticity} into two weighted averages:
\begin{align}
  \eta^{\star}_{j}(\bm{p}, \bm{r}, \bm{c}, \bm{\xi})
  =
  \overbrace{
    \Exp\Bigg[
      \alpha
      \underbrace{
        \frac{\pi_{j}(\alpha, \beta)}{\Exp[\pi_{j}(\alpha, \beta)]}
      }_{\mathclap{\text{weight}}}
    \Bigg]
  }^{\mathclap{= \eta(p_{j}, r_{j})}}
  +
  \overbrace{
    \Exp\Bigg[
      -\alpha
      \pi_{j}(\alpha, \beta)
      \underbrace{
        \frac{\pi_{j}(\alpha, \beta)}{\Exp[\pi_{j}(\alpha, \beta)]}
      }_{\mathclap{\text{weight}}}
    \Bigg]
  }^{\mathclap{\equiv \iotascp_{j}}}.
  \label{eq:own-price-elasticity-weighted-average}
\end{align}
Both terms in the decomposition are straightforward to compute.

The result of Proposition \ref{prop:ml-deterministic-function} is contained in the first term of \eqref{eq:own-price-elasticity-weighted-average}.
The proposition shows that this weighted average of $\alpha$ can be written as a function $\eta(p_{j}, r_{j})$ of the characteristics of product $j$ that have random coefficients ($p_{j}$ and $r_{j}$).
This is because weighting by the type-specific choice probabilities $\pi_{j}(\alpha, \beta)$ under their special structure \eqref{eq:shares-individual} in the logit model eliminates the influence of the characteristics $\gamma'c_{j}$ and $\xi_{j}$ that enter with non-random coefficients.
The function $\eta$ depends on the market; if we were including $t$ subscripts explicitly it would be $\eta_{t}$.
However, within a market, $\eta(p_{j}, r_{j})$ depends solely on the characteristics of product $j$ that have random coefficients: $\eta$ is not a function of the characteristics of other products, nor is it a function of the constant-coefficient characteristics $c_{j}$ and $\xi_{j}$ for product $j$.

The second term of \eqref{eq:own-price-elasticity-weighted-average} is a quantity we simply define to be $\iotascp_{j}$ for shorthand, where the acronym stands for ``small choice probabilities.''
This term generalizes the small-share remainder $\alpha s_{j}$ from the standard logit approximation \eqref{eq:standard-logit-op}.
It is small when the distribution of the type-specific choice probabilities $\pi_{j}(\alpha, \beta)$ is concentrated towards zero.
In the following, we describe an approximation that treats $\iotascp_{j}$ as negligible as a \emph{small-$\pi$ approximation}.
When a small-$\pi$ approximation is accurate, the properties of the own-price elasticities are driven by the first term, $\eta(p_{j}, r_{j})$.

\subsection{Small-$\pi$ approximation}
\label{sec:small-pi}

For a small-$\pi$ approximation to be accurate, the market share of product $j$ needs to be small, the same as in the small-share approximation to the standard logit \eqref{eq:standard-logit-op}.
However, this is not sufficient, because $\iotascp_{j}$ can be large even when the market share $s_{j} \equiv \Exp[\pi_{j}(\alpha, \beta)]$ of product $j$ is small.
This could happen if there is a large enough mass of certain types (realizations of $\alpha, \beta$) that are strongly attracted to product $j$.\footnote{
  We thank Phil Haile for a useful discussion on this point.
}

Whether the small-$\pi$ approximation works well in practice is an empirical question that researchers can easily assess by simply computing $\iotascp_{j}$ at their estimated parameter values.
We quantify the small-$\pi$ approximation in Proposition \ref{prop:ml-deterministic-function} through the relative error:
\begin{align}
  \relerr_{j}(\eta)
  \equiv
  \frac{
    \absSmall{\eta(p_{j}, r_{j}) - \eta^{\star}_{j}(\bm{p},\bm{r},\bm{c},\bm{\xi})}
  }{
    \absSmall{\eta^{\star}_{j}(\bm{p},\bm{r},\bm{c},\bm{\xi})}
  }
  \times
  100\%.
  \label{eq:rel-err}
\end{align}
Note that the relative error is the same for both the semi-elasticity approximation $\eta(p_{j}, r_{j})$ and the implied elasticity approximation $\epsilon(p_{j}, r_{j}) \equiv p_{j}\eta(p_{j}, r_{j})$.

Table \ref{tab:relerror-pooled} reports the distribution of relative error for the mixed logit specifications used in eight applications: the classic \cite{berrylevinsohnpakes1995e} application to the US automobile market, a more recent application to US automobiles by \cite{griecomurryyurukoglu2024qje}, applications to the Chinese and French automobile markets by \cite{li2018troes} and \cite{dhaultfoeuilledurrmeyerfevrier2019troes}, an application to the demand for liquor in Pennsylvania by \cite{miraveteseimthurk2020aejm}, to Medicare Advantage by \cite{vatter2025e}, and to the Swedish painkillers market by \cite{bjornerstedtverboven2016aejae}.
We also report results from a cereal application based on the widely used synthetic cereal data \citep{nevo2000joe&ms, conlongortmaker2020trjoe}, which is modeled after the application in \cite{nevo2001e}.
The subrows for cereal are modifications to the baseline cereal specification, which we use to illustrate features of the theory developed ahead.
Appendix \ref{sec:dataapp} contains details on the data and specifications for each application.\footnote{
  Roughly half of our applications are to automobiles, similar to the proportion of automobile applications in a recent survey in \citet[][Table 1]{conlongortmaker2025joe}.
  As \citet[][pg. 918]{grigolonverboven2014roeas} note, a large amount of the discrete choice demand literature has focused on automobiles, both before and after \cite{berrylevinsohnpakes1995e}.
}

\tab%
{exhibits/tables/relerror_main.tex}%
{tab:relerror-pooled}%
{Relative error of semi-elasticity approximations}%
{
  The relative error is defined in \eqref{eq:rel-err}.
  The first two sets of columns report percentiles of relative error pooled over both products and markets.
  The second two sets of columns report percentiles over markets of their average relative error across products.
  The relative error for $\etabar$, defined in Proposition \ref{prop:ml-structure-of-error}, is not shown for France autos and cereal ``price only'' because they only have a random coefficient on price, making $\etabar = \eta$, and it is not shown for painkillers because it has a homogeneous price coefficient $\bar{\alpha}$, so that $\eta(p_{j}, r_{j}) = \bar{\alpha}$.
  See Appendix \ref{sec:dataapp} for details on each dataset and the specification of the mixed logit.
  Subrows for cereal show modifications to the baseline specification discussed in the main text.
}
The columns headed $\relerr(\eta)$ summarize the distribution of relative error from the small-$\pi$ approximation.
The median relative error pooled across products and markets is less than 3\% across all eight applications.
The 90th percentile is no more than 6.1\% in five of the applications and no more than 14.2\% in seven of the applications.
A similar picture emerges if we instead average relative error within a market, then consider the distribution of the product-average across markets.

Taken as a whole, Table \ref{tab:relerror-pooled} shows that the small-$\pi$ approximation is highly accurate for all but perhaps one of our eight applications.
This one outlier application is painkillers, for which the 90th percentile of errors is large, at 40.3\%.
As we discuss in Appendix \ref{sec:painkillers}, the painkillers application is an unusual one with a constant $\alpha$ and random $\beta$.
It turns out to nicely demonstrate the differences between a small-share and small-$\pi$ approximation.
However, it is not the typical case.
The typical case---at least in our collection of applications---is given by the other seven applications where the small-$\pi$ approximation is very accurate.
In these applications, own-price semi-elasticities are primarily driven by the function $\eta(p_{j}, r_{j})$.
We analyze the properties of this function in the following sections under the premise that the small-$\pi$ approximation is accurate.

\subsection{Random coefficient only on price}
\label{sec:price-only}

One immediate implication of Proposition \ref{prop:ml-deterministic-function} is that if price is the only characteristic with a random coefficient, then the own-price elasticities produced by the mixed logit model will be functions of $p_{j}$, the same as in the standard logit model.
The France autos application reported in the fourth row of Table \ref{tab:relerror-pooled} uses such a price-only specification.
The 90th percentile of pooled relative error in this application is only 2.3\%, implying that own-price elasticities are almost perfectly captured by $\epsilon(p_{j},r_{j}) = p_{j}\eta(p_{j}, r_{j})$, which is only a function of $p_{j}$, because $r_{j}$ is null.
Figure \ref{fig:france-nine-cell} shows that the resulting relationship between own-price elasticity and own price is highly stylized.
The specification used in the France autos application falls victim to the same critique that \cite{gandhinevo2021hoio} level at the own-price elasticities of the standard logit model.

Figure \ref{fig:cereal-price-only} illustrates these points with the cereal specification modified to only have a random price coefficient.
The figure shows three markets chosen by their average relative error.
Each dot is the own-price elasticity $\epsilon^{\star}_{j}(\bm{p}, \bm{c}, \bm{\xi})$ produced by the mixed logit model with $r_{j}$ null, while the line is the small-$\pi$ approximation $\epsilon(p_{j}) \equiv p_{j}\eta(p_{j})$ from Proposition \ref{prop:ml-deterministic-function}.
The crosses are own-price elasticities from the comparable standard logit model together with their small-share approximation \eqref{eq:standard-logit-op}.
The standard logit and mixed logit produce own-price elasticities that are much different for all three markets.
Yet in all three markets the own-price elasticities are quite nearly a function of own price.
The few products that deviate from the function are those with unusually large market shares; the two outliers in the 90th percentile market have market shares of 16\% and 10\%.
Both the small-share logit and small-$\pi$ mixed logit approximations work less well for these two products, even while they continue to work well for the rest of the products, which have smaller market shares.

\fig{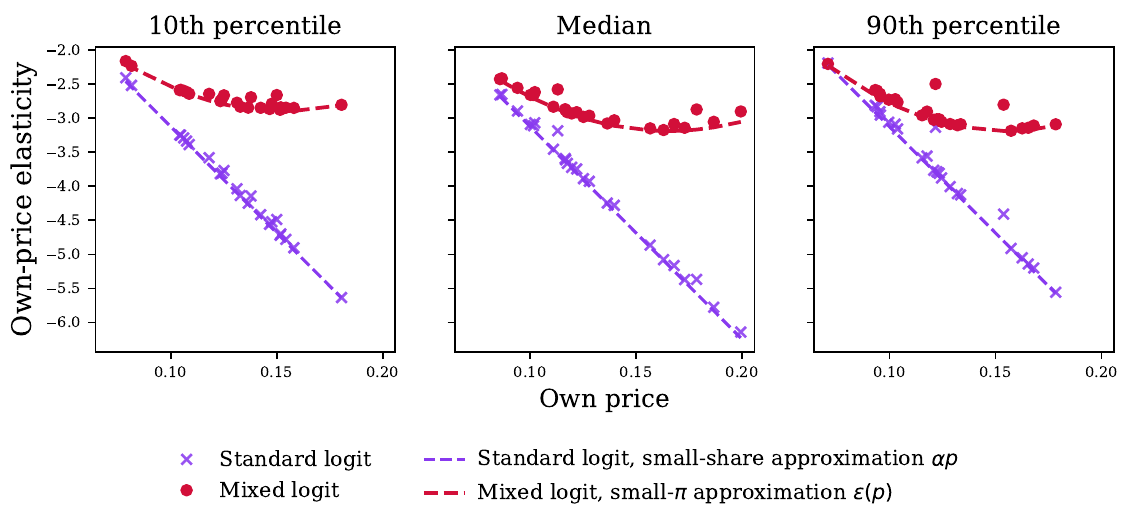}%
{fig:cereal-price-only}%
{Own-price elasticities when only price has a random coefficient}%
{%
  This specification corresponds to the ``Price only'' row in Table \ref{tab:relerror-pooled} for the cereal application, in which the mixed logit only has a normally distributed random coefficient on price.
  The figure shows the elasticities and small-$\pi$ approximations for markets with the 10th, 50th, and 90th percentile of average (across products) relative error of the small-$\pi$ approximation.
}

\subsection{Independent random coefficients}%
\label{sec:ml-independent}

Most applications of mixed logit models also include non-price characteristics with random coefficients.
The next proposition characterizes how this affects the own-price semi-elasticities under the small-$\pi$ approximation.

\begin{proposition}%
  \label{prop:ml-structure-of-error}
  Let $\bar{r}$ be a focal non-price characteristic vector that does not vary by product.\footnote{
    The result is true for any choice of $\bar{r}$.
    All of our analysis is within market, so $\bar{r}$ can be chosen separately for each market.
    In the following results, we always choose $\bar{r}$ to provide the best fit in terms of relative error for each market and each approximation.
    Taking $\bar{r}$ to be the simple average non-price characteristic vector in each market produces qualitatively similar conclusions.
  }
  Let $\etabar(p_{j}) \equiv \eta(p_{j}, \bar{r})$.
  Let $r_{j}(\tau) \equiv \bar{r} + \tau(r_{j} - \bar{r})$ for $\tau \in [0,1]$.
  Then
  \begin{align*}
    \eta(p_{j}, r_{j})
    =
    \etabar(p_{j})
    +
    \iotadep_{j}
    \quad
    \text{where}
    \quad
    \iotadep_{j}
    \equiv
    \int_{0}^{1}
    (r_{j} - \bar{r})'\,
    \Covh_{p_{j}, r_{j}(\tau)}[\alpha, \beta]\, d\tau.
  \end{align*}
  Here, $\Covh_{p, r}[\alpha, \beta]$ denotes the covariance between $(\alpha, \beta)$ when they are distributed according to the density
  \begin{align}
    h_{p, r}(a,b)
    \;
    \propto
    \;
    \overbrace{\pi_{0}(a,b)}^{\mathclap{\text{outside choice probability}}}
    \underbrace{\exp(pa + r'b)f(a,b)}_{\text{exponential tilting}},
    \label{eq:tilted-density-main-text}
  \end{align}
  where $f(a,b)$ is the density of $(\alpha, \beta)$, and we use the proportional-to symbol $\propto$ to omit the normalizing constant of the density.
\end{proposition}

Proposition \ref{prop:ml-structure-of-error} shows that the dependence of $\eta(p_{j}, r_{j})$ on $r_{j}$ is tied to the covariance between $\alpha$ and $\beta$.
This is not the direct covariance of $(\alpha, \beta)$ according to their density $f$, but a covariance computed under the density $h_{p,r}$ defined in \eqref{eq:tilted-density-main-text}, which is tilted around the contribution of the characteristics $(p, r)$ with random coefficients, then weighted by the choice probability of the outside option.
Suppose that this choice probability were constant---$\pi_{0}(a,b) = \bar{\pi}_{0}$ for all $a$ and $b$---so that only the exponential tilting remains.
If $\alpha$ and $\beta$ are independent, so that $f(a,b) = f_{\alpha}(a)f_{\beta}(b)$, then
\begin{align}
  \label{eq:tilted-density-with-large-share}
  h_{p, r}(a,b)
  \propto\;
  \exp(pa)f_{\alpha}(a)
  \times
  \exp(r'b)
  f_{\beta}(b),
\end{align}
so that $\alpha$ and $\beta$ would be independent under the tilted density as well.
In this case, $\Covh_{p_{j}, r_{j}(\tau)}[\alpha, \beta]$ would be zero for all $\tau$ and Proposition \ref{prop:ml-structure-of-error} would imply that $\eta(p_{j}, r_{j}) = \etabar(p_{j})$ is only a function of $p_{j}$.

\fig{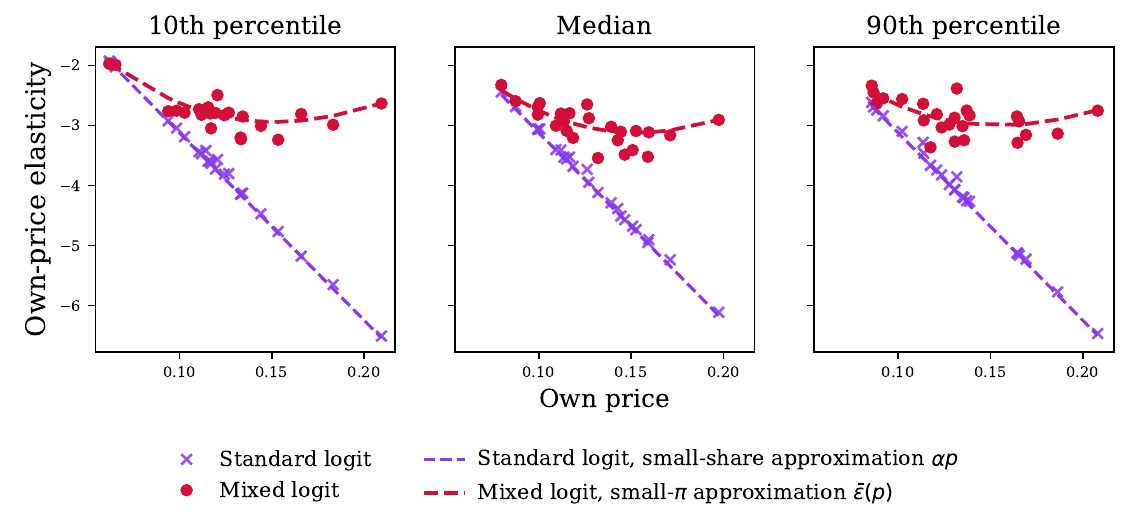}%
{fig:cereal-independent}%
{Own-price elasticities with independent random coefficients}%
{%
  This is the baseline cereal specification, which corresponds to the main ``Cereal'' row in Table \ref{tab:relerror-pooled}.
  The lines are the price-only small-$\pi$ approximation $\epsilonbar(p) \equiv p\etabar(p)$.
  Markets are chosen by the average relative error of $\epsilonbar(p)$.
  See Figure \ref{fig:cereal-price-only} for further notes.
}

The choice probability of the outside option is not constant---$\pi_{0}(a,b)$ varies across $(a,b)$---so the preceding argument does not hold exactly.
However, the intuition it carries suggests that $\iotadep_{j}$ should be small in magnitude when $\alpha$ and $\beta$ are independent or close to independent.
This intuition is strongly supported by the relative error results in Table \ref{tab:relerror-pooled}.
Comparing the columns titled $\relerr(\eta)$ and $\relerr(\etabar)$ shows the impact on relative error created when moving from the small-$\pi$ approximation $\eta(p_j, r_{j})$ in Proposition \ref{prop:ml-deterministic-function} to the small-$\pi$ and price-only approximation $\etabar(p_{j})$ in Proposition \ref{prop:ml-structure-of-error}.
The increase is small across applications.

Figure \ref{fig:cereal-independent} illustrates using the baseline cereal specification, which has independent random coefficients.
The median pooled relative error increases from 2.6\% for the small-$\pi$ approximation that removes $\iotascp_{j}$ to 4.1\% when also removing $\iotadep_{j}$.
The own-price elasticities are still tightly tracked by the function $\epsilonbar(p) \equiv p\etabar(p)$ that the intuition around \eqref{eq:tilted-density-main-text} suggests should be a good approximation.
The situation is not much different from Figure \ref{fig:cereal-price-only}, which only had a random coefficient on price.

In Appendix \ref{sec:the-useless-bound-that-made-alexs-life-unpleasant-for-a-couple-of-weeks}, we develop bounds on the magnitude of $\iotadep_{j}$ (Proposition \ref{prop:ml-independent-coefficients}).
This provides some insight about the forces that tend to make $\eta(p_{j}, r_{j}) \approx \etabar(p_{j})$ an accurate approximation when $\alpha$ and $\beta$ are independent.
The bounds are quite loose in practice, but they suggest that the approximation in Proposition \ref{prop:ml-structure-of-error} will be better if the covariance between prices and characteristics is smaller and if the variances of $\alpha$ and $\beta$ are smaller.
The variances in particular can amplify variation in $\pi_{0}(a, b)$, which could create dependence between $\alpha$ and $\beta$ under the density \eqref{eq:tilted-density-main-text}.

In Appendix \ref{sec:quantifying-variances}, we quantify the random coefficient variances by comparing the elasticities they produce to the elasticities from a comparable standard logit.
Of the eight applications, the only one that has a small variance is Medicare, which does not allow for unobserved heterogeneity in the random coefficients.
The variances that we use in all eight applications were taken directly from the authors who used them; we did not choose these parameter values ourselves.

The subrows for the cereal application illustrate how changing the variances affects the quality of the approximation.
Multiplying the variances of either $\alpha$ or $\beta$ by a factor of four leads to a degraded approximation, consistent with the above intuition.
In the case of $\alpha$, this degradation is large only when the distribution is normal, which leads to price-loving (positive $\alpha$) individuals who explode the contribution of $\exp(p_{j}\alpha)$ in \eqref{eq:tilted-density-main-text}.
Changing the distribution to log-normal restores the approximation even with a larger variance.
For $\beta$, a fourfold increase in variance would imply a setting in which consumers are mostly heterogeneous in their taste for mushy and sugary cereals, rather than price.
Even so, comparing the $\relerr(\eta)$ and $\relerr(\etabar)$ columns in Table \ref{tab:relerror-pooled} shows that most of the error would come from degradation of the small-$\pi$ error, $\iotascp_{j}$, rather than from dependence error, $\iotadep_{j}$.

Proposition \ref{prop:ml-structure-of-error} together with the empirical evidence shows that allowing for multiple random coefficients does not do much to change own-price elasticities if the random coefficients are assumed to be independent.
As we documented in Table \ref{tab:survey}, specifications with independent random coefficients are commonly used in practice.
The implication is that many specifications of the mixed logit model used in practice are still subject to the same critique that \cite{gandhinevo2021hoio} level at the standard logit model: own-price elasticities are effectively functions of own prices.

\subsection{Correlated random coefficients}
\label{sec:ml-correlated}

Proposition \ref{prop:ml-structure-of-error} suggests that the functional relationship between own prices and own-price elasticities can be overturned by allowing for correlation between $\alpha$ and $\beta$.
The ``Correlated'' subrow of Table \ref{tab:relerror-pooled} shows this is borne out in the cereal application, with median pooled relative error rising from 4.1\% with independent coefficients to 20.7\% with correlated coefficients.
The specification uses point estimates found in the \texttt{pyblp} tutorial by \cite{conlongortmaker2020trjoe} (see Appendix \ref{sec:dataapp:cereal}).
The associated standard errors are quite large, consistent with the folklore that estimating correlations between random coefficients can be challenging.

\fig{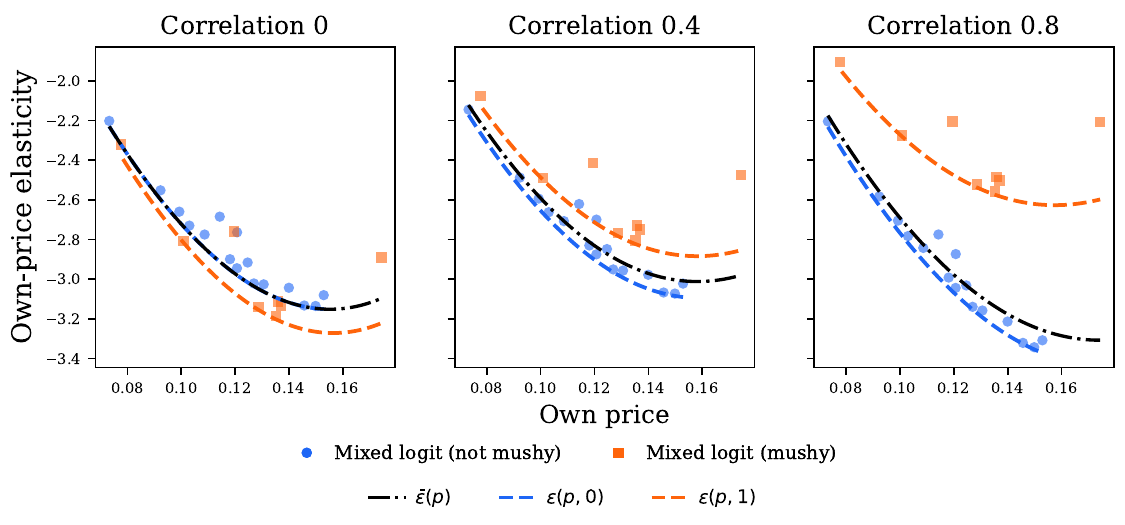}%
{fig:cereal-mushy-corr}%
{Own-price elasticities with correlated random coefficients}%
{%
  The baseline cereal specification is modified by keeping random coefficients only on price and mushy, then adjusting their correlation.
  We show results for the market that has the median average (across products) relative error of the price-only small-$\pi$ approximation when the correlation is zero.
}

Figure \ref{fig:cereal-mushy-corr} illustrates the mechanism at work through a stylized modification of the cereal specification in which the only two random coefficients are on price and mushy, which is a binary indicator.
We adjust the correlation between these two coefficients across the three panels.
When there is no correlation, a single function of own price fits all elasticities well, consistent with Proposition \ref{prop:ml-structure-of-error}.
This fit starts to degrade with a correlation of $.4$ and breaks down entirely when the correlation is $.8$.
While a single function fits poorly in the latter case, separate functions for mushy and non-mushy products continue to fit well, consistent with Proposition \ref{prop:ml-deterministic-function}.
The illustration furnishes two takeaways.
First, allowing for correlation only helps to the extent that strong correlations are estimated in the data.
Second, even when there is correlation, Proposition \ref{prop:ml-deterministic-function} implies that among products with the same or similar $r_{j}$, own-price elasticities will still be well-approximated by a function of own price.\footnote{
  Researchers sometimes place random coefficients on characteristics that are the same for all inside products but are zero for the outside option, such as a constant term \citep[for example,][]{berrylevinsohnpakes1995e, li2018troes}.
  In our notation, these characteristics would be part of $r_{j}$, but would be the same for all inside products, so would not contribute to variation in $\eta(p_{j}, r_{j})$ across $j$.
}

Three applications---US autos 1980--2018, liquor, and Medicare---use specifications with demographics entering both the price coefficient and the coefficients on non-price characteristics (other than the constant).
The demographics indirectly induce correlation between components of $\alpha$ and $\beta$.
The price-only approximation works well in all three despite the correlation.
The final row of Table \ref{tab:relerror-pooled} shows that the demographic mechanism does work to degrade the price-only approximation in a synthetic cereal specification with demographics, where the error increases substantially from $\eta(p_{j}, r_{j})$ to $\etabar(p_{j})$.
This potential benefit of including demographics appears to be unappreciated in both the empirical and theoretical literature.
The usual motivation for demographics is to lessen the role of the parametric assumptions in modeling the distribution of random coefficients; see, for example, \citet[][pg. 519]{nevo2000joe&ms} or \citet[][pg. 76]{gandhinevo2021hoio}.

\subsection{Quadratic approximation}
\label{sec:ml-quadratic}

In addition to being well-approximated by functions of own price alone, the elasticities shown in Figures \ref{fig:cereal-price-only}--\ref{fig:cereal-mushy-corr} also look like upward-opening quadratic functions.
Table \ref{tab:rsq} quantifies this phenomenon by reporting the distribution of R-squareds from the following market-level ordinary least squares (OLS) fits:
\begin{align}
  \min_{b_{0}, b_{1}, b_{2}}
  \sum_{j=1}^{J}
  \left(
    \lhs_{j}
    -
    b_{0}
    -
    b_{1}p_{j}
    -
    b_{2}p_{j}^{2}
  \right)^{2}
  \quad
  \text{for $\lhs_{j} = \epsilon^{\star}_{j}(\bm{p}, \bm{r}, \bm{c}, \bm{\xi})$ or $\lhs_{j} = \epsilonbar(p_{j})$.}
  \label{eq:r2-regression}
\end{align}
When taking $\lhs_{j}$ to be the actual mixed logit elasticity, the median R-squared is $.92$ in the US autos 1971--1990 application and even higher in most of the other applications.
In fact, the cereal specification that exhibits the clear quadratic shape shown in Figure \ref{fig:cereal-independent} actually has the \emph{lowest} R-squared among the eight applications.
Taking $\lhs_{j}= \epsilonbar(p_{j})$ to be the price-only small-$\pi$ approximation---which strips out the small-$\pi$ and dependence terms $\iotascp_{j}$ and $\iotadep_{j}$---leads to R-squareds that reflect almost perfect fit in nearly all cases.
In this section, we provide some theory that explains this phenomenon.\footnote{
  Describing this phenomenon as ``quadratic in own price'' presumes that price enters \eqref{eq:linear_utility} linearly, as it does in the majority of applications.
  If price instead enters through a transformation, the same arguments apply with the transformed price playing the role of price, so own-price elasticities remain well-approximated by functions of own price alone, although not necessarily quadratic ones; see footnote \ref{fn:transformations}.
}

\tab%
{exhibits/tables/r2.tex}%
{tab:rsq}%
{The distribution across markets of R-squareds from quadratic OLS fits}%
{
  The two sets of columns report the 90th, 50th, and 10th percentile across markets of the product-level R-squared from regression \eqref{eq:r2-regression} with the actual elasticities and the price-only small-$\pi$ approximate elasticities.
  For China autos, which is specified in log price instead of price, the price elasticity is the log price semi-elasticity, so we regress price elasticities on $1/\log(p_{j}), 1$, and $\log(p_{j})$; see footnote \ref{fn:transformations}.
  We omit $\Rsq(\epsilonbar)$ for painkillers because it has a constant $\alpha$, which mechanically creates an $\Rsq(\epsilonbar)$ of one.
}

For simplicity, we start by considering the case in which price is the only characteristic with a random coefficient, so that $r_{j}$ is null.
As part of proving Proposition \ref{prop:ml-deterministic-function}, we showed that
\begin{align}
  \eta(p_{j})
  =
  \Exph_{p_{j}}[\alpha],
  \label{eq:eta-special-case}
\end{align}
where $\Exph_{p_{j}}$ denotes expectation with respect to the density $h_{p_{j}}(a)$ defined in \eqref{eq:tilted-density-main-text}, which we previously discussed in the context of Proposition \ref{prop:ml-structure-of-error}.
The densities $h_{p}(a)$ form an exponential family indexed by $p$, a property that appears to be intimately related to the structure of the logit model (see Appendix \ref{sec:proofs-tilting}).

The density $h_{p}(a)$ differs from the original density $f(a)$ of $\alpha$ in two ways: through the exponential tilting by $\exp(a p)$ and through the weighting by the outside option $\pi_{0}(a)$.
Suppose that $\pi_{0}(a) = \bar{\pi}_{0}$ is constant---the same thought experiment we considered in \eqref{eq:tilted-density-with-large-share}---so that the outside option weighting cancels from the normalized density.
If $\alpha$ is normally distributed under $f$, then exponentially tilting it by $\exp(ap)$ retains normality but shifts the mean to $\Exph_{p}[\alpha] = \Exp[\alpha] + \Var[\alpha]p$.
The implication from \eqref{eq:eta-special-case} is that $\eta(p)$ would be linear in $p$.
Under the small-$\pi$ approximation, we would conclude from Proposition \ref{prop:ml-deterministic-function} that
\begin{align}
  \epsilon^{\star}_{j}(\bm{p}, \bm{c}, \bm{\xi})
  \equiv
  p_{j}\eta^{\star}_{j}(\bm{p}, \bm{c}, \bm{\xi})
  \approx
  p_{j}\eta(p_{j})
  =
  \Exp[\alpha]p_{j} + \Var[\alpha]p_{j}^{2},
  \label{eq:quadratic-in-intuitive-case}
\end{align}
so that own-price elasticities are quadratic in $p_{j}$.
The shape of the quadratic is upward-opening because $\Var[\alpha] > 0$.

The clean expression in \eqref{eq:quadratic-in-intuitive-case} depends on the simplifying assumptions that $\alpha$ is normal and $\pi_{0}(a)$ is approximately constant.
But the conclusion really rests on \eqref{eq:eta-special-case} together with the more general fact that $h_{p}(a)$ belongs to an exponential family, which is a consequence of the logit structure (see Appendix \ref{sec:proofs-tilting}).
A well-known property of exponential families is that their cumulants are tied together as being higher-order derivatives of a single function called the log partition function.
In our context, this property implies that
\begin{align}
  \eta(p)
  =
  \Exph_{p}[\alpha],
  \qquad
  \frac{d}{dp}\eta(p)
  =
  \Varh_{p}[\alpha],
  \qquad
  \frac{d^{2}}{dp^{2}}\eta(p)
  =
  \Exph_{p}[(\alpha - \Exph_{p}[\alpha])^{3}],
  \qquad
  \ldots
  \label{eq:deriv-eta-are-moments}
\end{align}
with the general pattern being that the $n$th derivative of $\eta$ with respect to $p$ is the $(n+1)$th cumulant of $\alpha$ under the density $h_{p}(a)$ \citep[see][Chapter 2]{brown1986}.

If $h_{p}$ is normal, then the third and higher cumulants vanish, implying that $\eta(p)$ is exactly linear and $\epsilon(p) = p\eta(p)$ is exactly quadratic, as in \eqref{eq:quadratic-in-intuitive-case}.
If $h_{p}$ is non-normal, then it could have non-zero third and higher cumulants that can generate departures from this relationship.
However, because $h_{p}$ is an exponential family, the log partition function is still an exceptionally smooth (analytic) function \citep[see, for example,][Chapter 2]{brown1986}.
As a consequence, $\eta(p)$---the first derivative of the log partition function---should be well-approximated by a low-dimensional polynomial around some central price, $\bar{p}$, as long as there is not too much price dispersion.\footnote{
  \cite{foxkimryanetal2012joe} exploited the observation that the type-specific choice probabilities are analytic to provide nonparametric identification conditions for mixed logit models.
  Our use of analyticity is related only in the sense that both are derived from the exponential structure produced by the idiosyncratic logit (type I extreme value) shocks.
  The connection to exponential tilting is not used by \cite{foxkimryanetal2012joe} and the substance of the contributions is entirely distinct; our analysis is not about identification but about the structure of the mixed logit model, regardless of how the parameters are determined.
}

We now use this reasoning to build a quadratic approximation to the function $\epsilon(p, r) = p\eta(p, r)$ in the general case with random coefficients on both price and non-price characteristics.
If $\eta$ is smooth, then $\epsilon$ will be smooth as well.
If our goal is to approximate $\epsilon$ as a quadratic built from $\eta$, then we also need to include a $p^{-1}$ term in $\eta(p, r)$ to account for a potential missing intercept.
In particular, we take our approximation of $\eta$ to be
\begin{align}
  \etaquad(p,r)
  \equiv
  \frac{\theta_{00} + \theta_{01}'(r - \bar{r})}{p}
  +
  \theta_{10} + \theta_{11}'(r - \bar{r})
  +
  \theta_{2}p,
  \label{eq:quadratic-approximation}
\end{align}
so that the implied elasticity approximation is the quadratic function
\begin{align}
  \epsilonquad(p,r)
  \equiv
  p\etaquad(p,r)
  =
  \theta_{00} + \theta_{01}'(r - \bar{r})
  +
  \theta_{10}p + \theta_{11}'(r - \bar{r})p
  +
  \theta_{2}p^{2}.
  \label{eq:quadratic-elasticity}
\end{align}
In the next proposition, we choose the coefficients $\theta_{00}, \theta_{01}, \theta_{10}, \theta_{11}$, and $\theta_{2}$ to match the level of $\eta$ and four of its derivatives at the focal characteristics $(\bar{p}, \bar{r})$.\footnote{
  Proposition \ref{prop:quadratic-approximation}, like Proposition \ref{prop:ml-structure-of-error}, holds for any product-invariant choice of focal characteristics $(\bar{p}, \bar{r})$ with $\bar{p} \neq 0$.
  We choose these optimally for each market, but setting them to their market-level means produces qualitatively similar results.
}

\begin{proposition}
  \label{prop:quadratic-approximation}
  Recall that $\Covh_{p, r}[\alpha, \beta]$ denotes the covariance operator with respect to the density $h_{p,r}$ defined in \eqref{eq:tilted-density-main-text}.
  Also define the following third-order cumulants with respect to $h_{p,r}$:
  \begin{align*}
    \Cuh_{p, r}[\alpha, \alpha, \alpha]
    &\equiv
    \Exph_{p, r}\left[
      (\alpha - \Exph_{p,r}[\alpha])^{3}
    \right] \\
    \text{and}
    \quad
    \Cuh_{p, r}[\alpha, \alpha, \beta]
    &\equiv
    \Exph_{p, r}\left[
      (\alpha - \Exph_{p,r}[\alpha])^{2}
      (\beta - \Exph_{p,r}[\beta])
    \right],
  \end{align*}
  where the latter cumulant is a vector if $\beta$ is a vector.
  Suppose that we take
  \begin{align*}
    \theta_{00} &= \tfrac{1}{2}\bar{p}^{3}\,\Cuh_{\bar{p}, \bar{r}}[\alpha, \alpha, \alpha],
    &
    \theta_{01} &= -\bar{p}^{2}\,\Cuh_{\bar{p}, \bar{r}}[\alpha, \alpha, \beta],
    \\
    \theta_{10} &= \Exph_{\bar{p}, \bar{r}}[\alpha] - \bar{p}\,\Varh_{\bar{p}, \bar{r}}[\alpha] - \bar{p}^{2}\,\Cuh_{\bar{p}, \bar{r}}[\alpha, \alpha, \alpha],
    &
    \theta_{11} &= \Covh_{\bar{p}, \bar{r}}[\alpha, \beta] + \bar{p}\,\Cuh_{\bar{p}, \bar{r}}[\alpha, \alpha, \beta],
    \\
    \text{and} \quad \theta_{2} &= \Varh_{\bar{p}, \bar{r}}[\alpha] + \tfrac{1}{2}\bar{p}\,\Cuh_{\bar{p}, \bar{r}}[\alpha, \alpha, \alpha].
    &&
  \end{align*}
  Then $\etaquad(\bar{p},\bar{r}) = \eta(\bar{p}, \bar{r})$ and
  \begin{align*}
    \frac{\partial}{\partial p}\etaquad(\bar{p}, \bar{r})
    &=
    \frac{\partial}{\partial p}\eta(\bar{p}, \bar{r}),
    &
    \frac{\partial}{\partial r_{\ell}}\etaquad(\bar{p}, \bar{r})
    &=
    \frac{\partial}{\partial r_{\ell}}\eta(\bar{p}, \bar{r})
    \quad
    \text{for $\ell = 1,\ldots,L$},
    \\
    \frac{\partial^{2}}{\partial p^{2}}\etaquad(\bar{p}, \bar{r})
    &=
    \frac{\partial^{2}}{\partial p^{2}}\eta(\bar{p}, \bar{r}),
    &
    \frac{\partial^{2}}{\partial p\, \partial r_{\ell}}\etaquad(\bar{p}, \bar{r})
    &=
    \frac{\partial^{2}}{\partial p\, \partial r_{\ell}}\eta(\bar{p}, \bar{r})
    \quad
    \text{for $\ell = 1,\ldots,L$},
  \end{align*}
  where $\ell = 1,\ldots,L$ indexes the characteristic vector $r$.
\end{proposition}

\tab%
{exhibits/tables/fit_relerror_baseline.tex}%
{tab:relerror-summary}%
{Relative error of quadratic approximations}%
{
  This table reports the market-averaged relative error for seven applications, excluding painkillers, which has a constant price coefficient.
  The columns headed $\relerr(\eta)$ are the same as in Table \ref{tab:relerror-pooled} and included for reference.
  The columns headed $\relerr(\etaquad)$ and $\relerr(\etabarquad)$ report the market-averaged relative error of the quadratic approximation in Proposition \ref{prop:quadratic-approximation} as a function of both $p_{j}$ and $r_{j}$, and as a function of only $p_{j}$ when evaluated at $r_{j} = \bar{r}$, as in \eqref{eq:price-only-quadratic}.
}

Table \ref{tab:relerror-summary} reports the market-averaged relative error of the quadratic approximation in Proposition \ref{prop:quadratic-approximation} alongside the small-$\pi$ approximation.
The two approximations provide similarly small relative errors for all applications.
While Proposition \ref{prop:ml-deterministic-function} allows for the possibility that own-price elasticities vary flexibly as a function of own price for a given product, the quality of the quadratic approximation shows that this is not true.
Even if $r_{j}$ contained a set of product indicators---a specification likely too rich to be able to estimate in practice---the quadratic approximation says that the own-price elasticity would still behave like a quadratic function in own price.
Each product would simply have a different quadratic function.

Table \ref{tab:relerror-summary} also reports the relative error of a price-only quadratic approximation that sets $r = \bar{r}$:
\begin{align}
  \etabarquad(p)
  \equiv
  \etaquad(p, \bar{r})
  =
  \frac{\theta_{00}}{p}
  +
  \theta_{10}
  +
  \theta_{2}p
  \quad \text{and}
  \quad
  \epsilonbarquad(p)
  \equiv
  \epsilonquad(p, \bar{r})
  =
  \theta_{00}
  +
  \theta_{10}p
  +
  \theta_{2}p^{2}.
  \label{eq:price-only-quadratic}
\end{align}
If $\alpha$ and $\beta$ are independent, then we expect $\etabarquad$ to be close to $\etaquad$, because the coefficients $\theta_{01}$ and $\theta_{11}$ are determined by the covariance and third cross-cumulants between $\alpha$ and $\beta$, which should be small under independence.
This prediction is borne out in Table \ref{tab:relerror-summary}, together with the consequence that $\etabarquad$ tends to be a good approximation for the true semi-elasticities when random coefficients are independent.
As an example, Figure \ref{fig:auto-semiel} shows that the price-only and quadratic price-only approximations to the semi-elasticities are nearly perfect in the US autos 1971--1990 application.
Figures \ref{fig:blp-nine-cell}--\ref{fig:cereal-nine-cell} plot approximations for the elasticities for nine markets in each of the eight applications.

Whether the quadratic approximation opens upward or downward depends on the sign of $\theta_{2}$.
This coefficient has an intuitive structure that depends on the variance and third cumulant of $\alpha$ under the tilted distribution $h_{p,r}$ at $(p,r) = (\bar{p}, \bar{r})$.
The variance of $\alpha$---a coefficient which is expected to be negative---reflects a selection effect: more expensive products are bought by less price-sensitive consumers, leading semi-elasticities to tend towards zero for higher prices.
The third cumulant reflects how this selection effect changes with prices; recall \eqref{eq:deriv-eta-are-moments}.
If $\alpha$ is symmetric, so that the third cumulant is approximately zero, then the selection effect does not change with prices, $\theta_{2} > 0$, and the quadratic is upward-opening.\footnote{
  \citet[][Section IV]{davis2005wp} noted the selection effect in mixed logit own-price elasticities, although his theoretical explanation was somewhat different from ours and was not tied to the quadratic functional form.
  He also did not recognize the role of the third cumulant that is revealed by our quadratic approximation.
  The selection effect has also been noted by \cite{nakamurazerom2010roes}, \cite{birchallmohapatraverboven2024roeas}, and \cite{headmayer2026troeas}.
}

On the other hand, if the distribution of $\alpha$ has a sufficiently strong left skew, then the third cumulant can be sufficiently negative to cause the quadratic approximation to become downward-opening.
A left skew implies from \eqref{eq:deriv-eta-are-moments} that semi-elasticities always increase towards zero as prices increase, but at a decreasing rate.
Multiplying these semi-elasticities by increasing prices produces elasticities that mechanically start to become more negative as prices increase.
If the focal price $\bar{p}$ is sufficiently large, then $\theta_{2} < 0$, producing the downward-opening quadratic shape.
Figure \ref{fig:auto-semiel} shows how this happens in the US autos 1971--1990 application, where the distribution of price sensitivity is a re-scaled version of the inverse income distribution, which is highly skewed.

\fig{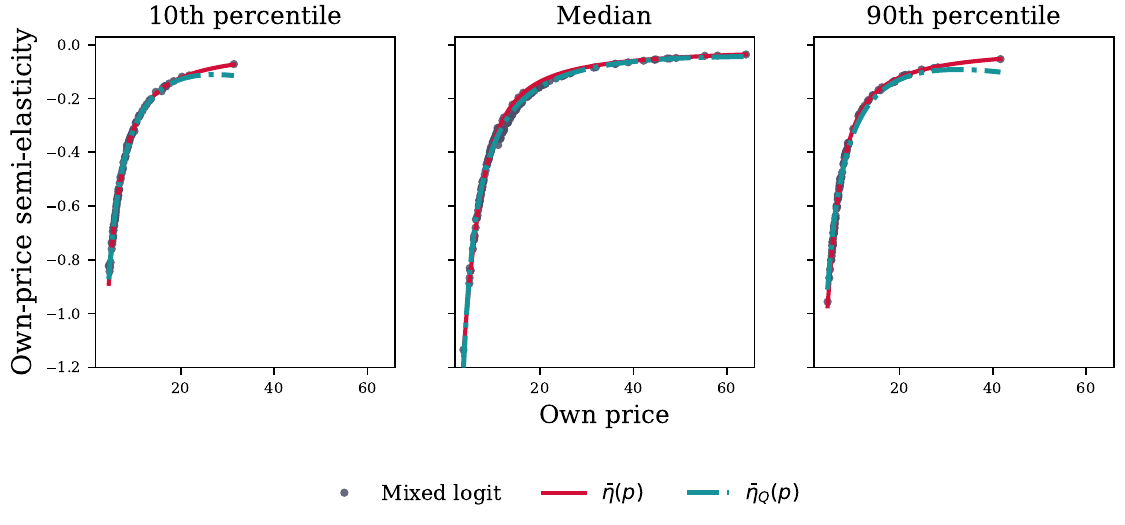}
{fig:auto-semiel}%
{Own-price semi-elasticities for US autos 1971--1990}%
{%
  The figure shows the semi-elasticities, price-only approximations, and quadratic price-only approximations for markets with the 10th, 50th, and 90th percentile of average (across products) relative error of the quadratic price-only approximation $\etabarquad$.
}

\section{Cross-Price Elasticities}%
\label{sec:cross-elasticities}

The cross-price elasticity of product $k$ with respect to product $j$ is
\begin{align}
  \epsilon^{\star}_{kj}(\bm{p}, \bm{r}, \bm{c}, \bm{\xi})
  \equiv
  \frac{\partial s_{k}}{\partial p_{j}}\frac{p_{j}}{s_{k}}
  =
  -
  \frac{
    \Exp[\alpha p_{j} \pi_{j}(\alpha, \beta) \pi_{k}(\alpha, \beta)]
  }{
    \Exp[\pi_{k}(\alpha, \beta)]
  }
  \equiv
  p_{j}\eta^{\star}_{kj}(\bm{p}, \bm{r}, \bm{c}, \bm{\xi}),
  \label{eq:cross-price}
\end{align}
where $\eta^{\star}_{kj}$ is the cross-price semi-elasticity.
The original motivation for using mixed logit in discrete choice demand modeling focused heavily on the restrictive properties of the standard logit model for cross-price elasticities; see \citet[][pg. 245]{berry1994trjoe} and \citet[][pg. 847]{berrylevinsohnpakes1995e}.
These restrictive properties can be seen in \eqref{eq:cross-price}: if $\alpha$ and $\beta$ are non-random, then $\pi_{k}(\alpha, \beta)$ cancels in the numerator and denominator, so that the cross-price elasticity of product $k$ only depends on the share and price of product $j$, but not on any characteristics of product $k$.

The next proposition modifies our analysis for own-price elasticities to shed new light on the way in which mixed logit models add more flexibility to cross-price elasticities.

\begin{proposition}
  \label{prop:cross-price}
  Cross-price semi-elasticities can be written as
  \begin{align}
    \eta^{\star}_{kj}(\bm{p}, \bm{r}, \bm{c}, \bm{\xi})
    =
    \Exp\left[
      \pi_{j}(\alpha, \beta)
      \frac{\pi_{k}(\alpha, \beta)}{\Exp[\pi_{k}(\alpha, \beta)]}
    \right]
    \etacross\left(
      \frac{p_{k} + p_{j}}{2}, \frac{r_{k} + r_{j}}{2}
    \right),
    \label{eq:cross-price-ml}
  \end{align}
  where $\etacross$ is a function that only depends on the average price and average non-price characteristics of products $k$ and $j$.
\end{proposition}

\noindent Proposition \ref{prop:cross-price} shows that cross-price elasticities share some similarities to own-price elasticities but differ in two important ways.
The similarity is in the function $\etacross$, which has similar properties to the function $\eta$ for own prices.\footnote{
  In particular, $\etacross$ varies by market, but within a market it only depends on characteristics with random coefficients.
  The same machinery that we used for own prices can be used to show that $\etacross$ is well-approximated by a quadratic function that only depends on prices---now the \emph{average} price $(p_{k} + p_{j})/2$ of the two products---if the random coefficients on prices are independent of those on other characteristics.
}
The first important difference between cross- and own-price elasticities is that \eqref{eq:cross-price-ml} is exact, not an approximation that depends on whether type-specific choice probabilities are small.
The second important difference is the scaling of $\etacross$ by the expected choice probability of product $j$ weighted by the choice probability of product $k$.

It is primarily this weighted choice probability term that gives the mixed logit model its cross-price flexibility over the standard logit model.
This term has a natural economic interpretation in terms of the primitive indirect utility \eqref{eq:linear_utility} with the idiosyncratic logit shock.
Imagine a consumer who makes two choices $y_{1}$ and $y_{2}$ based on two independent draws of logit shocks while keeping their draws of $(\alpha, \beta)$ fixed.
Then
\begin{align*}
  \Prob[y_{2} = j \vert y_{1} = k]
  =
  \frac{
    \Exp\left[
      \Prob[y_{2} = j \vert \alpha, \beta]\Prob[y_{1} = k \vert \alpha, \beta]
    \right]
  }{
    \Exp\left[
      \Prob[y_{1} = k \vert \alpha, \beta]
    \right]
  }
  =
  \Exp\left[
    \pi_{j}(\alpha, \beta)
    \frac{\pi_{k}(\alpha, \beta)}{\Exp[\pi_{k}(\alpha, \beta)]}
  \right],
\end{align*}
so that the weighted choice probability term can be interpreted as the conditional probability this consumer chooses $j$ on their second draw given that they chose $k$ on their first draw.
The mixed logit links these choices together through the random coefficients $(\alpha, \beta)$, making a consumer who chose $k$ more likely to then choose $j$ if the characteristics with random coefficients are similar for products $k$ and $j$.

The weighting by $\pi_{k}(\alpha, \beta)$ is key to this interpretation.
Its impact will persist even if $\alpha$ and $\beta$ are independent.
The following proposition approximates this impact with a small-variance argument, similar to the one that \cite{salaniewolak2022} use to motivate an approximate mixed logit estimator.
\begin{proposition}
  \label{prop:cross-price-weighted-average}
  Let $w_{j} \equiv (p_{j}, r_{j})$ and $\nu \equiv (\alpha, \beta)$.
  Denote the choice-probability-weighted average characteristic evaluated at $\Exp[\nu]$ as $\tilde{w} \equiv \sum_{m=0}^{J} \pi_{m}(\Exp[\nu])w_{m}$.
  Then
  \begin{align*}
    \frac{
      \Exp\left[
        \pi_{j}(\alpha, \beta)
        \frac{\pi_{k}(\alpha, \beta)}{\Exp[\pi_{k}(\alpha, \beta)]}
      \right]
    }{
      \Exp\left[
        \pi_{j}(\alpha, \beta)
      \right]
    }
    \approx
    1
    +
    \left(
      w_{j} - \tilde{w}
    \right)'
    \Var[\nu]
    \left(
      w_{k} - \tilde{w}
    \right),
  \end{align*}
  where the neglected terms are of third and higher order in the central moments of $\nu$.
\end{proposition}

\noindent Proposition \ref{prop:cross-price-weighted-average} shows that the first-order impact of the weighting induced by the mixed logit is to add a term that depends on the similarity of the characteristics of products $j$ and $k$.
Even if $\alpha$ and $\beta$ are independent, so that $\Var[\nu]$ is block diagonal, the differences between both price and non-price characteristics will contribute to this first-order impact.
The implication is that cross-price elasticities in commonly used mixed logit specifications can be decidedly less stylized than their standard logit counterparts, even while the own-price elasticities continue to exhibit the unattractive properties described in the previous section.

\section{Implications for Measuring Market Power}
\label{sec:implications}

The price elasticities produced by logit demand models are often combined with assumptions on firm conduct to construct measures of market power.
In this section, we illustrate the implications that our findings have for this type of analysis.

We first compute markups under the assumption that each product is owned by a different firm.
This measures the market power created by product differentiation net of potential portfolio effects \citep{nevo2001e}.
The first-order conditions for profit maximization by single-product firms competing in prices (Nash-Bertrand) imply markups of
\begin{align}
  p_{j}
  -
  \mc_{j}
  =
  \frac{-1}{\eta_{j}^{\star}(\bm{p}, \bm{r}, \bm{c}, \bm{\xi})},
  \label{eq:markups}
\end{align}
where $\mc_{j}$ is the marginal cost of firm $j$, which is assumed to be constant \citep[for example,][Section 3.1]{nevo2001e}.
The analysis in Section \ref{sec:own-elasticities} implies that variation in these markups across products in the same market will be well-approximated by a smooth function of price, $-1/\etabar(p_{j})$, when random coefficients are independent.

\fig{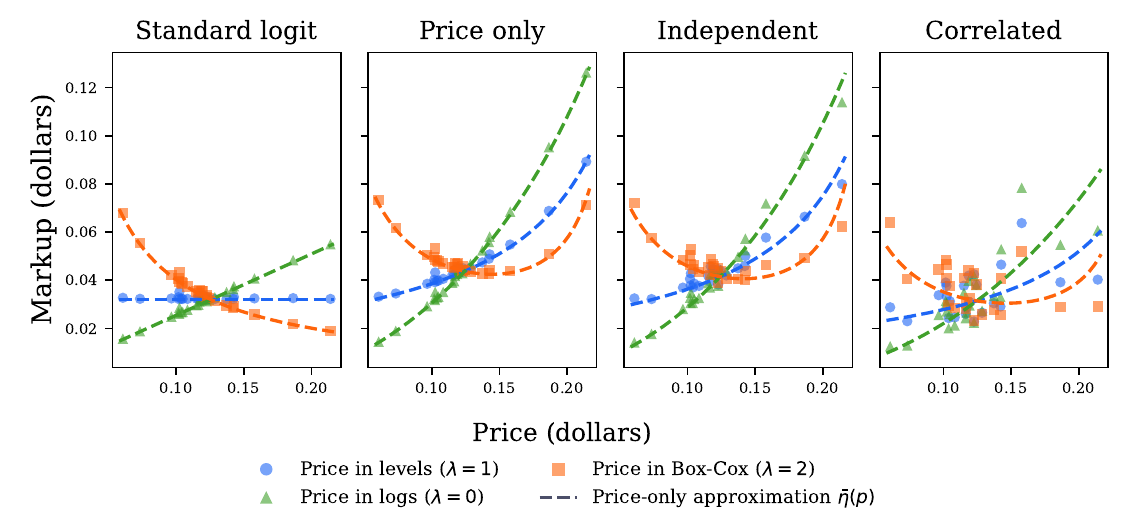}%
{fig:cereal-markups}%
{Markups in the synthetic cereal data}%
{%
  The markers show the exact markups $-1/\eta_{j}^{\star}$, while the dashed lines replace $\eta_{j}^{\star}$ by $\etabar(p)$.
  Results are shown for the market with the median (across markets) of the average relative error between the exact and approximated markups in the independent specification with price in levels.
  We keep common parameter values (such as mean price sensitivity) fixed across specifications and re-invert mean utilities for each one, so that every specification reproduces the observed prices and shares exactly.
  The Box-Cox specification of price in the utility function is $\psi_{\lambda}(p_{j}) = p^{\circ}\,[1 + ((p_{j}/p^{\circ})^{\lambda} - 1)/\lambda]$, with $\psi_{0}(p_{j}) = p^{\circ}\,[1 + \log(p_{j}/p^{\circ})]$, where $p^{\circ}$ is the average price across all products and markets; footnote \ref{fn:transformations} explains how our theory carries over to transformations like these.
  The normalization around $p^{\circ}$ sets $\psi_{\lambda}(p^{\circ}) = p^{\circ}$ and $\psi_{\lambda}'(p^{\circ}) = 1$, which keeps price sensitivity comparable across $\lambda$.
}

Figure \ref{fig:cereal-markups} illustrates this functional relationship with the synthetic cereal data.
The figure plots markups against price for a standard logit and mixed logits with only a random price coefficient, independent non-price coefficients, and correlated non-price coefficients.
For each of these four cases, prices are specified using a Box-Cox transformation parameterized by $\lambda$ for three choices: levels ($\lambda = 1$), logs ($\lambda = 0$), and a quadratic case ($\lambda = 2$).
The standard logit in levels leads to approximately constant markups, as is well-known.
Moving to logs makes the relationship increasing in price, while the quadratic specification makes it decreasing in price.
Making the coefficient on price random changes these functional forms, so that markups increase in price when specified in logs or levels, but have a U-shape in the quadratic specification.
Adding independent random coefficients on non-price characteristics does little to change this conclusion: the model, not the data, continues to determine the shape of the price-markup relationship.
It is only after including correlation that the model starts to allow different products with the same price to have substantially different markups.

\fig{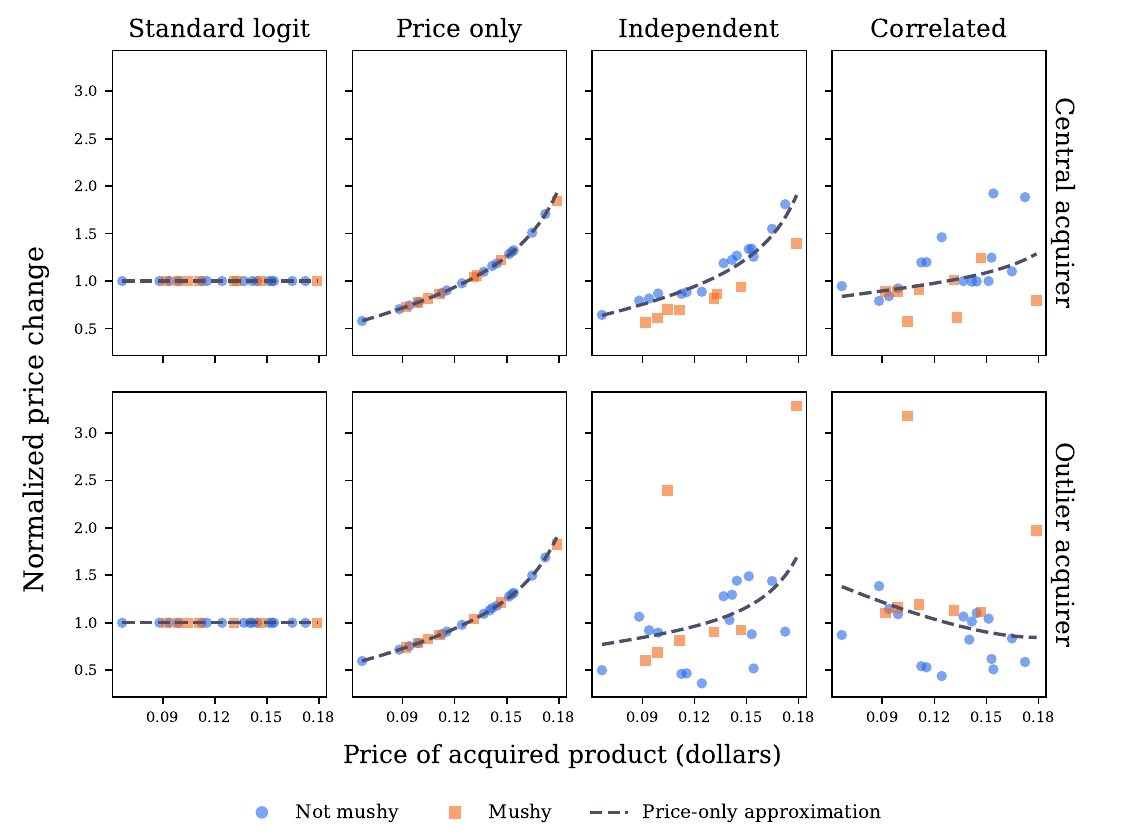}%
{fig:cereal-merger}%
{Merger price effects in the synthetic cereal data}%
{%
  Each dot is the change in price of product $j$ when acquired by the owner of product $k$, where $k$ is either a product with centrally located characteristics (top row) or a product with outlier characteristics (bottom row).
  We compute these price changes by solving the post-merger first-order conditions for all prices, starting from the pre-merger prices and holding marginal costs fixed at the values implied by \eqref{eq:markups}.
  The lines are price-only approximations to these changes formed by replacing the pass-through, markup, and cross-price terms for product $j$ in \eqref{eq:merger-approximation} with price-only approximations; see Appendix \ref{sec:merger-first-order} for more detail.
  The two acquiring products have different market shares, so to ease comparability we normalize price changes by the value of the price-only approximation at the average price in the market.
  Results are shown for a single representative market.
}

A merger simulation depends on both own- and cross-price elasticities, so the extent to which the stylized own-price elasticities of the mixed logit drive merger effects becomes more ambiguous.
Consider a simple setting in which all firms own a single product and the firm that owns product $k$ acquires product $j$.
In Appendix \ref{sec:merger-first-order}, we adapt an argument due to \cite{jaffeweyl2013aejm} to derive the following first-order approximation to the resulting price change of product $j$:
\begin{align}
  \Delta p_{j}^{(k \leftarrow j)}
  \approx
  s_{k}
  \times
  \overbrace{
    \underbrace{
      \frac{\partial p_{j}}{\partial \mc_{j}}
    }_{\mathclap{\text{pass-through}}}
    \times
    \underbrace{
      \frac{1}{\eta_{j}^{\star}}
      \times
      \frac{1}{\eta_{k}^{\star}}
    }_{\mathclap{\text{markups}}}
  }^{\mathclap{\text{own-price effects}}}
  \times
  \overbrace{
    \etacross\left(
      \frac{p_{k} + p_{j}}{2},
      \frac{r_{k} + r_{j}}{2}
    \right)
    \times
    \underbrace{
      \frac{
        \Exp\left[
          \pi_{j}(\alpha, \beta)
          \frac{\pi_{k}(\alpha, \beta)}{\Exp[\pi_{k}(\alpha, \beta)]}
        \right]
      }{
        \Exp\left[
          \pi_{j}(\alpha, \beta)
        \right]
      }
    }_{\mathclap{\text{flexibility in cross-prices}}}
  }^{\mathclap{\text{cross-price effects}}},
  \label{eq:merger-approximation}
\end{align}
where $\etacross$ is the function in Proposition \ref{prop:cross-price}.

Equation \eqref{eq:merger-approximation} separates the merger effects into own- and cross-price channels.
The own-price channel is reflected in the pass-through for product $j$ and the markups of products $j$ and $k$.
These quantities will be determined by the stylized own-price elasticities of the mixed logit.
The cross-price channel consists of the $\etacross$ function from Proposition \ref{prop:cross-price} and the weighted choice probability from Proposition \ref{prop:cross-price-weighted-average}.
The first object, $\etacross$, has properties similar to $\eta$ for the own-price elasticities, so tends to be well-approximated by a function of $p_{j}$ (keeping $k$ fixed) unless there are correlated random coefficients.
The second object is where the mixed logit gets its flexibility for cross-price elasticities even with independent random coefficients; see Proposition \ref{prop:cross-price-weighted-average}.

Figure \ref{fig:cereal-merger} compares the price effects for two acquiring products ($k$) in a representative market in the synthetic cereal data.
In the top row, the acquiring product has characteristics located towards the center of the non-price characteristic space (not mushy, medium sugar).
In the bottom row, the acquiring product has outlier characteristics (mushy, high sugar).
Proposition \ref{prop:cross-price-weighted-average} predicts that a specification with independent random coefficients on non-price characteristics will lead to price effects that are closely approximated by functions of the acquired product's price ($p_{j}$) for the centrally located product, but not for the outlier product.

The results are consistent with this prediction.
Both acquiring products have homogeneous price effects with a standard logit.
A mixed logit with a random coefficient only on price leads to price effects that are increasing functions of $p_{j}$ for either acquiring product.
Adding independent non-price coefficients does little to loosen this functional relationship for the central product in the top row, but visibly loosens it for the outlier product in the bottom row.
Allowing correlated random coefficients breaks the functional relationship for both products.

\section{The Demand for Toothpaste}%
\label{sec:toothpaste}

In this section, we apply the results of the previous sections to study the demand for toothpaste, using data from a large-scale pricing test conducted by a national US retailer.
This unique application is interesting for our purposes because it provides enough statistical power to estimate and compare flexible mixed logit specifications with product-specific linear IV models.

\subsection{The natural field experiment}
\label{sec:toothpaste:data}

Our data comes from a large US retailer that operates thousands of brick-and-mortar stores across all fifty states, selling both private-label and national-brand products across food, consumables, and general merchandise.
The retailer's economics team ran a pricing test for nine weeks in late 2022.
In the terminology of \cite{harrisonlist2004joel}, the test was a natural field experiment: an ``experiment'' in that prices were explicitly randomized, ``field'' in that it took place in the retail environment in which customers make their regular purchasing decisions, and ``natural'' in that the price changes were implemented through the retailer's regular pricing process, so customers encountered them as they would any ordinary price change.

The pricing test was run in $4{,}512$ stores across $46$ states, grouped into $2{,}236$ clusters.
Stores in the same cluster received identical prices.
Prices in the test were assigned at the level of a ``line'': a set of items, such as flavor variants of the same size and brand, that must carry the same price within a store at any point in time.
All products in a line were assigned the same price in each store.

For most lines, one-third of the clusters carrying that line were randomly assigned---independently across lines---to a low, middle, or high price point.
The middle price point was set to the modal pre-test price of the product across stores, while the low and high variants were set symmetrically around it, subject to some regulatory, cost, and other constraints; see Appendix \ref{sec:dataapp:toothpaste} for more details.
A small number of lines were randomized to sets of four or five prices with similar schemes.
Randomization was stratified by geographic region and by tercile of pre-period unit sales.
Tables \ref{tab:balance-toothpaste} and \ref{tab:balance-toothpaste-price} report balance tests that support successful randomization.
Table \ref{tab:compliance-toothpaste} shows that compliance with assigned prices was high: for the typical (median) product, 89\% of stores had an average price exactly equal to the assigned price.

The pricing test included many types of products.
We focus on toothpaste, which was chosen by the retailer's economics team at the outset of the pricing test.
Estimating the demand for toothpaste with a discrete choice model is natural because toothpaste has readily measurable product characteristics and a relatively clear market size.
We take a market $t$ to be a single store location and measure demand as aggregated over the course of the pricing test.\footnote{
  We do not take this as a legal definition of a market, and we recognize that a market may be much broader than a single store location.
}
In Appendix \ref{sec:dataapp:toothpaste}, we describe how we use the retailer's data together with census data and recommendations from the dental literature to turn quantities into market shares.
We take a product $j$ to be a single UPC\@.
We exclude travel-sized products, which are arguably a separate product category used under different circumstances, as well as a single product that bundles a toothpaste with a whitening gel.
This leads to a total of $179$ toothpaste products, of which $157$ products spread across $58$ lines were included in the pricing test.
Table \ref{tab:summary-toothpaste} reports summary statistics for these products.
We use price per ounce for $p_{jt}$ throughout.

\subsection{Mixed logit estimates}
\label{sec:toothpaste-estimates}

We estimate five logit demand models for toothpaste.
All specifications contain product and store indicators, but differ in how they incorporate random coefficients and what instruments they use.
We implement all estimates using the \texttt{pyblp} best practices \citep{conlongortmaker2020trjoe} with multiple starting values for the optimization.

Specification 1 is a standard logit.
Specification 2 puts a random coefficient only on price.
Specification 3 puts independent random coefficients on five additional non-price binary characteristics:
two brand indicators for the two largest toothpaste brands, an indicator for hydrogen peroxide, an indicator for whether the product is gel-based, and an indicator for whether the product has a flavor that is not mint.
Specification 4 adds income interactions for all characteristics.\footnote{
  We merge in publicly available data from the 2018--2022 American Community Survey (ACS) \citep{uscensusbureau2023} on the household income distribution in each store's Public Use Microdata Area (PUMA).
}
Specification 5 drops income interactions and estimates correlations between the price random coefficient and the random coefficients on all of the non-price characteristics.
We were not able to successfully estimate a specification that had both income interactions and unrestricted correlations between random coefficients or a specification that had a completely unrestricted correlation structure.

\tab[\footnotesize]%
{exhibits/toothpaste/specifications.tex}%
{tab:toothpaste-specs}%
{Parameter estimates for toothpaste mixed logit demand models}%
{
  Standard errors in parentheses.
  All specifications are estimated using \texttt{pyblp} \citep{conlongortmaker2020trjoe} by two-step GMM.
  In Specifications 3 and 4, the two brand standard deviations are estimated at or near zero, which is why their standard errors are so large.
}

Specifications 1 and 2 are estimated using the randomly assigned line prices as instruments.
In Specifications 3, 4, and 5, we also add the \cite{gandhihoude2023wp} differentiation instruments for the five non-price characteristics.
In Specification 4, we additionally interact household income with the non-price product characteristics, as in \cite{millerweinberg2017e}.

Table \ref{tab:toothpaste-specs} reports the parameter estimates from the five specifications.
All specifications have tightly estimated negative price coefficients.
The mixed logit specifications have average price coefficients that are two to three times as negative as those in the standard logit.
The standard deviations of the price coefficient in these specifications are equal to or greater in magnitude than the standard logit estimate.
Specification 3 adds random coefficients on non-price characteristics.
We estimate the standard deviations of the peroxide, gel, and non-mint coefficients to be large and significant, while the standard deviations of the two brand coefficients collapse to zero and are imprecisely estimated.
Adding interactions with income in Specification 4 leaves this pattern largely intact and produces some significant income interactions for several of the non-price characteristics, although the interaction between income and price is small and statistically insignificant.
Allowing for correlated random coefficients in Specification 5 substantially changes the estimated variances of the non-price characteristics, while introducing non-trivial and significant covariance estimates.

\fig{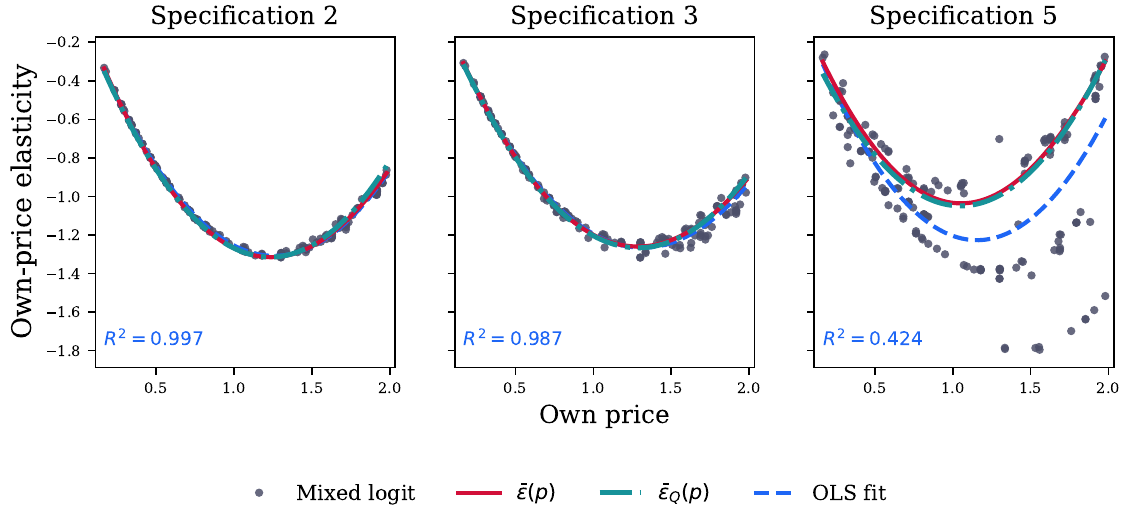}
{fig:toothpaste-elasticities}%
{Own-price elasticities for toothpaste}%
{%
  The dots show the cross-market average elasticities weighted by quantity sold, so that markets that do not carry the product receive zero weight.
  Price-only approximations, quadratic price-only approximations, and OLS quadratic fits are constructed from product-level average prices and estimated product fixed effects.
  Specification 2 only has a random price coefficient, Specification 3 has independent random coefficients on all product characteristics, and Specification 5 allows for correlated random coefficients between price and the non-price characteristics; see Table \ref{tab:toothpaste-specs} and the main text for more detail.
  The reported R-squareds are for the quadratic OLS fits.
}

Figure \ref{fig:toothpaste-elasticities} plots the own-price elasticities that come out of Specifications 2, 3, and 5, averaged across markets.
The elasticities follow a strong upward-opening quadratic shape for Specification 2, which only has a random coefficient on price.
The independent random coefficients in Specification 3 loosen the grip of the quadratic fit slightly, but not by much, especially given the large magnitude of the non-price random coefficient variances.
These two panels are strongly concordant with the theory developed in Section \ref{sec:own-elasticities}.
Specification 4 (not shown) turns out to be similar to Specification 3 because the income interaction with price is estimated to be small, leading to little correlation between the price and non-price random coefficients.
Specification 5 breaks the quadratic shape by allowing for correlated random coefficients.
Because the characteristics are binary, one can still make out the tendency towards a quadratic structure created by certain groups of similar products, consistent with Proposition \ref{prop:quadratic-approximation}.
However, the plot shows that there is no longer a strong functional relationship between own-price elasticities and own prices alone.

\subsection{Linear IV estimates}
\label{sec:toothpaste-lineariv}

The mixed logit own-price elasticities shown in Figure \ref{fig:toothpaste-elasticities} exhibit the stylized patterns described in Section \ref{sec:own-elasticities}.
This suggests that the elasticities are being driven by the functional form of the logit model, rather than by the data.
One way to determine whether this is the case is to compare the predictions of the mixed logit model to those of a less restrictive nonparametric model.
In this section, we show how linear IV estimates, when interpreted through the lens of a nonparametric model, can provide the basis for this type of comparison.

The nonparametric model defines $s_{jt}(\bm{p})$ as the market share for product $j$ that would occur at price vector $\bm{p}$ in market $t$, distinct from the actual observed market share $s_{jt}$.
We write $\log(s_{jt}/s_{0t})(\bm{p}) \equiv \log s_{jt}(\bm{p}) - \log s_{0t}(\bm{p})$ to denote the log share for product $j$ relative to the outside option.
One can view $s_{jt}(\bm{p}) \equiv \sigma(\bm{p}, \bm{r}_{t}, \bm{c}_{t}, \bm{\xi}_{t}, \bm{\zeta}_{t})$ as being an unrestricted nonparametric function $\sigma$ of the price vector $\bm{p}$ that depends on the observed and unobserved characteristics that enter the mixed logit model, as well as potentially some additional unobservables $\bm{\zeta}_{t}$.

Let $p_{jt}(z)$ denote the price that product $j$ would have in market $t$ if its line were assigned price $z$.
Then the actual price of product $j$ in market $t$ is $p_{jt} = \sum_{z} \IndicSmall{z_{\ell(j)t} = z}p_{jt}(z)$, where $z_{\ell(j)t}$ is the randomly assigned line price and $\ell(j)$ is the line that product $j$ belongs to.
Let $\bm{p}_{\ell t}(z_{\ell}^{a})$ denote the vector of prices for the products in line $\ell$---all of which are the same---if the line were assigned to price $z_{\ell}^{a}$.
There are $n_{\ell}$ values $z_{\ell}^{1},\ldots,z_{\ell}^{n_{\ell}}$ indexed in increasing order, where $n_{\ell} = 3$ for most lines, but is four or five for a few others.
Let $\bm{p}_{-\ell t}(z_{\ell}^{a})$ denote the vector of prices for products not in line $\ell$ if line $\ell$ were assigned to price $z_{\ell}^{a}$.

We maintain the following nonparametric IV assumptions.
First, price assignment is excluded from shares, an assumption already implicit in the notation $s_{jt}(\bm{p})$.
Second, price assignment for line $\ell$ does not affect the prices of other products: $\bm{p}_{-\ell t}(z_{\ell}^{a}) = \bm{p}_{-\ell t}$.
Third, price assignment is exogenous, so that $z_{\ell(j)t}$ is jointly independent of $s_{jt}(\bm{p})$ for any $\bm{p}$, $\bm{p}_{\ell(j)t}(z)$ for any $z$, and $\bm{p}_{-\ell(j) t}$.
All of these assumptions are standard and supported by the details of the pricing test.

Now consider a product-specific instrumental variables regression of $\log s_{jt} - \log s_{0t}$ onto price $p_{jt}$ and a constant, instrumenting for price with $z_{\ell(j)t}$, using data from a population of markets.
Let $\iv_{j}$ denote the population coefficient on $p_{jt}$.
In Appendix \ref{sec:lineariv-interpretation}, we show that
\begin{align}
  \iv_{j}
  =
  \Expt\left[
    \,
    \sum_{a=2}^{n_{\ell(j)}}
    \omega_{jt}^{a}
    \etaarc_{jt}^{a}
    \,
  \right],
  \label{eq:lineariv-adjacent-walds}
\end{align}
where $\Expt$ denotes expectation over markets, $\etaarc_{jt}^{a}$ are arc semi-elasticities, and $\omega_{jt}^{a}$ are weights.
The arc semi-elasticities are defined as
\begin{align*}
  \etaarc_{jt}^{a}
  \equiv
  \frac{
    \log(s_{jt}/s_{0t})\left(\bm{p}_{\ell(j)t}(z_{\ell(j)}^{a}), \bm{p}_{-\ell(j)t}\right)
    -
    \log(s_{jt}/s_{0t})\left(\bm{p}_{\ell(j)t}(z_{\ell(j)}^{a-1}), \bm{p}_{-\ell(j)t}\right)
  }{
    p_{jt}(z_{\ell(j)}^{a})
    -
    p_{jt}(z_{\ell(j)}^{a-1})
  }.
\end{align*}
Each $\etaarc_{jt}^{a}$ describes the change in the log share of product $j$ relative to the outside option when the prices in line $\ell(j)$ are shifted, normalized by that change in price---which is the same for all products in the line---while holding the prices of all products outside of that line fixed.\footnote{
  If $p_{jt}(z_{\ell(j)}^{a}) = p_{jt}(z_{\ell(j)}^{a-1})$, so that the denominator of $\etaarc_{jt}^{a}$ is zero, then the weights $\omega_{jt}^{a}$ are also zero.
  This just reflects a multiply-and-divide step that we keep implicit in the notation for simplicity---see Appendix \ref{sec:lineariv-interpretation} for details.
}
The weights are defined as
\begin{align}
  \omega_{jt}^{a}
  &=
  \frac{
    \Covt\left[
      z_{\ell(j)t}, \IndicSmall{z_{\ell(j)t} \geq z_{\ell(j)}^{a}}
    \right]
    \left(
      \Expt[p_{jt} \vert z_{\ell(j)t} = z_{\ell(j)}^{a}]
      -
      \Expt[p_{jt} \vert z_{\ell(j)t} = z_{\ell(j)}^{a - 1}]
    \right)
  }{
    \sum_{e=2}^{n_{\ell(j)}}
    \Covt\left[
      z_{\ell(j)t}, \IndicSmall{z_{\ell(j)t} \geq z_{\ell(j)}^{e}}
    \right]
    \left(
      \Expt[p_{jt} \vert z_{\ell(j)t} = z_{\ell(j)}^{e}]
      -
      \Expt[p_{jt} \vert z_{\ell(j)t} = z_{\ell(j)}^{e - 1}]
    \right)
  } \notag \\
  &\qquad
  \times
  \frac{
    \left(
      p_{jt}(z_{\ell(j)}^{a}) - p_{jt}(z_{\ell(j)}^{a-1})
    \right)
  }{
    \Expt\left[
      p_{jt}(z_{\ell(j)}^{a})
      -
      p_{jt}(z_{\ell(j)}^{a-1})
    \right]
  },
  \label{eq:lineariv-weights-def}
\end{align}
where $\Covt$ denotes covariance with respect to $\Expt$ (over markets).
The first component reflects the averaging across multiple instrument contrasts that is performed by the linear IV estimator.
The second component reflects non-compliance that occurs when $p_{jt}(z_{\ell(j)}^{a})$ is a random variable that is not deterministically equal to the assigned price $z_{\ell(j)}^{a}$.
The weights integrate to one.
They are also non-negative under the monotonicity condition that higher assigned prices do not cause lower posted prices, although we do not need this condition for our purposes.

\fig{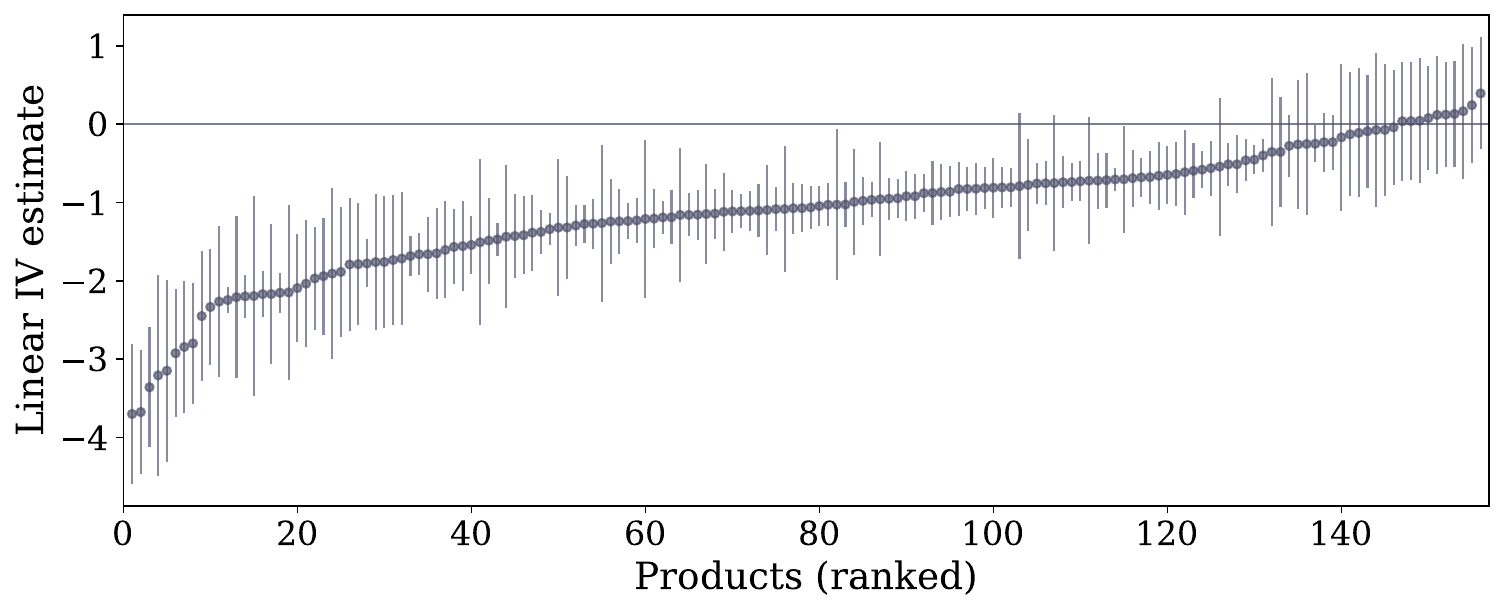}
{fig:toothpaste-lineariv}%
{Per-product linear IV estimates}%
{%
  The figure shows per-product linear IV estimates multiplied by the quantity-weighted average price across markets.
  Products are ordered by their point estimates, which are shown with 95\% confidence intervals clustered at the store cluster level.
  We only include $156$ of the $157$ products that were in the pricing test and are in our estimation sample.
  The excluded product is an imprecisely estimated outlier with a point estimate of $41.4$ and a standard error of $30.8$.
}

Figure \ref{fig:toothpaste-lineariv} shows estimates of $\iv_{j}$ for each product $j$ multiplied by the quantity-weighted average price across markets to put them on the scale of an elasticity.
The estimates are all smaller in magnitude than $4$, with the majority being in the range of roughly $-.3$ to $-1.8$ spanned by the mixed logit estimates in Figure \ref{fig:toothpaste-elasticities}.
A few are non-negative, but these estimates are not statistically different from zero.
Most of the estimates are quite precise, a consequence of the strength of the randomly assigned price instruments.

While \eqref{eq:lineariv-adjacent-walds} and \eqref{eq:lineariv-weights-def} show that interpreting these estimates of $\iv_{j}$ is difficult in general, the features of the pricing test help simplify the interpretation.
First, compliance with the assigned prices was high (Table \ref{tab:compliance-toothpaste}), which makes the second component of $\omega_{jt}^{a}$ approximately one.
Second, the assigned prices were approximately evenly spaced with equal probability, making the first component of $\omega_{jt}^{a}$ approximately equal across $a$.
Third, the magnitude difference between the assigned prices was relatively small, which would mean these arc semi-elasticities are approximately point semi-elasticities.
Taken together, these features suggest that the estimates of $\iv_{j}$ in Figure \ref{fig:toothpaste-lineariv} are approximately estimates of cross-market average elasticities of demand, evaluated at each product's typical price level.
This approximate interpretation does not play a role in what follows, but it suggests that $\iv_{j}$ can be thought of as a coarse cross-market summary of the type of elasticity a researcher might use a logit demand model to estimate.

\subsection{Comparing the linear IV and mixed logit estimates}
\label{sec:toothpaste-lineariv-vs-ml}

The interpretation of the linear IV estimand $\iv_{j}$ as the weighted average \eqref{eq:lineariv-adjacent-walds} of cross-market arc semi-elasticities only requires standard nonparametric IV assumptions.
It does not require any parametric assumptions.
In a setting with full compliance between assigned and posted prices, a correctly specified mixed logit model should be able to consistently estimate $\iv_{j}$.\footnote{
  \citet[][Section 3.1]{birchallmohapatraverboven2024roeas} make a related argument.
  They estimate product-level regressions using Hausman and BLP instruments, then compare the resulting relationship between own-price elasticities and prices to the one implied by mixed logit models.
  They interpret the regressions only as ``descriptive'' estimates of own-price elasticities and caution that they may be biased because they omit cross-price effects.
  In the pricing test, assigned prices are randomized independently across product lines, so the linear IV estimand has the interpretation in \eqref{eq:lineariv-adjacent-walds} without any restrictions on cross-price effects.
}
In Appendix \ref{sec:monte-carlo}, we confirm this reasoning in a Monte Carlo simulation that mimics the main features of our application.

Figure \ref{fig:toothpaste-arc-vs-arc} plots the linear IV estimates against the corresponding mixed logit estimates of $\iv_{j}$.
The weights in \eqref{eq:lineariv-weights-def} can be determined from the design of the pricing test under the assumption of full compliance.
For each estimated mixed logit specification, we construct the mixed logit counterpart to $\iv_{j}$ by replacing each nonparametric arc semi-elasticity $\etaarc_{jt}^{a}$ in \eqref{eq:lineariv-adjacent-walds} with the arc semi-elasticity implied by the fitted mixed logit model.
The two sets of estimates should be similar if the mixed logit model is correctly specified, as confirmed in our Monte Carlo simulations.
Instead, we find that the mixed logit estimates are only weakly correlated with the linear IV estimates.
For example, the R-squared from Specification 3, which only has independent random coefficients, is essentially zero.
Adding correlated random coefficients in Specification 5 improves the correlation somewhat, but the R-squared remains low.

In Appendix \ref{sec:overid-test}, we develop formal statistical tests of the null hypotheses that the linear IV estimands are equal to their mixed logit counterparts, accounting for sampling variation in both the linear IV estimates and the estimated mixed logit models.
The product-specific tests reject at the 5\% level for 33\% of the products in Specification 5, and for a larger share of products in the other specifications.
A joint test of equality across all products rejects at any conventional significance level for all specifications (Table \ref{tab:overid-test}).

Our interpretation of these tests rests on the assumption of full compliance.
Compliance is high in the pricing test, but not full: for the typical product, 89\% of stores posted exactly the assigned price and most deviations were only a few percent (Table \ref{tab:compliance-toothpaste}).
The structure of the linear IV estimand in \eqref{eq:lineariv-adjacent-walds} reveals two ways in which non-compliance can affect its interpretation.
First, the second component of the weights \eqref{eq:lineariv-weights-def} is random, so may not be equal to one.
Second, the arc semi-elasticities $\etaarc_{jt}^{a}$ for each instrument contrast are between posted prices rather than assigned prices.

These effects should be small in our application, especially given that compliance is so high.
If the posted prices that a store would set under each assignment (the collection of random variables $p_{jt}(z)$) are independent of the store's demand conditions, then the weights are independent of the arc semi-elasticities evaluated at the assigned prices, so that the randomness in the weights has minimal impact.
This independence is plausible in the pricing test because non-compliance appears to have been caused primarily by idiosyncratic errors in execution, with pre-planned sales or markdowns forming a small share of non-compliance.
Non-compliance still creates a potential deviation in how the arc semi-elasticities differ when comparing assigned and posted prices.
However, because non-compliance deviations are typically an order of magnitude smaller than the differences between adjacent assigned prices, it seems unlikely that deviations will lead to large differences between average assigned-price arc semi-elasticities and average posted-price arc semi-elasticities.
Non-compliance occurred for both high and low assigned prices, so the impact of these deviations may also average out to zero across stores.

The Monte Carlo simulations in Appendix \ref{sec:monte-carlo} include modifications that incorporate non-compliance at the rate observed in our application, but selected adversarially---a more severe pattern than any plausible mechanism in the pricing test.
The results remain similar: even with moderate non-compliance, a correctly specified mixed logit model is able to reproduce $\iv_{j}$, as is the linear IV estimator, but an incorrectly specified mixed logit model delivers systematically incorrect estimates.
Table \ref{tab:overid-test} shows that restricting our formal statistical test to products with higher compliance actually \emph{increases} the proportion of products for which equality is rejected in Specification 5.
As a final robustness exercise, we show in Appendix \ref{sec:bounds} that the mixed logit estimates of $\iv_{j}$ are inconsistent even with worst-case bounds that account for non-compliance in a conservative way.

\fig{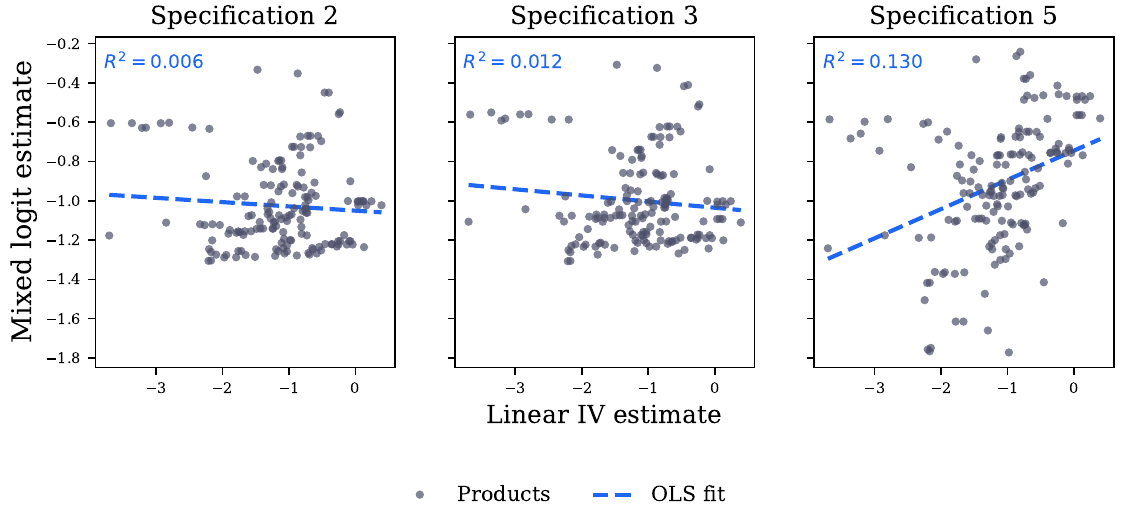}
{fig:toothpaste-arc-vs-arc}%
{Mixed logit estimates of the linear IV estimand}%
{
  Each point is a toothpaste product, plotting its linear IV estimate from Figure \ref{fig:toothpaste-lineariv} against the mixed logit estimate of the IV estimand, $\iv_{j}$, via its weighted average representation in \eqref{eq:lineariv-adjacent-walds}.
  The dashed line is an OLS fit of the mixed logit estimate on the linear IV estimate, with its R-squared shown.
  The figure covers the $157$ pricing-test products that remain in the mixed logit estimation sample, less one product that has an outlier linear IV point estimate of $41.4$ with a standard error of $30.8$.
}

\section{Takeaways for Empirical Practice}
\label{sec:conclusion}

In this paper, we showed that the own-price elasticities produced by the mixed logit model can be stylized.
When the random coefficients on price and non-price characteristics are independent, the own-price elasticities tend to be well-approximated by quadratic functions of own price.
This is not that different from the standard logit model, which tends to produce own-price elasticities that are well-approximated by linear functions of own price.
These properties imply that downstream economic quantities, such as marginal costs, markups, and merger effects, will also be stylized and driven primarily by modeling assumptions, not data.

Our results provide several takeaways for practitioners.

First, all of our analysis is easy to implement in any application that has fit a mixed logit model.
Researchers can take their fitted model and conduct the same analysis that we have done to assess the extent to which the elasticities in their model are (or are not) driven by the functional form restrictions imposed by the mixed logit model.
We recommend that researchers report summary statistics that assess these restrictions as well as plots of own-price elasticities against own prices to check for visual evidence of stylized relationships.

Second, it is important to keep in mind the essential role of the small-$\pi$ approximation in Proposition \ref{prop:ml-deterministic-function}.
In settings with large market shares---or large and highly variable type-specific choice probabilities---the small-$\pi$ approximation error $\iotascp_{j}$ in Proposition \ref{prop:ml-deterministic-function} might be substantial.
This may be particularly relevant when there are only a few products.
In these cases, mixed logit models will tend to have less stylized own-price elasticities.
However, with few products, the dimension reduction that motivates logit-based models is also less necessary, and alternative demand models are more feasible.
Mixed logit models are most attractive when there are many products, which is precisely when our results apply most strongly.

Third, a recurring theme of our findings is that mixed logits struggle to produce flexible own-price elasticities unless they allow for correlation between price and non-price random coefficients.
The most direct way to do this is by estimating off-diagonal terms of the variance-covariance matrix of random coefficients.
Our application to toothpaste demand shows that this is feasible---albeit in a data-rich environment---and produces own-price elasticities that are less stylized.
Correlation is often an implicit feature of proposals for flexibly parameterized mixed logit models, as in \cite{foxkimryanetal2011qe}, \cite{foxgandhi2016trjoe}, \cite{train2016jocm}, and \cite{nevotaogandhi2026wp}.
A simpler way to induce correlation is to include demographic interactions with price and non-price characteristics that either use the same demographics or use different demographics drawn from the joint distribution of demographics.
This motivation for including demographics does not seem to have been recognized before in the literature.

Fourth, our toothpaste application provides a case in which even a flexible mixed logit does not seem sufficiently flexible to capture heterogeneity across products in own-price elasticities.
This raises the question of whether mixed logit models may be insufficiently flexible to capture this type of heterogeneity in other contexts as well.

\startappendix

\section{Proofs for Section \ref{sec:own-elasticities}}%
\label{sec:proofs}

Appendix \ref{sec:proofs-notation} defines some notation.
Appendix \ref{sec:proofs-tilting} contains intermediate results related to exponential tilting that are used in our approximations.
Appendix \ref{sec:proofs-for-own-prices} contains the proofs of Propositions \ref{prop:ml-deterministic-function}--\ref{prop:quadratic-approximation}.

\subsection{Notation}
\label{sec:proofs-notation}

The derivations in this appendix are centered around product characteristics with random coefficients, which we sometimes group together as $w_{j} = (p_{j}, r_{j})$ with coefficients $\nu \equiv (\alpha, \beta)$ for brevity.
We write the type-specific choice probability equation \eqref{eq:shares-individual} as
\begin{align*}
  \pi_{j}(\nu)
  \equiv
  \frac{
    \exp(w_{j}'\nu + \delta_{j})
  }{
    \sum_{k=0}^{J}\exp(w_{k}'\nu + \delta_{k})
  },
  \quad
  \text{where}
  \quad
  \delta_{j} \equiv \gamma'c_{j} + \xi_{j},
\end{align*}
and we have continued to suppress the individual subscript $i$, which is captured through the random vector $\nu$, as well as the market subscript $t$, because all of our analysis in this appendix works within a single market.
The new variable $\delta_{j}$ is the sum of the characteristics with non-random coefficients, both observed $\gamma'c_{j}$ and unobserved $\xi_{j}$.
All of the random coefficient contributions are contained in $w_{j}'\nu$.
Market-level shares are (as before) given by $s_{j} \equiv \Exp[\pi_{j}(\nu)] \equiv \Exp[\pi_{j}(\alpha, \beta)]$, with the expectation taken over $\nu \equiv (\alpha, \beta)$.

\subsection{The mixed logit connection to exponential tilting}%
\label{sec:proofs-tilting}

A common object in the mixed logit model is a probability-weighted expectation like
\begin{align*}
  \Exp\left[g(\nu) \frac{\pi_{j}(\nu)}{\Exp[\pi_{j}(\nu)]}\right]
  =
  \int g(v)\frac{\pi_{j}(v)}{\Exp[\pi_{j}(\nu)]} f(v)\, dv
\end{align*}
for some function $g$, where $f(v)$ is the density of $\nu$.\footnote{
  We write $f$ as a density with respect to Lebesgue measure for simplicity, but it could be with respect to another measure as well.
}
Our analysis uses the observation that weighting $f(v)$ by $\pi_{j}(v)$ produces a member of an exponential family of densities defined as
\begin{align}
  h_{\omega}(v)
  \equiv
  h(v)\exp(\omega'v - A(\omega)),
  \label{eq:exponential-family-density}
\end{align}
where $h$ and $A$ are given by
\begin{align}
  h(v)
  &\equiv
  \frac{f(v)}{\sum_{k=0}^{J} \exp(w_{k}'v + \delta_{k})}
  =
  f(v)\pi_{0}(v) \notag \\
  \text{and}
  \quad
  A(\omega)
  &\equiv
  \log
  \int h(v)\exp(\omega'v)\, dv
  =
  \log
  \Exp[\pi_{0}(\nu)\exp(\omega'\nu)].
  \label{eq:exponential-family-components}
\end{align}
The densities $h_{\omega}(v)$ form a proper exponential family in the natural parameter $\omega$, with canonical sufficient statistic $v$, base measure $h$, and log partition function $A(\omega)$.
Both $h$ and $A$ are defined in terms of all product and market characteristics $(w_{1},\ldots,w_{J},\allowbreak \delta_{1},\ldots,\delta_{J})$, which are held fixed as we vary the natural parameter $\omega$; at $\omega = (p, r)$, $h_{\omega}$ is the density $h_{p, r}$ in \eqref{eq:tilted-density-main-text}.

The following lemma verifies this connection.

{\renewcommand{\thelemma}{PWT}%
  \begin{lemma}%
    \label{lem:share-weighted-equals-exponential}
    \textbf{(Probability-weighting is the same as tilting)}
    Let $h_{\omega}$ be the exponential family of densities defined in \eqref{eq:exponential-family-density}.
    Then
    \begin{align*}
      f(v)\frac{
        \pi_{j}(v)
      }{
        \Exp[\pi_{j}(\nu)]
      } = h_{w_{j}}(v)
      \quad
      \text{for all $v$.}
    \end{align*}
  \end{lemma}
}

\begin{proof}[Lemma \ref{lem:share-weighted-equals-exponential}]
  Write the type-specific choice probability as
  \begin{align*}
    \pi_{j}(v)
    \equiv
    \frac{
      \exp(w_{j}'v + \delta_{j})
    }{
      \sum_{k=0}^{J}\exp(w_{k}'v + \delta_{k})
    }
    =
    \exp(\delta_{j})
    \pi_{0}(v)
    \exp(w_{j}'v),
  \end{align*}
  so that
  \begin{align*}
    \Exp[\pi_{j}(\nu)]
    =
    \exp(\delta_{j})
    \Exp[\pi_{0}(\nu)\exp(w_{j}'\nu)]
    =
    \exp(\delta_{j})
    \exp(A(w_{j})).
  \end{align*}
  It follows that
  \begin{align*}
    f(v)
    \left(
      \frac{\pi_{j}(v)}{\Exp[\pi_{j}(\nu)]}
    \right)
    &=
    f(v)\pi_{0}(v)
    \exp(w_{j}'v)\exp(-A(w_{j})) \\
    &\equiv
    h(v)
    \exp(w_{j}'v - A(w_{j}))
    \equiv
    h_{w_{j}}(v),
  \end{align*}
  which was the claim.
\end{proof}

Expectations for exponential families are described by the derivative of the log partition function, $A(\omega)$.
We assume throughout that $A$ is finite on an open neighborhood of every $\omega$ at which we evaluate it.
Further derivatives of the log partition function characterize the higher-order cumulants associated with $h_{\omega}$.
The following lemma records these properties, which are well-known.
For this lemma, and throughout this appendix, we use the notation $\Exph_{\omega}$, $\Varh_{\omega}$, $\Covh_{\omega}$, and $\Cuh_{\omega}$ to denote operators when $\nu$ has density $h_{\omega}$.

{\renewcommand{\thelemma}{EFC}%
  \begin{lemma}\label{lem:exp-family-cumulants}
    \textbf{(Exponential family cumulants)}
    Let $\Exph_{\omega}$, $\Varh_{\omega}$, $\Covh_{\omega}$, and $\Cuh_{\omega}$ denote expectation, variance, covariance, and third cumulant operators when $\nu$ has density $h_{\omega}$.
    Then
    \begin{align}
      \Exph_{\omega}[\nu_{\ell}]
      &=
      \frac{\partial A(\omega)}{\partial \omega_{\ell}} \notag \\
      \Covh_{\omega}[\nu_{\ell}, \nu_{m}]
      &\equiv
      \Exph_{\omega}\left[
        (\nu_{\ell} - \Exph_{\omega}[\nu_{\ell}])
        (\nu_{m} - \Exph_{\omega}[\nu_{m}])
      \right]
      =
      \frac{\partial^{2} A(\omega)}{\partial \omega_{\ell}\partial \omega_{m}} \\
      \text{and}
      \quad
      \Cuh_{\omega}[\nu_{\ell}, \nu_{m}, \nu_{n}]
      &\equiv
      \Exph_{\omega}[
        (\nu_{\ell} - \Exph_{\omega}[\nu_{\ell}])
        (\nu_{m} - \Exph_{\omega}[\nu_{m}])
        (\nu_{n} - \Exph_{\omega}[\nu_{n}])
      ]
      =
      \frac{\partial^{3} A(\omega)}{\partial \omega_{\ell}\partial \omega_{m} \partial \omega_{n}}.
      \notag
    \end{align}
  \end{lemma}
}

\begin{proof}[Lemma \ref{lem:exp-family-cumulants}]
  These properties are well-known.
  See, for example, \citet[][Chapter 2]{brown1986}.
\end{proof}

\subsection{Proofs of Propositions \ref{prop:ml-deterministic-function}, \ref{prop:ml-structure-of-error}, and \ref{prop:quadratic-approximation}}
\label{sec:proofs-for-own-prices}

\begin{proof}[Proposition \ref{prop:ml-deterministic-function}]
  The semi-elasticity with respect to the $\ell$th characteristic can be found by differentiating and rearranging:
  \begin{align*}
    \frac{\partial s_{j}}{\partial w_{j\ell}}\frac{1}{s_{j}}
    &=
    \frac{
      \Exp[\nu_{\ell}\pi_{j}(\nu)(1-\pi_{j}(\nu))]
    }{
      \Exp[\pi_{j}(\nu)]
    } \\
    &=
    \Exp\left[
      \nu_{\ell}
      \frac{\pi_{j}(\nu)}{\Exp[\pi_{j}(\nu)]}
    \right]
    -
    \Exp\left[
      \nu_{\ell}
      \pi_{j}(\nu)
      \frac{\pi_{j}(\nu)}{\Exp[\pi_{j}(\nu)]}
    \right] \\
    &=
    \int v_{\ell}h_{w_{j}}(v)\, dv
    -
    \int v_{\ell}\pi_{j}(v)h_{w_{j}}(v)\, dv
    \equiv
    \Exph_{w_{j}}[\nu_{\ell}]
    -
    \Exph_{w_{j}}[\nu_{\ell}\pi_{j}(\nu)],
  \end{align*}
  where the second-to-last equality used Lemma \ref{lem:share-weighted-equals-exponential} with the exponential tilting connection discussed in Appendix \ref{sec:proofs-tilting}.
  Setting $\nu_{\ell} = \alpha$, we let
  \begin{align*}
    \eta(p_{j}, r_{j})
    \equiv
    \eta(w_{j})
    \equiv
    \Exph_{w_{j}}[\alpha]
    \quad
    \text{and}
    \quad
    \iotascp_{j}
    \equiv
    -\Exph_{w_{j}}[\alpha \pi_{j}(\alpha, \beta)],
  \end{align*}
  which delivers the claimed decomposition.
\end{proof}

\begin{proof}[Proposition \ref{prop:ml-structure-of-error}]
  Recall that $r_{j}(\tau) \equiv \bar{r} + \tau(r_{j} - \bar{r})$ for $\tau \in [0,1]$.
  Then the fundamental theorem of calculus gives
  \begin{align*}
    \eta(p_{j}, r_{j})
    -
    \eta(p_{j}, \bar{r})
    =
    \int_{0}^{1}
    \frac{d}{d\tau}
    \eta(p_{j}, r_{j}(\tau))\, d\tau
    =
    \int_{0}^{1}
    (r_{j} - \bar{r})'
    \nabla_{r}
    \eta(p_{j}, r_{j}(\tau))\, d\tau,
  \end{align*}
  where $\nabla_{r} \eta(p_{j}, r_{j}(\tau))$ is the vector of derivatives of $\eta$ with respect to the components of $r_{j}$, all evaluated at $(p_{j}, r_{j}(\tau))$.
  The result follows by applying Lemma \ref{lem:exp-family-cumulants} with $\omega = (p, r)$ and $\nu = (\alpha, \beta)$, which shows that
  \begin{align*}
    \frac{\partial}{\partial r_{\ell}}
    \eta(p, r)
    =
    \frac{\partial}{\partial r_{\ell}}\left(
      \frac{\partial}{\partial p} A(p, r)
    \right)
    =
    \Covh_{p,r}[\alpha, \beta_{\ell}],
  \end{align*}
  where $A$ is the log partition function in the exponential family \eqref{eq:exponential-family-density}.
\end{proof}

\begin{proof}[Proposition \ref{prop:quadratic-approximation}]
  From Lemmas \ref{lem:share-weighted-equals-exponential} and \ref{lem:exp-family-cumulants}, we have that
  \begin{align*}
    \eta(p,r) &= \Exph_{p,r}[\alpha], &
    \frac{\partial}{\partial r_{\ell}}\eta(p,r) &= \Covh_{p,r}[\alpha, \beta_{\ell}], \\
    \frac{\partial}{\partial p}\eta(p,r) &= \Varh_{p,r}[\alpha], &
    \frac{\partial^{2}}{\partial p\, \partial r_{\ell}}\eta(p,r) &= \Cuh_{p,r}[\alpha, \alpha, \beta_{\ell}], \\
    \text{and} \quad \frac{\partial^{2}}{\partial p^{2}}\eta(p,r) &= \Cuh_{p,r}[\alpha, \alpha, \alpha]. &&
  \end{align*}
  Starting with the cross-derivative, we have
  \begin{align*}
    \frac{\partial^{2}}{\partial p \partial r_{\ell}}\etaquad(p,r) &= -\frac{\left[\theta_{01}\right]_{\ell}}{p^{2}},
  \end{align*}
  which matches the cross-derivative of $\eta$ at $(\bar{p}, \bar{r})$ if we set
  \begin{align*}
    \theta_{01}
    =
    -\bar{p}^{2}\Cuh_{\bar{p}, \bar{r}}[\alpha, \alpha, \beta].
  \end{align*}
  The first derivative of the quadratic with respect to $r_{\ell}$ is
  \begin{align*}
    \frac{\partial}{\partial r_{\ell}} \etaquad(p, r)
    =
    \frac{\left[\theta_{01}\right]_{\ell}}{p} + \left[\theta_{11}\right]_{\ell},
  \end{align*}
  which can be matched to its $\eta$ counterpart by setting
  \begin{align*}
    \theta_{11}
    =
    \Covh_{\bar{p}, \bar{r}}[\alpha, \beta] - \frac{\theta_{01}}{\bar{p}}
    =
    \Covh_{\bar{p}, \bar{r}}[\alpha, \beta] + \bar{p}\Cuh_{\bar{p}, \bar{r}}[\alpha, \alpha, \beta].
  \end{align*}
  Moving to the price derivatives, we have
  \begin{align*}
    \frac{\partial}{\partial p} \etaquad(p,r)
    &=
    \frac{-\theta_{00} - \theta_{01}'(r - \bar{r})}{p^{2}} + \theta_{2}
    \quad
    \text{and}
    \quad
    \frac{\partial^{2}}{\partial p^{2}} \etaquad(p,r)
    =
    \frac{2(\theta_{00} + \theta_{01}'(r - \bar{r}))}{p^{3}}.
  \end{align*}
  Since we have already solved for $\theta_{01}$, we can set this system of two equations equal to their $\eta$ counterparts evaluated at $(\bar{p}, \bar{r})$, then solve for the two unknowns:
  \begin{align*}
    \theta_{00} =
    \frac{1}{2}\bar{p}^{3}\Cuh_{\bar{p}, \bar{r}}[\alpha, \alpha, \alpha]
    \quad
    \text{and}
    \quad
    \theta_{2}
    =
    \Varh_{\bar{p}, \bar{r}}[\alpha] + \frac{1}{2}\bar{p}\,\Cuh_{\bar{p}, \bar{r}}[\alpha, \alpha, \alpha].
  \end{align*}
  Finally, we get $\theta_{10}$ by setting $\etaquad(\bar{p}, \bar{r}) = \eta(\bar{p}, \bar{r})$ directly:
  \begin{align*}
    &\theta_{10}
    =
    \eta(\bar{p}, \bar{r})
    -
    \frac{\theta_{00}}{\bar{p}}
    -
    \theta_{2}\bar{p} \\
    &=
    \Exph_{\bar{p}, \bar{r}}[\alpha]
    -
    \tfrac{1}{2}\bar{p}^{2}\Cuh_{\bar{p}, \bar{r}}[\alpha, \alpha, \alpha]
    -
    \Bigl(\bar{p}\Varh_{\bar{p}, \bar{r}}[\alpha] + \tfrac{1}{2}\bar{p}^{2}\Cuh_{\bar{p}, \bar{r}}[\alpha, \alpha, \alpha]\Bigr) \\
    &=
    \Exph_{\bar{p}, \bar{r}}[\alpha]
    -
    \bar{p}\Varh_{\bar{p}, \bar{r}}[\alpha]
    -
    \bar{p}^{2}\Cuh_{\bar{p}, \bar{r}}[\alpha, \alpha, \alpha].
  \end{align*}
\end{proof}

\inputbibliography{logit}

\supplementalappendix
\supplementalappendixtoc
\begin{bibunit}
\clearpage

\section{Survey of Logit Demand Estimation}
\label{sec:survey-details}

This appendix provides some additional details on how we constructed Table \ref{tab:survey}.

We began with the sample of $29$ papers collected by \cite{zhang2026}, who graciously shared her collection with us.
We excluded four papers, three of which did not include price as a characteristic and one of which used a sufficiently non-standard two-stage model.
When classifying specifications, we focused only on the random coefficients, ignoring distinctions about whether or what type of nests were used.
The ``Any use'' column includes any result reported in the main text and appendices.

We defined a random coefficient as being a coefficient that is nondegenerate within a market.
In the classic example of a mixed logit, this is because of unobserved heterogeneity for $\alpha$ and/or $\beta$.
However, this definition also encompasses heterogeneity introduced by including draws of demographics, of which income is the most common example.
We determined a market by the level $t$ at which the important $\xi_{jt}$ residual in \eqref{eq:linear_utility} varies.
Some papers use random coefficients on a constant term, which creates heterogeneity in utility for all inside products versus the outside option.
Our results in Proposition \ref{prop:ml-deterministic-function} show that such terms do not contribute to variation in $\eta(p_{j}, r_{j})$ across products, so we do not treat these cases as non-price random coefficients; the only characteristics we count coefficients on are those that vary across inside products.

\section{Application Details}%
\label{sec:dataapp}

This appendix contains details on the data and mixed logit specifications for the applications used in this paper.
Appendices \ref{sec:dataapp:blp}--\ref{sec:dataapp:cereal} are about data that has been used in other papers.
Appendix \ref{sec:dataapp:toothpaste} gives some additional details about the toothpaste data.

\subsection{US automobiles 1971--1990}
\label{sec:dataapp:blp}

The US automobile 1971--1990 application is \cite{berrylevinsohnpakes1995e}.
We obtained the data through the \texttt{pyblp} package \citep{conlongortmaker2020trjoe}.
The data is an unbalanced panel of new vehicle models observed over model years ($1971$--$1990$), each viewed as a market.
The number of products varies by year with up to $150$ models per year and a total of $2{,}217$ model-year observations.
Prices are measured in thousands of ($1983$) dollars and range from $3.4$ to $68.6$, with a mean of $11.8$.
The non-price characteristics are horsepower per weight, an air-conditioning indicator, miles per dollar, size, and a constant.

We use the same specification and parameter values as in the ``Best Practices'' column of Table 8 in \cite{conlongortmaker2020trjoe}.
Independent normal random coefficients are included on a constant term and the four non-price characteristics.
The price coefficient is determined by the income distribution:
$\alpha_{i} = \bar{\alpha} / \inc_{i}$ with $\bar{\alpha} = -45.898$.
As in \cite{berrylevinsohnpakes1995e}, income is lognormal in each market (year), with a year-specific mean of log income $m_{t}$ estimated from the Current Population Survey and a standard deviation of log income of $1.72$.
These income draws are independent of the normal draws on the other random coefficients.
We integrate with $10{,}000$ scrambled Halton draws per market, the same as \cite{conlongortmaker2020trjoe}.

\subsection{US automobiles 1980--2018}
\label{sec:dataapp:gmy-auto}

\cite{griecomurryyurukoglu2024qje} study the US automobile industry over $1980$--$2018$.
A market is a year and a product is a model.
There are between $165$ and $323$ models per year.
Prices are manufacturer's suggested retail prices in units of \$$10{,}000$ adjusted to $2015$.
Prices range from $1.11$ to $10.0$ with a median of $3.18$.

The authors' specification has independent normal random coefficients on eleven non-price characteristics: indicators for van, SUV, truck, luxury, sport, electric, European brand, and US brand, as well as standardized log footprint, log horsepower, and log miles per gallon.
Joint demographic draws of income, age, family size, and rural location are obtained from the Current Population Survey, independently of the normal draws, and used for observable heterogeneity.
For the price coefficient, the specification is
\begin{align*}
  \alpha_{i}
  =
  -3.112
  +
  0.094 \inc_{i}
  -
  0.462 \inc_{i}^{2}/100
  +
  2.065 \textsc{age}_{i},
\end{align*}
with no other source of unobserved heterogeneity.
The constant coefficient is shifted by income, with no other source of unobserved heterogeneity.
The coefficients on van, footprint, and truck are shifted by indicators for family size and rural location in addition to their normal draws.

\subsection{China automobiles}
\label{sec:dataapp:china-auto}

\cite{li2018troes} studies the welfare consequences of automobile license allocations in Beijing and Shanghai.
The data is a panel of new automobile models sold in four Chinese cities---Beijing, Nanjing, Shanghai, and Tianjin---over $60$ months spanning $2008$--$2012$, giving a total of $T = 240$ city-month markets.
There are $562$ distinct models of automobiles at roughly $354$ per market.
Li considers license-allocation policies that make the pool of eligible buyers vary across markets and time.
We use Li's estimated preference parameters and back out the market-product unobservables $\xi_{jt}$ under a simpler static version that abstracts from the license-allocation policies.
The mean price elasticity from our estimates is $-7.3$, compared to Li's reported $-7.6$ under his policy environment.

The specification used by Li has independent random coefficients on a constant, log price, and log engine displacement.
The coefficient on log price has two components: an unobserved normal draw with an estimated mean of $-15.015$ and standard deviation of $0.067$, plus a shift by $1.620\log(\inc_{i})$, where $1.620$ is estimated in the data and $\inc_{i}$ is a draw from the income distribution, which varies by market, and is independent of the normal draws.
The constant coefficient is treated similarly, so that the constant and price random coefficients are correlated through the income draw.
The use of log price instead of price means that results about semi-elasticities with respect to log prices immediately translate into results about elasticities without multiplying by price as in \eqref{eq:own-price-elasticity}; see footnote \ref{fn:transformations}.

\subsection{France automobiles}
\label{sec:dataapp:france-auto}

\cite{dhaultfoeuilledurrmeyerfevrier2019troes} estimate demand in the French automobile market.
Their empirical application relies on proprietary vehicle-registration microdata and a household budget survey that are not included in their replication package, so their estimated model cannot be reproduced.
We instead use the Monte Carlo data-generating process included with their replication package, which provides a fully specified mixed logit that the authors calibrated to resemble their application.
The specification used in their Monte Carlo is the same as in their application except that it has only one non-price characteristic.

The design of the Monte Carlo simulation has $T = 100$ markets of $J = 24$ products each.
There is one product characteristic other than price, which stands in for the several non-price characteristics---all with non-random coefficients---in their application.
The markets span four different demographic groups, which the authors use to study third-degree price discrimination.\footnote{
  The demographic groups have different $\xi_{jt}$ terms, which is the criterion we use to define a market in Appendix \ref{sec:survey-details}.
  \citet[][footnote 1]{dhaultfoeuilledurrmeyerfevrier2019troes} write that the different demographic groups ``cannot be seen as different markets because the [$\xi_{jt}$] are allowed to be correlated.''
  This seems to be a statement about statistical inference because correlation among unobservables has nothing to do with market definition.
  The counterfactuals that the authors evaluate require considering elasticities within a demographic group.
}
Only price has a random coefficient.
Its standard deviation is set to $0.4$ and its mean varies between $-1.50$ and $-3.00$ across demographic groups.

\subsection{Liquor}
\label{sec:dataapp:mst-liquor}

\cite{miraveteseimthurk2020aejm} estimate the demand for liquor in Pennsylvania.
Their data covers $454$ state-run stores over $22$ monthly pricing periods during $2003$--$2004$, giving $T = 8{,}470$ store-period markets.
There are $312$ distinct products with about $264$ per market.
Prices are measured in dollars per bottle and are set uniformly statewide within each pricing period.

The authors' specification includes non-price characteristics for a constant, proof, quality, spirit type indicators (brandy, cordials, rum, vodka, whiskey), two bottle sizes, an indicator for imported, and an indicator for flavored.
All non-price characteristics have independent normal random coefficients except for quality, rum, and flavored.
Joint demographic draws of income, age, race, and education are obtained from Census data estimates of market-specific distributions.
The price coefficient is shifted by demeaned log income, with no other source of unobserved heterogeneity.
All non-price coefficients except for quality are shifted by age, race, and education.

\subsection{Medicare}
\label{sec:dataapp:medicare}

\cite{vatter2025e} studies the design of quality disclosure in Medicare Advantage, the private-plan alternative to traditional Medicare, over the years $2009$--$2013$ and $2015$.
A market is a county-year, giving $T = 2{,}355$ markets produced from $679$ counties.
The number of plans per market ranges from $1$ to $40$ with a median of $11$.
Prices are annual premiums measured in thousands of dollars.
The outside option is traditional Medicare with the most popular prescription drug plan (Part D), which we normalize to have zero price in each market.\footnote{
  Part D premiums are set by private insurers, so they vary across both regions and time.
  A consequence is that some Medicare Advantage options have negative prices relative to the outside option.
  Negative prices do not affect our approximation results, which take the semi-elasticity $\eta(p)$ as the building block, but they mean that $p\eta(p)$ should not be interpreted as an elasticity for products with negative prices.
}

\cite{vatter2025e} specifies a mixed logit model in which the observed characteristics are the premium, a benefits variable that summarizes cost-sharing attributes of the plan, an index of expected plan quality, and various bundled services included with the plan.
The coefficients on premium (price) and benefits vary across consumers according to demographics specifying their sex, age group, tercile of income, tercile of risk score, and tercile of predicted spending.
The result is $241$ support points for $\alpha$ and $\beta$, which are mechanically correlated through demographics.
There is no unobserved heterogeneity in the coefficients.
The overall heterogeneity is limited, making the estimates similar to a standard logit (see Appendix \ref{sec:quantifying-variances} and Table \ref{tab:variance-gap}).

\subsection{Painkillers}
\label{sec:dataapp:painkillers}

\cite{bjornerstedtverboven2016aejae} study the Swedish market for painkillers using monthly national sales data over $1995$--$2008$.\footnote{
  The data is available at \url{https://github.com/bjornerstedt/mergersim}.
}
There are $56$ distinct products representing combinations of brand, form, package size, and dose size, with an average of $43$ products per market.
Prices are measured in terms of price per tablet, deflated to a common level.
We use the authors' unit-demand mixed logit model.\footnote{
  The authors also estimate a constant-expenditure version of their model which has log price in utility and uses national expenditure data to construct shares.
  Both their and our results for the constant-expenditure model are similar.
}
The authors' specification has constant coefficients on various time and demographic variables interacted with an indicator for inside products, product fixed effects, a constant price coefficient, and independent normally distributed random coefficients on a constant, an indicator for a fizzy tablet, an indicator for paracetamol (acetaminophen), and an indicator for a brand-name product.

\subsection{Cereal}
\label{sec:dataapp:cereal}

The cereal application uses the synthetic ready-to-eat cereal dataset distributed with the \texttt{pyblp} package \citep{conlongortmaker2020trjoe}, which comes from \cite{nevo2000joe&ms} and was modeled after the actual data used by \cite{nevo2001e}.
It consists of $J = 24$ branded cereals observed across $T = 94$ markets, defined as city-quarter pairs.
Prices are measured in dollars per serving and range from \$$0.05$ to \$$0.23$ across products and markets.
Each product has two additional observed characteristics: sugar content in grams per serving, which ranges between $0$ and $20$, and a binary mushy indicator for whether the cereal turns soft in milk.

\tab{exhibits/tables/data_cereal.tex}%
{tab:dataapp:cereal}%
{Random coefficient distribution for cereal}%
{%
  Diagonal entries are standard deviations and off-diagonal entries are correlations.
  The means of the non-price random coefficients are not identified because they do not vary across markets and the specification includes product fixed effects.%
}

The specification has product fixed effects and jointly normal random coefficients on price, a constant term, sugar, and mushy.
The parameter values come from the estimates that \cite{conlongortmaker2020trjoe} find in their \texttt{pyblp} tutorial example for correlated random coefficients, which are reported in Table \ref{tab:dataapp:cereal}.\footnote{
  See version 1.2 of \url{https://pyblp.readthedocs.io/en/stable/_notebooks/tutorial/nevo.html}.
}
This specification is the ``Correlated'' row of Table \ref{tab:relerror-pooled}.
The baseline specification preserves the variances but sets the correlations to zero.
Note that the means of the non-price random coefficients are not identified due to the product fixed effects; see \cite{nevo2001e}.

Table \ref{tab:relerror-pooled} reports several modifications of the baseline:
\begin{itemize}
  \item \emph{Price only:} the variances of all non-price random coefficients are set to zero.

  \item \emph{Scale:} starting with the independent specification, the variance $\Var[\alpha]$ or $\Var[\beta]$ is scaled up or down by the stated amount.

  \item \emph{Log-normal:} starting from the independent specification, the marginal distribution of the price coefficient is taken to be log-normal with the same mean and variance.

  \item \emph{Price and mushy:} the variances of the constant and sugar are set to zero and the correlation between price and mushy is set to the stated value.

  \item \emph{Correlated:} the full estimated covariance matrix, including the correlations reported in Table \ref{tab:dataapp:cereal}.

  \item \emph{Independent, demographics:} this specification deviates from the baseline by changing the variance-covariance matrix, which is diagonal, and accommodating the demographic specification used in the \texttt{pyblp} tutorial, which is modeled after \cite{nevo2000joe&ms}.
    This adds a term $\Pi D_{i}$ to $(\alpha, \beta)$, where $\Pi$ is a matrix of constant parameters and $D_{i}$ are four demeaned variables constructed as joint demographic draws from the Current Population Survey: log of household income, its square, age, and a child indicator.
    The matrix $\Pi$ is restricted so that income, income squared, and the child indicator enter the price coefficient, while income and age enter the constant, sugar, and mushy coefficients.
    Table \ref{tab:dataapp:cereal-demographics} reports the estimates from this specification, which are taken from the \texttt{pyblp} tutorial.
\end{itemize}

\tab{exhibits/tables/data_cereal_demographics.tex}%
{tab:dataapp:cereal-demographics}%
{Random coefficient distribution for cereal with demographics}%
{The last four columns report the demographic loadings $\Pi$ on log household income, its square, age, and the child indicator.
  The means of the non-price random coefficients are not identified because they do not vary across markets and the specification includes product fixed effects.
}

\subsection{Toothpaste}
\label{sec:dataapp:toothpaste}

This appendix includes more details about the pricing test studied in Section \ref{sec:toothpaste} and the sample construction discussed in Section \ref{sec:toothpaste:data}.
The test spanned $23$ categories and $1{,}884$ products in total, collectively accounting for close to 2\% of the retailer's revenue.
Details on the model specifications we use are given in the main text.

\paragraph{Status-quo pricing.}
Pricing at the retailer is decentralized across category managers, each of whom has broad discretion over their merchandise subject to category-level financial targets and a basic set of pricing rules.
For example, larger-sized variants of a product must be priced above smaller-sized variants, and every product must be priced above its wholesale supplier cost.
There is no consensus approach to setting prices among the managers, nor to which estimates of price elasticities of demand to use in doing so.
The retailer purchases own-price elasticity estimates for some products from third-party vendors, but most managers rely instead on their own judgment, past experience, and intuition.
Providing the retailer with credible, ground-truth estimates of demand elasticities was one motivation for the pricing test that we study.

\paragraph{Extensive margin.}
The pricing test was designed to isolate the intensive margin---which product a customer buys in their chosen store---rather than the choice of where to shop.
It did this by creating random variation across clusters \emph{within} each product, thereby holding the average price level of each store approximately fixed.
Because the pricing test held the national average price of each product approximately fixed, it also minimized price responses by competing retailers, which typically price nationally \citep{dellavignagentzkow2019tqjoe}.

\paragraph{Price variation.}
Three price-point variants were constructed for most products in the test.
A middle variant was set, typically to the modal price of the product across stores prior to the start of the test; low and high variants were set symmetrically about it on a log scale.
The gap between the middle and the low/high variants was chosen to be as large as possible subject to the following constraints:
\begin{itemize}
  \item The gap between the middle and the low/high prices can be no more than $0.15$ log points.
  \item The gap between the middle and the low/high prices must be at least \$$0.05$.
  \item Every price must be above the product's supplier cost and, where applicable, above the supplier's minimum advertised price.
  \item Larger-sized variants of a product must be priced above smaller-sized variants.
\end{itemize}
For some products, no amount of positive price variation could satisfy all of these constraints simultaneously; these products were excluded from the test.
Each store was sent a list of its assigned prices to update its prices, and online shoppers saw the price for their selected store; the retailer implemented operational locks to prevent other price changes on test products for the duration of the test.
Certain markdown and clearance sales, planned before the test began, were permitted to override the assigned prices, generating a small amount of non-compliance with the assigned variants.

\paragraph{Total market size.}
Implementing a discrete choice model requires turning quantity data into shares by estimating market size.
First, we use the retailer's data to estimate the average number of distinct households shopping at each store in a given week.
Second, we scale this count by Public Use Microdata Area (PUMA) estimates of the number of individuals per household to obtain the total population shopping at each store.
Third, we multiply by an estimate of per-capita toothpaste consumption, using an upper bound of three brushings per person per day and $0.5$ grams of toothpaste per brushing \citep{creethbosmagovier2013idj}.
The outside option $j = 0$ is then the share of this potential toothpaste demand that is not purchased at the retailer during the pricing test.

\paragraph{Demographics.}
To include demographics, we draw household income from the income distribution of the store's PUMA, standardized to have mean zero and unit standard deviation across markets.
Data on the income distribution in each PUMA comes from the 2018--2022 ACS.

\section{Small-Share Approximations Versus Small-$\pi$ Approximations}
\label{sec:painkillers}

In this appendix, we use the painkillers application \citep{bjornerstedtverboven2016aejae} to discuss how the small-share approximation used by \cite{gandhinevo2021hoio} differs from the small-$\pi$ approximation introduced in Sections \ref{sec:mixed-logit-anatomy} and \ref{sec:small-pi}.

The specification used by \cite{bjornerstedtverboven2016aejae} is unusual among demand applications of the mixed logit model because it has a constant price coefficient $\bar{\alpha}$.
It is still a mixed logit because it has random coefficients on a constant and three other non-price characteristics: binary indicators for whether the product is branded, whether it comes in a fizzy tablet form, and whether it is paracetamol (acetaminophen).
As a consequence, $\eta(p_{j}, r_{j}) = \bar{\alpha}$ and the small-$\pi$ term simplifies to
\begin{align}
  \label{eq:painkiller-small-pi-comparison}
  -\iotascp_{j}
  \equiv
  \Exp\left[
    \bar{\alpha}
    \frac{\pi_{j}(\bar{\alpha}, \beta)^{2}}{\Exp[\pi_{j}(\bar{\alpha}, \beta)]}
  \right]
  =
  \bar{\alpha}
  \left(
    s_{j}
    +
    \frac{\Var[\pi_{j}(\bar{\alpha}, \beta)]}{s_{j}}
  \right)
  =
  \underbrace{
    \bar{\alpha}
    s_{j}
  }_{\mathclap{\text{small-share error}}}
  \overbrace{
    \left(
      1
      +
      \coefvar(\pi_{j}(\bar{\alpha}, \beta))^{2}
    \right)
  }^{\mathclap{\text{inflation factor due to random $\beta$}}},
\end{align}
where $\coefvar(\pi_{j}(\bar{\alpha}, \beta))^{2} \equiv \Var[\pi_{j}(\bar{\alpha}, \beta)]/\Exp[\pi_{j}(\bar{\alpha}, \beta)]^{2}$ is the square of the coefficient of variation of $\pi_{j}(\bar{\alpha}, \beta)$.

Equation \eqref{eq:painkiller-small-pi-comparison} shows that the \cite{bjornerstedtverboven2016aejae} specification is particularly useful for understanding how the small-share and small-$\pi$ approximations relate to one another.
It produces a situation in which the small-$\pi$ approximation error is always larger than the small-share approximation error.
The size of the difference is determined by the coefficient of variation of $\pi_{j}(\bar{\alpha}, \beta)$, which is random only through the non-price coefficients, $\beta$.\footnote{
  When $\alpha$ is random, it is possible for the small-$\pi$ approximation error to be smaller than the small-share approximation error if $\alpha$ and $\pi_{j}(\alpha, \beta)$ are strongly correlated.
}
Using an argument similar to Proposition \ref{prop:ml-deterministic-function}, it is possible to show that $\coefvar(\pi_{j}(\bar{\alpha}, \beta))$ takes at most $8 = 2^{3}$ different values in any given market, one for each configuration of the three binary characteristics with random coefficients.

Table \ref{tab:relerror-pooled} shows that the small-$\pi$ approximation works poorly for some products in the painkillers application.
From \eqref{eq:painkiller-small-pi-comparison}, we see that there are two potential causes for this in any given individual product: either its share $s_{j}$ is not small or else the type-specific choice probabilities $\pi_{j}(\bar{\alpha}, \beta)$ vary substantially relative to $s_{j}$.
Both could be true.
Small market shares tend to be more likely when $J$ is large, and concentrated type-specific choice probabilities tend to be more likely when the variance of $\beta$ is small.
In the painkillers application, the average $J$ across markets is $43$, which is not particularly small, but some products still have large shares.
Table \ref{tab:variance-gap} shows that the variance of $\beta$ is large enough that 10\% of products have more than a 25\% difference in semi-elasticity between the mixed logit and a comparable standard logit.

\fig{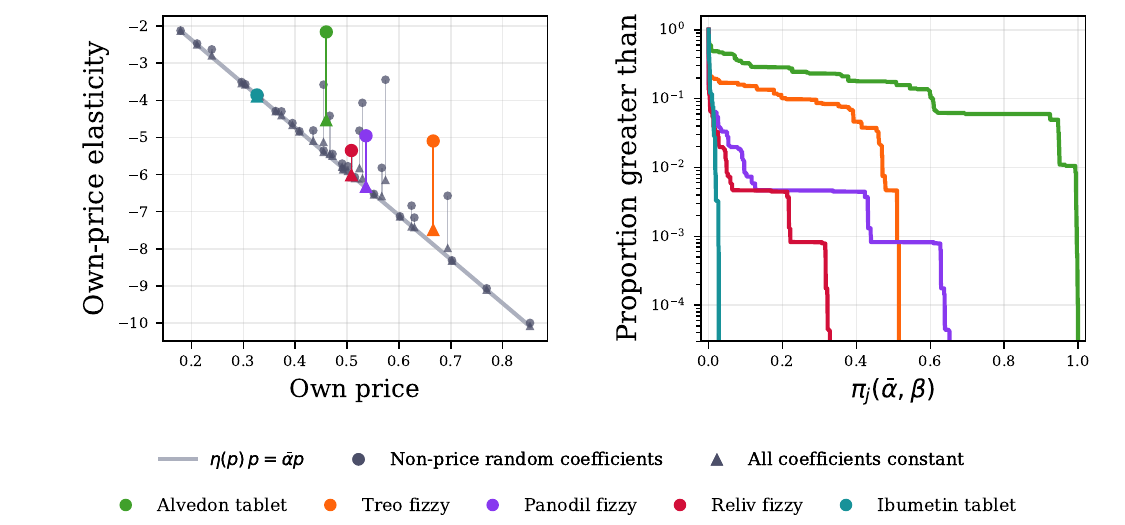}%
{fig:painkillers-small-pi}%
{Small-share and small-$\pi$ approximations in the painkillers application}%
{%
  The left panel plots mixed logit (circles) and standard logit (triangles) price elasticities for December 2008 from \citet[][Table 6]{bjornerstedtverboven2016aejae}, with five products highlighted in color.
  The right panel plots the survival function of $\pi_{j}(\bar{\alpha}, \beta)$ with a logarithmic y-axis for the type-specific choice probabilities of the five highlighted products.
}

The left panel of Figure \ref{fig:painkillers-small-pi} illustrates the possibilities in a representative market considered by \citet[][Table 6]{bjornerstedtverboven2016aejae} using their mixed logit specification and a comparable standard logit specification in which the variances of $\beta$ are set to zero.
Alvedon tablet is an example of a product with a relatively large market share (17.4\%), but a relatively small coefficient of variation ($1.58$).
For this product, the small-share error is already fairly large and the small-$\pi$ error gets further inflated.
Treo fizzy is an example of a product with a smaller market share of 5.15\% that gets inflated by a somewhat larger coefficient of variation of $2.42$ to produce a substantial small-$\pi$ error.

Products with small shares show how small-$\pi$ approximations can be inaccurate even when small-share approximations are accurate.
For example, Panodil fizzy has a market share of just 0.56\%, while Reliv fizzy has a market share of just 0.28\%.
Yet these two products are the only unbranded fizzy paracetamols, so they essentially form a duopoly among consumers with a strong taste for these characteristics.
These consumers then create a right tail of type-specific choice probabilities $\pi_{j}(\bar{\alpha}, \beta)$, which is reflected in large coefficients of variation ($6.20$ for both).
The consequence is that the small-$\pi$ approximation is relatively poor even while the small-share approximation is excellent.
For an opposite example, Ibumetin tablet has a small market share of 0.25\%, but it has many competitors with the same characteristics (unbranded, non-paracetamol tablets).
This keeps $\pi_{j}(\bar{\alpha}, \beta)$ concentrated towards zero for Ibumetin, so that both the small-share and small-$\pi$ approximations work well.

The right panel of Figure \ref{fig:painkillers-small-pi} illustrates these differences for the five example products through the survival function of $\pi_{j}(\bar{\alpha}, \beta)$.
Alvedon and Treo have large market shares and a substantial right tail of consumers who strongly prefer them.
Panodil and Reliv have small market shares but also have a substantial right tail of consumers who strongly prefer them.
Ibumetin has a small market share and no right tail.
The small-$\pi$ approximation works best for products like Ibumetin.

\section{A Bound for Proposition \ref{prop:ml-structure-of-error}}
\label{sec:the-useless-bound-that-made-alexs-life-unpleasant-for-a-couple-of-weeks}

In this appendix, we derive a bound on $\iotadep_{j}$ from Proposition \ref{prop:ml-structure-of-error}.
The purpose of the bound is purely for intuition; like the other quantities we consider in this paper, $\iotadep_{j}$ can be directly computed from parameters and data.

\begin{proposition}
  \label{prop:ml-independent-coefficients}
  Suppose that $\alpha$ and $\beta$ are independent with density $f(a,b) = f_{\alpha}(a)f_{\beta}(b)$.
  Suppose that $\beta$ is normally distributed.
  If $\alpha$ is also normally distributed, then
  \begin{align}
    \absSmall{\iotadep_{j}} \leq
    \Var[\alpha]
    \left(
      (r_{j} - \bar{r})'\Var[\beta](r_{j} - \bar{r})
    \right)^{1/2}
    \sup_{(a, b)}\left(
      \Covjsh(a, b)'
      \Var[\beta]
      \Covjsh(a, b)
    \right)^{1/2},
    \label{eq:prop:ml-independent-coefficients:both-normal}
  \end{align}
  where $\Covjsh(a, b)$ denotes the probability-weighted covariance vector between prices and characteristics:
  \begin{align*}
    \Covjsh(a,b)
    \equiv
    \left(
      \sum_{k=0}^{J}
      \pi_{k}(a,b)p_{k}r_{k}
    \right)
    -
    \left(
      \sum_{k=0}^{J}
      \pi_{k}(a,b)
      p_{k}
    \right)\left(
      \sum_{k=0}^{J}
      \pi_{k}(a,b)
      r_{k}
    \right).
  \end{align*}
  If $-\alpha$ is log-normal, so that $\log(-\alpha)$ is normal, and $p_{j} \geq 0$, then
  \begin{align}
    \absSmall{\iotadep_{j}}
    \leq
    \frac{
      \Var[\alpha]
      \left(
        (r_{j} - \bar{r})'\Var[\beta](r_{j} - \bar{r})
      \right)^{1/2}
      \sup_{(a, b)}\left(
        \Covjsh(a, b)'
        \Var[\beta]
        \Covjsh(a, b)
      \right)^{1/2}
    }{
      \inf_{\tau \in [0,1]}\,
      \Exp[\pi_{0}(\alpha, \beta) \times \exp(\alpha p_{j} + r_{j}(\tau)'\beta)/\Exp[\exp(\alpha p_{j} + r_{j}(\tau)'\beta)]]
    },
    \label{eq:prop:ml-independent-coefficients:log-normal}
  \end{align}
  where $r_{j}(\tau) \equiv \bar{r} + \tau(r_{j} - \bar{r})$, as in Proposition \ref{prop:ml-structure-of-error}.
\end{proposition}

Our proof of Proposition \ref{prop:ml-independent-coefficients} uses several intermediate arguments, which we include as Lemmas \ref{lem:conditional-mean-derivative}, \ref{lem:stein-kernel}, and \ref{lem:brascamp-lieb} at the end of this appendix.

\begin{proof}[Proposition \ref{prop:ml-independent-coefficients}]

  We start by deriving an alternative expression for the tilted covariance $\Covh_{w}[\alpha, \beta]$ that appears in the integrand of $\iotadep_{j}$ with $w = (p_{j}, r_{j}(\tau))$.
  Iterating expectations on $\alpha$ gives
  \begin{align}
    \Covh_{w}[\alpha, \beta]
    =
    \Exph_{w}\left[
      \left(
        \alpha
        -
        \Exph_{w}[\alpha]
      \right)
      \Exph_{w}[\beta \vert \alpha]
    \right]
    \equiv
    \Covh_{w}
    \left[
      \alpha,
      \mu_{w}(\alpha)
    \right],
    \label{eq:covariance-alpha-and-mu}
  \end{align}
  where $\mu_{w}(a) \equiv \Exph_{w}[\beta \vert \alpha = a]$ is a vector-valued function of $a$.
  In Lemma \ref{lem:conditional-mean-derivative}, we use independence between $\alpha$ and $\beta$ together with properties of the logit to show that the derivative of each component of $\mu_{w}(a)$ satisfies
  \begin{align}
    \mu'_{w}(a)
    \equiv
    \frac{d}{da}
    \mu_{w}(a)
    =
    -\Covh_{w}[\beta, \tilde{p}(\alpha, \beta) \vert \alpha = a]
    \quad
    \text{where}
    \quad
    \tilde{p}(a, b)
    \equiv
    \sum_{k=0}^{J}
    \pi_{k}(a, b)
    p_{k}.
    \label{eq:mu-deriv}
  \end{align}
  In Lemma \ref{lem:stein-kernel}, we record a generalization of Stein's identity that when applied to \eqref{eq:covariance-alpha-and-mu} with \eqref{eq:mu-deriv} gives
  \begin{align*}
    \Covh_{w}
    \left[
      \alpha,
      \mu_{w}(\alpha)
    \right]
    =
    \Exph_{w}\left[
      \stkerh_{w}(\alpha)
      \mu'_{w}(\alpha)
    \right]
    =
    -\Exph_{w}\left[
      \stkerh_{w}(\alpha)
      \Covh_{w}[\beta, \tilde{p}(\alpha, \beta) \vert \alpha]
    \right],
  \end{align*}
  where $\stkerh_{w}(\alpha)$ is the Stein kernel of $\alpha$ when $\alpha$ is distributed like $h_{w}$ (defined in Lemma \ref{lem:stein-kernel}); we omit the routine verification of the boundary conditions required by Lemma \ref{lem:stein-kernel}.
  Returning to the definition of $\iotadep_{j}$ with $w = (p_{j}, r_{j}(\tau))$, we have
  \begin{align}
    \iotadep_{j}
    =
    -\int_{0}^{1}
    \Exph_{p_{j}, r_{j}(\tau)}\left[
      \stkerh_{p_{j}, r_{j}(\tau)}(\alpha)
      \Covh_{p_{j}, r_{j}(\tau)}\left[
        (r_{j} - \bar{r})'\beta,\,
        \tilde{p}(\alpha, \beta) \vert \alpha
      \right]
    \right]\, d\tau.
    \label{eq:iotadep-intermediate}
  \end{align}

  To derive bounds on $\iotadep_{j}$, we start by applying the Cauchy-Schwarz inequality to the covariance term in \eqref{eq:iotadep-intermediate}:
  \begin{align*}
    &\abs{\Covh_{p_{j}, r_{j}(\tau)}[(r_{j} - \bar{r})'\beta, \tilde{p}(\alpha, \beta) \vert \alpha]} \\
    &\quad \leq
    \left(
      \Varh_{p_{j}, r_{j}(\tau)}\left[
        (r_{j} - \bar{r})'\beta
        \vert
        \alpha
      \right]
    \right)^{1/2}
    \left(
      \Varh_{p_{j}, r_{j}(\tau)}\left[
        \tilde{p}(\alpha, \beta)
        \vert \alpha
      \right]
    \right)^{1/2}.
  \end{align*}
  We use the Brascamp-Lieb inequality (Lemma \ref{lem:brascamp-lieb}) to bound both objects.
  The inequality relies on the maintained assumption that $\beta$ is normally distributed.
  Applying Lemma \ref{lem:brascamp-lieb} to both variances gives
  \begin{align}
    \Varh_{p_{j}, r_{j}(\tau)}\left[
      (r_{j} - \bar{r})'\beta
      \vert
      \alpha
    \right]
    &\leq
    (r_{j} - \bar{r})'\Var[\beta](r_{j} - \bar{r}) \notag \\
    \text{and}
    \quad
    \Varh_{p_{j}, r_{j}(\tau)}\left[
      \tilde{p}(\alpha, \beta)
      \vert \alpha
    \right]
    &\leq
    \Exph_{p_{j}, r_{j}(\tau)}\left[
      \nabla_{b}\tilde{p}(\alpha, \beta)'
      \Var[\beta]
      \nabla_{b}\tilde{p}(\alpha, \beta)
      \Big\vert \alpha
    \right],
    \label{eq:bl-bounds}
  \end{align}
  where $\nabla_{b} \tilde{p}(a, b)$ is the gradient of probability-weighted price with respect to $b$.
  This gradient has a nice interpretation that depends on logit properties:
  \begin{align*}
    \frac{\partial}{\partial b_{\ell}}
    \tilde{p}(a,b)
    &=
    \sum_{k=0}^{J}
    p_{k}\frac{\partial}{\partial b_{\ell}}\pi_{k}(a,b) \\
    &=
    \sum_{k=0}^{J}
    p_{k}\left(
      \pi_{k}(a,b)\left[
        r_{k\ell}
        -
        \sum_{m=0}^{J}
        \pi_{m}(a,b)
        r_{m\ell}
      \right]
    \right) \\
    &=
    \left(
      \sum_{k=0}^{J}
      \pi_{k}(a,b)p_{k}r_{k\ell}
    \right)
    -
    \left(
      \sum_{k=0}^{J}
      \pi_{k}(a,b)
      p_{k}
    \right)\left(
      \sum_{k=0}^{J}
      \pi_{k}(a,b)
      r_{k\ell}
    \right)
    \equiv
    \Covjsh_{\ell}(a,b).
  \end{align*}
  We write the gradient stacked over $\ell$ as
  \begin{align}
    \nabla_{b} \tilde{p}(a,b)
    \equiv
    \begin{bmatrix}
      \Covjsh_{1}(a,b) \\
      \vdots \\
      \Covjsh_{L}(a,b) \\
    \end{bmatrix}
    \equiv
    \Covjsh(a,b).
    \label{eq:covariance-between-price-and-r-stacked}
  \end{align}
  Substituting \eqref{eq:covariance-between-price-and-r-stacked} into \eqref{eq:bl-bounds} and combining with the Cauchy-Schwarz inequality above bounds the inner conditional covariance uniformly in $\alpha$,
  \begin{align}
    &\abs{
      \Covh_{p_{j}, r_{j}(\tau)}[(r_{j} - \bar{r})'\beta, \tilde{p}(\alpha, \beta) \vert \alpha]
    } \notag \\
    &\quad
    \leq
    \left(
      (r_{j} - \bar{r})'\Var[\beta](r_{j} - \bar{r})
    \right)^{1/2}
    \sup_{(a, b)}\left(
      \Covjsh(a, b)'
      \Var[\beta]
      \Covjsh(a, b)
    \right)^{1/2}.
    \label{eq:inner-cov-bound}
  \end{align}
  Because $\stkerh_{p_{j}, r_{j}(\tau)}(\alpha) \geq 0$ (Lemma \ref{lem:stein-kernel}) and $\Exph_{p_{j}, r_{j}(\tau)}[\stkerh_{p_{j}, r_{j}(\tau)}(\alpha)] = \Varh_{p_{j}, r_{j}(\tau)}[\alpha]$, applying \eqref{eq:inner-cov-bound} inside \eqref{eq:iotadep-intermediate} gives
  \begin{align*}
    \absSmall{\iotadep_{j}}
    &\leq
    \int_{0}^{1}
    \Exph_{p_{j}, r_{j}(\tau)}\left[
      \stkerh_{p_{j}, r_{j}(\tau)}(\alpha)
      \abs{
        \Covh_{p_{j}, r_{j}(\tau)}[(r_{j} - \bar{r})'\beta, \tilde{p}(\alpha, \beta) \vert \alpha]
      }
    \right]\, d\tau \\
    &\leq
    \left(
      \int_{0}^{1}
      \Varh_{p_{j}, r_{j}(\tau)}[\alpha]\, d\tau
    \right)
    \left(
      (r_{j} - \bar{r})'\Var[\beta](r_{j} - \bar{r})
    \right)^{1/2} \\
    &\quad \times
    \sup_{(a, b)}\left(
      \Covjsh(a, b)'
      \Var[\beta]
      \Covjsh(a, b)
    \right)^{1/2}.
  \end{align*}

  The remaining task is to bound the integral of $\Varh_{p_{j}, r_{j}(\tau)}[\alpha]$.
  If $\alpha$ is normally distributed, then we can appeal to Lemma \ref{lem:brascamp-lieb} to conclude that $\Varh_{p_{j}, r_{j}(\tau)}[\alpha] \leq \Var[\alpha]$ for all $\tau$, which yields the bound \eqref{eq:prop:ml-independent-coefficients:both-normal}.

  If $-\alpha$ has a log-normal distribution, then we need to use a different argument.
  Let $\Expf_{p}$ denote expectation of $(\alpha, \beta)$ when $(\alpha, \beta)$ follow the density $f_{p}(a,b)$ that is proportional to $\exp(p a)f(a,b)$.
  Let $w = (p,r)$.
  Then for any function $g$, we can write
  \begin{align*}
    \Exph_{w}[g(\alpha)]
    &\equiv
    \frac{
      \Exp\left[
        g(\alpha)
        \pi_{0}(\alpha, \beta)
        \exp(\alpha p)
        \exp(\beta' r)
      \right]
    }{
      \Exp\left[
        \pi_{0}(\alpha, \beta)
        \exp(\alpha p)
        \exp(\beta' r)
      \right]
    } \\
    &=
    \frac{
      \Exp\left[
        g(\alpha)
        \exp(\alpha p)
        \bar{\pi}_{0}(\alpha)
      \right]
    }{
      \Exp\left[
        \exp(\alpha p)
        \bar{\pi}_{0}(\alpha)
      \right]
    }
    \equiv
    \frac{\Expf_{p}[g(\alpha)\bar{\pi}_{0}(\alpha)]}{\Expf_{p}[\bar{\pi}_{0}(\alpha)]},
  \end{align*}
  where we have defined
  \begin{align*}
    \bar{\pi}_{0}(a)
    \equiv
    \Exp\left[
      \pi_{0}(\alpha, \beta)
      \left(
        \frac{\exp(\beta ' r)}{\Exp[\exp(\beta ' r)]}
      \right)
      \Big\vert
      \alpha
      =
      a
    \right].
  \end{align*}
  Because $\bar{\pi}_{0}(a)$ is a weighted average of choice probabilities, it is bounded by one, so we can conclude that for any non-negative function $g$,
  \begin{align*}
    \Exph_{w}[g(\alpha)]
    \leq
    \frac{
      \Expf_{p}[g(\alpha)]
    }{
      \Expf_{p}[\bar{\pi}_{0}(\alpha)]
    }.
  \end{align*}
  Taking $g(a) \equiv (a - \Expf_{p}[\alpha])^{2}$, we have that
  \begin{align*}
    \Varh_{w}[\alpha]
    \equiv
    \Exph_{w}\left[(\alpha - \Exph_{w}[\alpha])^{2}\right]
    \leq
    \Exph_{w}\left[(\alpha - \Expf_{p}[\alpha])^{2}\right]
    \leq
    \frac{\Expf_{p}\left[(\alpha - \Expf_{p}[\alpha])^{2}\right]}{\Expf_{p}\left[\bar{\pi}_{0}(\alpha)\right]}
    \equiv
    \frac{\Varf_{p}[\alpha]}{\Expf_{p}\left[\bar{\pi}_{0}(\alpha)\right]}.
  \end{align*}
  If $-\alpha$ has a log-normal distribution, then $\Varf_{p}[\alpha] \leq \Var[\alpha]$ for any $p \geq 0$ because $\Varf_{p}[\alpha]$ is the second derivative of the cumulant generating function of $\alpha$, which is decreasing for $p \geq 0$ and equal to $\Var[\alpha]$ when $p = 0$.
  Because $\bar{\pi}_{0}$ depends on $r$, we apply this inequality at each $w = (p_{j}, r_{j}(\tau))$ for $\tau \in [0,1]$ and bound the resulting denominators below by their infimum over $\tau$, which yields \eqref{eq:prop:ml-independent-coefficients:log-normal} after rewriting
  \begin{align*}
    \Expf_{p_{j}}[\bar{\pi}_{0}(\alpha)]
    =
    \Exp\left[
      \pi_{0}(\alpha, \beta)
      \left(
        \frac{\exp(\alpha p_{j} + r_{j}(\tau)'\beta)}{\Exp[\exp(\alpha p_{j} + r_{j}(\tau)' \beta)]}
      \right)
    \right].
  \end{align*}
\end{proof}

The following lemma is used in the proofs of the auxiliary lemmas.

{\renewcommand{\thelemma}{TDI}
  \begin{lemma}\label{lem:tilted-distribution-under-independence}
    \textbf{(Tilted distribution under independence)}
    Suppose that $\alpha$ and $\beta$ are independent with density $f(a,b) = f_{\alpha}(a)f_{\beta}(b)$.
    Let $h_{w}(b \vert a)$ denote the conditional density of $\beta$ given $\alpha = a$ implied by $h_{w}$, where $w = (p,r)$.
    Then
    \begin{align*}
      h_{w}(b \vert a)
      =
      \frac{
        \pi_{0}(a,b)\exp(b'r)f_{\beta}(b)
      }{
        \int \pi_{0}(a, z)\exp(z'r) f_{\beta}(z)\, dz
      }.
    \end{align*}
    Similarly, if $h_{w}(a \vert b)$ is the conditional density of $\alpha$ given $\beta = b$ implied by $h_{w}$, then
    \begin{align*}
      h_{w}(a \vert b)
      =
      \frac{
        \pi_{0}(a,b)\exp(ap)f_{\alpha}(a)
      }{
        \int \pi_{0}(z, b)\exp(zp) f_{\alpha}(z)\, dz
      }.
    \end{align*}

  \end{lemma}
}

\begin{proof}[Lemma \ref{lem:tilted-distribution-under-independence}]
  Suppose that $\alpha$ and $\beta$ are independent with density $f(a,b) = f_{\alpha}(a)f_{\beta}(b)$.
  Then the conditional density of $\beta$ given $\alpha$ implied by $h_{w}$ is
  \begin{align*}
    h_{w}(b \vert a)
    &\equiv
    \frac{h_{w}(a,b)}{\int h_{w}(a,z)\, dz} \\
    &=
    \frac{
      \exp(ap + b'r)
      h(a, b)
    }{
      \int
      \exp(ap + z'r)
      h(a,z)
      \, dz
    } \notag \\
    &=
    \frac{
      \pi_{0}(a,b)\exp(b'r)f_{\alpha}(a)f_{\beta}(b)
    }{
      \int \pi_{0}(a, z)\exp(z'r)f_{\alpha}(a)f_{\beta}(z)\, dz
    }
    =
    \frac{
      \pi_{0}(a,b)\exp(b'r)f_{\beta}(b)
    }{
      \int \pi_{0}(a, z)\exp(z'r) f_{\beta}(z)\, dz
    }.
  \end{align*}
  The derivation of $h_{w}(a \vert b)$ is symmetric.
\end{proof}

{\renewcommand{\thelemma}{CMD}
  \begin{lemma}\label{lem:conditional-mean-derivative}
    \textbf{(Conditional mean derivative under independence)}
    Suppose that $\alpha$ and $\beta$ are independent with density $f(a,b) = f_{\alpha}(a)f_{\beta}(b)$.
    Let $\mu_{w}(a) \equiv \Exph_{w}[\beta \vert \alpha = a]$ be the vector-valued function with $\ell$th component $\Exph_{w}[\beta_{\ell} \vert \alpha = a]$.
    Then
    \begin{align*}
      \frac{d}{da}
      \mu_{w}(a)
      =
      \begin{bmatrix}
        -\Covh_{w}[\beta_{1}, \tilde{p}(\alpha, \beta) \vert \alpha = a] \\
        \vdots \\
        -\Covh_{w}[\beta_{L}, \tilde{p}(\alpha, \beta) \vert \alpha = a]
      \end{bmatrix}
      \equiv
      -\Covh_{w}[\beta, \tilde{p}(\alpha, \beta) \vert \alpha = a],
    \end{align*}
    where $\tilde{p}(a,b) \equiv \sum_{k=0}^{J} \pi_{k}(a, b) p_{k}$ is the probability-weighted average price.
  \end{lemma}
}

\begin{proof}[Lemma \ref{lem:conditional-mean-derivative}]
  Lemma \ref{lem:tilted-distribution-under-independence} gives the conditional distribution of $\beta$ given $\alpha = a$ implied by $h_{w}$, which we write concisely as
  \begin{align*}
    h_{w}(b \vert a)
    =
    \frac{
      \pi_{0}(a,b)\exp(b'r)f_{\beta}(b)
    }{
      \int \pi_{0}(a, z)\exp(z'r) f_{\beta}(z)\, dz
    }
    \equiv
    \frac{\hnum_{w}(a,b)}{\int \hnum_{w}(a,z)\, dz}
    \equiv
    \frac{\hnum_{w}(a,b)}{\hden_{w}(a)}.
  \end{align*}
  Then
  \begin{align*}
    \frac{\partial}{\partial a}
    \hnum_{w}(a,b)
    &=
    \left(
      \frac{\partial}{\partial a} \pi_{0}(a,b)
    \right)
    \exp(b'r)
    f_{\beta}(b) \\
    &=
    \pi_{0}(a,b)
    \left(
      \frac{\partial}{\partial a} \log \pi_{0}(a,b)
    \right)
    \exp(b'r)
    f_{\beta}(b) \\
    &=
    -\pi_{0}(a,b)
    \tilde{p}(a,b)
    \exp(b'r)
    f_{\beta}(b)
    =
    -\tilde{p}(a,b)\hnum_{w}(a,b),
  \end{align*}
  where the second-to-last equality follows from some well-known logit properties:
  \begin{align*}
    \frac{\partial}{\partial a}
    \log \pi_{0}(a,b)
    &=
    -
    \frac{\partial}{\partial a}
    \log\left(
      \sum_{k=0}^{J}
      \exp(p_{k}a + r_{k}'b + \delta_{k})
    \right) \\
    &=
    \frac{
      -\sum_{k=0}^{J}p_{k}\exp(p_{k}a + r_{k}'b + \delta_{k})
    }{
      \sum_{k=0}^{J}\exp(p_{k}a + r_{k}'b + \delta_{k})
    }
    =
    -\sum_{k=0}^{J}p_{k}\pi_{k}(a,b)
    \equiv
    -\tilde{p}(a,b).
  \end{align*}
  Also,
  \begin{align*}
    \frac{d}{da}
    \hden_{w}(a)
    =
    \int
    \frac{\partial}{\partial a}
    \hnum_{w}(a,z)\, dz
    =
    -
    \int
    \tilde{p}(a,z)
    \hnum_{w}(a,z)\, dz.
  \end{align*}
  It follows that
  \begin{align*}
    \frac{\partial}{\partial a}h_{w}(b \vert a)
    &=
    \frac{
      \hden_{w}(a)
      \frac{\partial}{\partial a}\hnum_{w}(a,b)
      -
      \hnum_{w}(a,b)
      \frac{d}{da}\hden_{w}(a)
    }{
      \hden_{w}(a)^{2}
    } \\
    &=
    -\tilde{p}(a,b)
    \frac{
      \hnum_{w}(a,b)
    }{
      \hden_{w}(a)
    }
    +
    \left(
      \frac{\hnum_{w}(a,b)}{\hden_{w}(a)}
    \right)
    \left(
      \frac{
        \int
        \tilde{p}(a,z)
        \hnum_{w}(a,z)\, dz
      }{
        \hden_{w}(a)
      }
    \right) \\
    &=
    h_{w}(b \vert a)
    \Exph_{w}[\tilde{p}(\alpha, \beta) \vert \alpha = a]
    -
    \tilde{p}(a,b)h_{w}(b \vert a).
  \end{align*}
  We conclude that for each component $\ell = 1,\ldots,L$,
  \begin{align*}
    \left[
      \frac{d}{da}
      \mu_{w}(a)
    \right]_{\ell}
    &=
    \int
    b_{\ell}
    \frac{\partial}{\partial a}
    h_{w}(b \vert a)\, db \\
    &=
    \left(
      \int
      b_{\ell}
      h_{w}(b \vert a)\, db
    \right)
    \Exph_{w}[\tilde{p}(\alpha, \beta) \vert \alpha = a]
    -
    \int
    b_{\ell}
    \tilde{p}(a,b)
    h_{w}(b \vert a)\, db \\
    &=
    \Exph_{w}[\beta_{\ell} \vert \alpha = a]
    \Exph_{w}[\tilde{p}(\alpha, \beta) \vert \alpha = a]
    -
    \Exph_{w}[\beta_{\ell}\tilde{p}(\alpha, \beta) \vert \alpha = a] \\
    &=
    -\Covh_{w}[\beta_{\ell}, \tilde{p}(\alpha, \beta) \vert \alpha = a],
  \end{align*}
  which was the claim.
\end{proof}

The following generalization of Stein's identity (also known as Stein's lemma) appears to be known, if somewhat obscure \citep[see, for example,][Lemma 3.1]{cacoullospapathanasiou1989s_pl}.
The proof involves a quick application of integration by parts, which we include for completeness.
{\renewcommand{\thelemma}{SKG}%
  \begin{lemma}%
    \label{lem:stein-kernel}
    \textbf{(Stein's kernel generalization)}
    Let $X$ be a continuous random variable with density $f$ supported on an interval $(a,b)$ that could have $a = -\infty$ and/or $b = \infty$.
    Suppose that $\Exp[X]$ exists and define the Stein kernel
    \begin{align*}
      \stker(x)
      \equiv
      \frac{1}{f(x)}
      \int_{x}^{b}
      (z - \Exp[X])f(z)\, dz.
    \end{align*}
    Let $g$ be an absolutely continuous function and let $g'$ denote its almost everywhere derivative.
    Suppose that $\lim_{x \rightarrow a} \stker(x)f(x)g(x) = 0$ and $\lim_{x \rightarrow b} \stker(x)f(x)g(x) = 0$.
    Then
    \begin{align*}
      \Cov[X, g(X)]
      =
      \Exp\left[
        \stker(X)g'(X)
      \right],
    \end{align*}
    assuming that the latter expectation exists.
    Moreover, $\stker(x) \geq 0$ for all $x$ and $\Exp[\stker(X)] = \Var[X]$ if the variance exists.
  \end{lemma}
}

\begin{proof}[Lemma \ref{lem:stein-kernel}]
  Observe that $(d/dx)(f(x)\stker(x)) = -(x - \Exp[X])f(x)$ and integrate by parts:
  \begin{align*}
    \Cov[X, g(X)]
    &=
    \int_{a}^{b}
    (z - \Exp[X])g(z)f(z)\, dz \\
    &=
    -f(z)
    \stker(z)g(z)
    \Big\vert_{a}^{b}
    -
    \int_{a}^{b} -\stker(z)f(z)g'(z)\, dz
    =
    \Exp[\stker(X)g'(X)],
  \end{align*}
  where the final equality used the boundary conditions.
  Setting $g(x) = x$ gives $\Exp[\stker(X)] = \Cov[X, X] = \Var[X]$.

  To see that $\stker(x) \geq 0$, note that $\lim_{x \rightarrow a} f(x)\stker(x) = 0$, that $\lim_{x \rightarrow b} f(x)\stker(x) = 0$, and that $(d/dx)(f(x)\stker(x)) = -(x - \Exp[X])f(x)$ is non-negative for $x \leq \Exp[X]$ and non-positive for $x \geq \Exp[X]$; that is, $x \mapsto f(x)\stker(x)$ starts at zero, increases up to $x = \Exp[X]$, then decreases afterwards back to zero.
  Because $f(x)$ is non-negative, we conclude that $\stker(x) \geq 0$ as well.
\end{proof}

{\renewcommand{\thelemma}{BLI}
  \begin{lemma}\label{lem:brascamp-lieb}
    \textbf{(Brascamp-Lieb inequality)}
    Suppose that $\alpha$ and $\beta$ are independent.
    If $\alpha$ and $\beta$ are both normally distributed, then
    \begin{align*}
      \Varh_{w}[\alpha]
      \leq
      \Var[\alpha].
    \end{align*}
    If $\beta$ is normally distributed and $g$ is a continuously differentiable scalar-valued function with gradient $\nabla g(\beta)$, then
    \begin{align*}
      \Varh_{w}[g(\beta) \vert \alpha]
      \leq
      \Exph_{w}[\nabla g(\beta)'\Var[\beta]\nabla g(\beta) \vert \alpha].
    \end{align*}
  \end{lemma}
}

\begin{proof}[Lemma \ref{lem:brascamp-lieb}]
  We begin with the second claim.

  Lemma \ref{lem:tilted-distribution-under-independence} shows that
  \begin{align*}
    h_{w}(b \vert a)
    &\propto
    \pi_{0}(a,b)
    \exp(b'r)
    f_{\beta}(b) \\
    &=
    \exp(-(-b'r - \log \pi_{0}(a,b) - \log f_{\beta}(b)))
    \equiv
    \exp(-\Upsilon(a,b)).
  \end{align*}
  Because $f_{\beta}$ is normal and therefore strictly log-concave, $-\log f_{\beta}(b)$ is a strictly convex function of $b$.
  Also,
  \begin{align*}
    -\log \pi_{0}(a,b)
    =
    \log\left(
      \sum_{k=0}^{J}\exp(p_{k}a + r_{k}'b + \delta_{k})
    \right)
  \end{align*}
  is the log-sum-exp function, which is convex.
  It follows that $\Upsilon(a,b)$ is a strictly convex function of $b$ for any fixed $a$, which means that $h_{w}(b \vert a)$ is strictly log-concave given $a$.
  Theorem 4.1 in \cite{brascamplieb1976jofa} then implies that
  \begin{align}
    \Varh_{w}[g(\beta) \vert \alpha]
    \leq
    \Exph_{w}\left[
      \nabla g(\beta)'(\nabla_{b}^{2} \Upsilon(\alpha, \beta))^{-1}\nabla g(\beta)
      \big\vert
      \alpha
    \right],
    \label{eq:brascamp-lieb-hessian}
  \end{align}
  where $\nabla_{b}^{2} \Upsilon(a, b)$ is the Hessian of $\Upsilon$ with respect to $b$.
  Because $-\log \pi_{0}(a,b)$ is convex, we have that
  \begin{align*}
    \nabla_{b}^{2}\Upsilon(a,b)
    =
    \nabla_{b}^{2}\left(-\log \pi_{0}(a,b)\right)
    +
    \nabla_{b}^{2}\left(-\log f_{\beta}(b)\right)
    \succeq
    \nabla_{b}^{2}\left(-\log f_{\beta}(b)\right)
    =
    \Var[\beta]^{-1},
  \end{align*}
  where $\succeq$ denotes greater than in the positive semidefinite order and the final equality used the assumption that $\beta$ is normally distributed.
  It follows that $\Var[\beta] \succeq (\nabla_{b}^{2}\Upsilon(a,b))^{-1}$.
  Returning to \eqref{eq:brascamp-lieb-hessian}, we conclude that
  \begin{align*}
    \Varh_{w}[g(\beta) \vert \alpha]
    \leq
    \Exph_{w}\left[
      \nabla g(\beta)'(\nabla_{b}^{2} \Upsilon(\alpha, \beta))^{-1}\nabla g(\beta)
      \big\vert
      \alpha
    \right]
    \leq
    \Exph_{w}\left[
      \nabla g(\beta)'
      \Var[\beta]
      \nabla g(\beta)
      \big\vert
      \alpha
    \right],
  \end{align*}
  which was the second claim.

  For the first claim, note that the marginal density of $\alpha$ under $h_{w}$ satisfies
  \begin{align*}
    h_{w}(a) \propto \exp(a p) f_{\alpha}(a)\upsilon(a)
    \quad
    \text{where}
    \quad
    \upsilon(a) \equiv \int \pi_{0}(a,b)\exp(b'r)f_{\beta}(b)\,db.
  \end{align*}
  The integrand in the definition of $\upsilon(a)$ is jointly log-concave in $(a, b)$, because $-\log \pi_{0}(a,b)$ is a log-sum-exp of affine functions of $(a, b)$, $b'r$ is linear, and $f_{\beta}$ is log-concave.
  Theorem 8 of \cite{prekopa1973asm} shows that integrating it over $b$ preserves log-concavity, so that $\upsilon(a)$ is log-concave in $a$.
  Because $\alpha$ is normally distributed, it follows that
  \begin{align*}
    \frac{d^{2}}{da^{2}}\left(-\log h_{w}(a)\right)
    =
    \frac{1}{\Var[\alpha]} + \frac{d^{2}}{da^{2}}\left(-\log \upsilon(a)\right)
    \geq
    \frac{1}{\Var[\alpha]}.
  \end{align*}
  Applying Theorem 4.1 of \cite{brascamplieb1976jofa} with the identity function then gives $\Varh_{w}[\alpha] \leq \Var[\alpha]$, which was the first claim.
\end{proof}

\section{Quantifying Mixed Logit Variances}
\label{sec:quantifying-variances}

In this appendix, we quantify the size of the variances in the eight applications by comparing their semi-elasticities to those from mixed logit models where the variances of the price and/or non-price coefficients have been set to zero.
The first set of columns in Table \ref{tab:variance-gap} shows the distribution of relative differences between the elasticities from the baseline mixed logit model and the standard logit model produced with the same means, but the variances of both $\alpha$ and $\beta$ set to zero.
The second set of columns reports the same statistics with only the variance of $\alpha$ set to zero, while the third set of columns reports them with only the variance of $\beta$ set to zero.

The results show that the differences are sizable across all applications except Medicare and, to a lesser extent, painkillers.
For painkillers this is expected, because it has a constant $\alpha$, so that elasticity differences can only come through the small-$\pi$ term.
For Medicare it is a consequence of the parameter estimates, which lead to a small amount of overall heterogeneity, possibly because the specification only allows for observed heterogeneity but not unobserved heterogeneity.
In all applications other than painkillers, Medicare, and France autos, the bulk of the difference in semi-elasticities is driven by heterogeneity in $\alpha$ rather than heterogeneity in $\beta$.

\tab%
{exhibits/tables/variance_gap_pooled.tex}%
{tab:variance-gap}%
{Quantifying random coefficient variances}%
{
  Each entry shows a percentile, pooled over products and markets, of the percent difference between a mixed logit elasticity and the standard logit elasticity with all variances set to zero.
  When adjusting the variances, we always recompute the $\xi_{j}$ terms so that the resulting model still matches observed market shares.
  France autos only has a random price coefficient, so the second set of columns would be equal to zero (mechanically) while the third set of columns would be equal to the first.
  Painkillers has a constant price coefficient, so the second set of columns would be equal to the first, and the third set of columns would be zero.
}

\section{Proofs of Propositions \ref{prop:cross-price} and \ref{prop:cross-price-weighted-average}}%
\label{sec:proofs-cross-price}

\begin{proof}[Proposition \ref{prop:cross-price}]
  Multiplying and dividing by $\Exp[\pi_{j}(\alpha, \beta) \pi_{k}(\alpha, \beta)]$ in the cross-price component of \eqref{eq:cross-price} gives
  \begin{align*}
    \eta^{\star}_{kj}(\bm{p}, \bm{r}, \bm{c}, \bm{\xi})
    =
    \frac{\Exp[\pi_{j}(\alpha, \beta) \pi_{k}(\alpha, \beta)]}{\Exp[\pi_{k}(\alpha, \beta)]}
    \left(
      -\frac{\Exp[\alpha \pi_{j}(\alpha, \beta) \pi_{k}(\alpha, \beta)]}{\Exp[\pi_{j}(\alpha, \beta) \pi_{k}(\alpha, \beta)]}
    \right).
  \end{align*}
  The first factor is the weighted probability term in \eqref{eq:cross-price-ml}.
  We now show that the second factor can be written as a function $\etacross((p_{k} + p_{j})/2, (r_{k} + r_{j})/2)$ that depends only on the average of the characteristics for $j$ and $k$ that have random coefficients.

  The argument uses the same exponential tilting connection developed in Appendix \ref{sec:proofs-tilting} for the own-price elasticities.
  Using the same shorthand notation as in that appendix, we have
  \begin{align*}
    \pi_{j}(v) \pi_{k}(v)
    =
    \pi_{0}(v)^{2}
    \exp(w_{j}'v + \delta_{j})\exp(w_{k}'v + \delta_{k})
  \end{align*}
  so that
  \begin{align*}
    \frac{
      \pi_{j}(v)\pi_{k}(v)
    }{
      \Exp[\pi_{j}(\nu)\pi_{k}(\nu)]
    }
    =
    \frac{
      \pi_{0}(v)^{2}
      \exp( (w_{k} + w_{j})'v)
    }{
      \Exp\left[
        \pi_{0}(\nu)^{2}
        \exp( (w_{k} + w_{j})'\nu)
      \right]
    }.
  \end{align*}
  It follows that
  \begin{align*}
    -\frac{\Exp[\alpha \pi_{j}(\alpha, \beta) \pi_{k}(\alpha, \beta)]}{\Exp[\pi_{j}(\alpha, \beta) \pi_{k}(\alpha, \beta)]}
    =
    -\Exphcross_{w_{k} + w_{j}}[
      \alpha
    ]
    \equiv
    \etacross\left(\frac{w_{k} + w_{j}}{2}\right),
  \end{align*}
  where $\Exphcross_{\omega}$ denotes expectation when $\nu \equiv (\alpha,\beta)$ has density
  \begin{align*}
    \hcross_{\omega}(v)
    \propto
    f(v)
    \pi_{0}(v)^{2}
    \exp(\omega'v).
  \end{align*}
  Note that the densities $\hcross_{\omega}(v)$ form a proper exponential family in the natural parameter $\omega$, with canonical sufficient statistic $v$, base measure $f(v)\pi_{0}(v)^{2}$, and log partition function
  \begin{align*}
    A^{\times}(\omega)
    \equiv
    \log
    \int
    f(v)\pi_{0}(v)^{2}
    \exp(\omega'v)\, dv
    =
    \log\Exp\left[
      \exp(\omega'\nu)\pi_{0}(\nu)^{2}
    \right].
  \end{align*}
\end{proof}

\begin{proof}[Proposition \ref{prop:cross-price-weighted-average}]
  Write the ratio as
  \begin{align}
    \frac{
      \Exp\left[
        \pi_{j}(\nu)
        \frac{
          \pi_{k}(\nu)
        }{
          \Exp[\pi_{k}(\nu)]
        }
      \right]
    }{
      \Exp[\pi_{j}(\nu)]
    }
    =
    \frac{\Exp[\pi_{j}(\nu) \pi_{k}(\nu)]}{\Exp[\pi_{j}(\nu)]\Exp[\pi_{k}(\nu)]}
    =
    1
    +
    \frac{\Cov[\pi_{j}(\nu), \pi_{k}(\nu)]}{\Exp[\pi_{j}(\nu)]\Exp[\pi_{k}(\nu)]}.
    \label{eq:cross-price-rewrite-ratio}
  \end{align}
  A second-order Taylor series expansion of $\pi_{j}(\nu)$ around $\nu = \Exp[\nu]$ gives
  \begin{align}
    \pi_{j}(\nu)
    =
    \pi_{j}(\Exp[\nu])
    +
    \nabla \pi_{j}(\Exp[\nu])'
    \left(\nu - \Exp[\nu]\right)
    +
    \frac{1}{2}
    \left( \nu - \Exp[\nu] \right)'
    \nabla^{2}\pi_{j}(\nu^{\star})
    \left(\nu - \Exp[\nu]\right),
    \label{eq:ts-expansion-cross-price}
  \end{align}
  where $\nu^{\star}$ lies between $\nu$ and $\Exp[\nu]$.
  The gradient of the logit choice probability evaluated at $\Exp[\nu]$ is given by
  \begin{align}
    \nabla \pi_{j}(\Exp[\nu])
    =
    \pi_{j}(\Exp[\nu])
    \left(
      w_{j} - \sum_{m=0}^{J} \pi_{m}(\Exp[\nu]) w_{m}
    \right)
    \equiv
    \pi_{j}(\Exp[\nu])
    \left(
      w_{j} - \tilde{w}
    \right).
    \label{eq:share-gradient}
  \end{align}

  The linear term in \eqref{eq:ts-expansion-cross-price} vanishes under expectation, leaving
  \begin{align}
    \Exp[\pi_{j}(\nu)]
    =
    \pi_{j}(\Exp[\nu])
    +
    \frac{1}{2}\Exp\!\left[
      \left(\nu - \Exp[\nu]\right)'
      \nabla^{2}\pi_{j}(\nu^{\star})
      \left(\nu - \Exp[\nu]\right)
    \right]
    =
    \pi_{j}(\Exp[\nu]) + O(\Var[\nu]).
    \label{eq:cross-price-mean-expansion}
  \end{align}
  Similarly applying \eqref{eq:ts-expansion-cross-price} to both $\pi_{j}(\nu)$ and $\pi_{k}(\nu)$ in the covariance term and using \eqref{eq:share-gradient} gives
  \begin{align}
    \Cov[\pi_{j}(\nu), \pi_{k}(\nu)]
    =
    \pi_{j}(\Exp[\nu])\pi_{k}(\Exp[\nu])
    \left(
      w_{j} - \tilde{w}
    \right)'
    \Var[\nu]
    \left(
      w_{k} - \tilde{w}
    \right)
    +
    O\left(\Exp\normSmall{\nu - \Exp[\nu]}^{3}\right).
    \label{eq:cross-price-covariance-approximation}
  \end{align}
  Substituting \eqref{eq:cross-price-mean-expansion} and \eqref{eq:cross-price-covariance-approximation} into \eqref{eq:cross-price-rewrite-ratio}, we then have
  \begin{align*}
    &\frac{\Exp[\pi_{j}(\nu)\pi_{k}(\nu)]}{\Exp[\pi_{j}(\nu)]\Exp[\pi_{k}(\nu)]} \\
    &\quad
    =
    1
    +
    \frac{
      \pi_{j}(\Exp[\nu])\pi_{k}(\Exp[\nu])
      \left(w_{j} - \tilde{w}\right)'\Var[\nu]\left(w_{k} - \tilde{w}\right)
      + O\left(\Exp\normSmall{\nu - \Exp[\nu]}^{3}\right)
    }{
      \pi_{j}(\Exp[\nu])\pi_{k}(\Exp[\nu])\left(1 + O(\Var[\nu])\right)
    } \\
    &\quad
    =
    1
    +
    \frac{(w_{j} - \tilde{w})'\Var[\nu](w_{k} - \tilde{w})}{1 + O(\Var[\nu])}
    +
    \frac{O(\Exp\normSmall{\nu - \Exp[\nu]}^{3})}{1 + O(\Var[\nu])}
    \approx
    1
    +
    (w_{j} - \tilde{w})'\Var[\nu](w_{k} - \tilde{w}),
  \end{align*}
  which is the stated approximation.
\end{proof}

\section{First-Order Merger Price Effects}%
\label{sec:merger-first-order}

In this appendix, we derive the first-order approximation \eqref{eq:merger-approximation} of the merger price effect.
We also explain how we combine this approximation with our price-only approximation $\etabar(p)$ to produce the approximations shown in Figure \ref{fig:cereal-merger}.

\cite{jaffeweyl2013aejm} derive the following first-order approximation to the price change of product $j$ when the firm that owns product $k$ acquires it:
\begin{align*}
  \Delta p_{j}^{(k \leftarrow j)}
  \approx
  \frac{\partial p_{j}}{\partial \mc_{j}} \upp_{j} + \frac{\partial p_{j}}{\partial \mc_{k}} \upp_{k},
\end{align*}
where $\upp_{j}$ is the upward pricing pressure on product $j$, defined as
\begin{align*}
  \upp_{j}
  \equiv
  (p_{k} - \mc_{k}) \divr_{jk},
  \quad\text{and}\quad
  \divr_{jk}
  \equiv
  -\frac{\partial s_{k}/\partial p_{j}}{\partial s_{j}/\partial p_{j}}
\end{align*}
is the diversion ratio from $j$ to $k$.
The definition of $\upp_{k} \equiv (p_{j} - \mc_{j}) \divr_{kj}$ is symmetric.
Rewriting markups and diversion ratios in terms of elasticities gives
\begin{align*}
  \Delta p_{j}^{(k \leftarrow j)}
  \approx
  \frac{\partial p_{j}}{\partial \mc_{j}}
  \frac{1}{\eta_{j}^{\star}}
  \frac{1}{\eta_{k}^{\star}}
  \frac{\eta^{\star}_{kj}s_{k}}{s_{j}}
  +
  \frac{\partial p_{j}}{\partial \mc_{k}}
  \frac{1}{\eta_{k}^{\star}}
  \frac{1}{\eta_{j}^{\star}}
  \frac{\eta^{\star}_{jk}s_{j}}{s_{k}}.
\end{align*}
The second term is the upward pricing pressure on product $k$, passed through to the price of product $j$, which is negligible in the cereal application.
Ignoring it gives \eqref{eq:merger-approximation} after substituting the expression for $\eta_{kj}^{\star}$ given in Proposition \ref{prop:cross-price}.

To produce the approximation in Figure \ref{fig:cereal-merger}, we use our theory to provide approximations of three terms in \eqref{eq:merger-approximation}.
Assuming that the equilibrium feedback from rival firms adjusting prices is small, we can implicitly differentiate \eqref{eq:markups} to get an approximate expression for pass-through of
\begin{align*}
  \frac{\partial p_{j}}{\partial \mc_{j}}
  \approx
  \left(
    1 - \frac{\frac{d}{dp}\etabar(p_{j})}{\etabar(p_{j})^{2}}
  \right)^{-1}
  =
  \left(
    1
    -
    \frac{\Varh_{p_{j}, \bar{r}}[\alpha]}{\Exph_{p_{j}, \bar{r}}[\alpha]^{2}}
  \right)^{-1},
\end{align*}
where the final equality uses Lemma \ref{lem:exp-family-cumulants}, as in the proof of Proposition \ref{prop:quadratic-approximation}, applied to $\etabar(p) \equiv \eta(p, \bar{r})$.
From \eqref{eq:cross-price} and Lemma \ref{lem:share-weighted-equals-exponential}, we also have that
\begin{align*}
  \frac{s_{k}\eta^{\star}_{kj}}{s_{j}}
  =
  -\frac{s_{k}\Exp[\alpha\pi_{j}(\alpha, \beta)\pi_{k}(\alpha, \beta)]}{\Exp[\pi_{k}(\alpha, \beta)]\Exp[\pi_{j}(\alpha, \beta)]}
  =
  -\Exph_{p_{j}, r_{j}}[\alpha\pi_{k}(\alpha, \beta)],
\end{align*}
which we evaluate at $r_{j} = \bar{r}$ to get a function of only $p_{j}$.
The markup term is approximated directly by replacing $\eta_{j}^{\star}$ by $\etabar(p_{j})$.
We leave $1/\eta_{k}^{\star}$ exact, because it does not depend on the acquired product $j$, so it stays fixed across the x-axis in Figure \ref{fig:cereal-merger}.

\section{Additional Details for Section \ref{sec:toothpaste}}
\label{sec:toothpaste-details}

This appendix provides additional details for the analysis in Section \ref{sec:toothpaste} that compares mixed logit estimates to linear IV estimates.

\subsection{Nonparametric interpretation of linear IV estimands}
\label{sec:lineariv-interpretation}

This appendix contains a derivation of the weighted average representation \eqref{eq:lineariv-adjacent-walds} for the product-specific linear IV estimands discussed in Section \ref{sec:toothpaste-lineariv}.
The derivation uses familiar arguments from the literature on instrumental variables with heterogeneous treatment effects \citep{imbensangrist1994e, angristimbens1995jotasa, mogstadtorgovitsky2024hole}.

We begin by decomposing the linear IV estimand into a weighted average of Wald estimands.
Let $y_{jt}(\bm{p}) \equiv \log(s_{jt}/s_{0t})(\bm{p})$ denote the log share ratio as a function of the price vector, and let $y_{jt} \equiv \log (s_{jt}/s_{0t})$ denote its observed value at the realized prices.
Then an argument from \citet[][Theorem 2]{angristimbens1995jotasa} shows that
\begin{align}
  \iv_{j}
  = \frac{\Covt[y_{jt}, z_{\ell(j)t}]}{\Covt[p_{jt}, z_{\ell(j)t}]}
  =
  \sum_{a=2}^{n_{\ell(j)}}
  \varphi_{j}^{a}
  \wald_{j}^{a},
  \label{eq:appendix-iv-as-weighted-wald}
\end{align}
where $\Covt$ is covariance over markets in the same way that $\Expt$ is expectation over markets.
The Wald estimand is defined as
\begin{align*}
  \wald_{j}^{a}
  \equiv
  \frac{
    \Expt[y_{jt} \vert z_{\ell(j)t} = z_{\ell(j)}^{a}] - \Expt[y_{jt} \vert z_{\ell(j)t} = z_{\ell(j)}^{a-1}]
  }{
    \Expt[p_{jt} \vert z_{\ell(j)t} = z_{\ell(j)}^{a}] - \Expt[p_{jt} \vert z_{\ell(j)t} = z_{\ell(j)}^{a-1}]
  },
\end{align*}
and the weights $\varphi_{j}^{a}$ on each Wald estimand are defined as
\begin{align}
  \varphi_{j}^{a}
  \equiv
  \frac{
    \Covt[z_{\ell(j)t}, \IndicSmall{z_{\ell(j)t} \geq z_{\ell(j)}^{a}}]
    \left(
      \Expt[p_{jt} \vert z_{\ell(j)t} = z_{\ell(j)}^{a}]
      -
      \Expt[p_{jt} \vert z_{\ell(j)t} = z_{\ell(j)}^{a - 1}]
    \right)
  }{
    \sum_{e=2}^{n_{\ell(j)}}
    \Covt[z_{\ell(j)t}, \IndicSmall{z_{\ell(j)t} \geq z_{\ell(j)}^{e}}]
    \left(
      \Expt[p_{jt} \vert z_{\ell(j)t} = z_{\ell(j)}^{e}]
      -
      \Expt[p_{jt} \vert z_{\ell(j)t} = z_{\ell(j)}^{e - 1}]
    \right)
  }.
  \label{eq:wald-weight-def}
\end{align}

Next, we interpret each Wald estimand through the lens of the general nonparametric demand model.
Random assignment and exclusion, together with the assumption that line $\ell(j)$'s assignment does not affect the prices of other lines, imply that
\begin{align*}
  \Expt[y_{jt} \vert z_{\ell(j)t} = z]
  =
  \Expt\left[
    y_{jt}\left(
      \bm{p}_{\ell(j)t}(z),
      \bm{p}_{-\ell(j)t}
    \right)
  \right].
\end{align*}
Similarly for the average price,
\begin{align*}
  \Expt[p_{jt} \vert z_{\ell(j)t} = z]
  =
  \Expt[p_{jt}(z)].
\end{align*}
It follows that
\begin{align*}
  \wald_{j}^{a}
  =
  \frac{
    \Expt\left[
      y_{jt}\left(\bm{p}_{\ell(j)t}(z_{\ell(j)}^{a}), \bm{p}_{-\ell(j)t}\right)
      -
      y_{jt}\left(\bm{p}_{\ell(j)t}(z_{\ell(j)}^{a-1}), \bm{p}_{-\ell(j)t}\right)
    \right]
  }{
    \Expt\left[
      p_{jt}(z_{\ell(j)}^{a})
      -
      p_{jt}(z_{\ell(j)}^{a-1})
    \right]
  }.
\end{align*}
Multiplying and dividing allows us to rewrite this as a single weighted average of arc semi-elasticities:
\begin{align}
  \wald_{j}^{a}
  =
  \Expt\left[
    \frac{
      \left(
        p_{jt}(z_{\ell(j)}^{a}) - p_{jt}(z_{\ell(j)}^{a-1})
      \right)
    }{
      \Expt\left[
        p_{jt}(z_{\ell(j)}^{a})
        -
        p_{jt}(z_{\ell(j)}^{a-1})
      \right]
    }
    \etaarc_{jt}^{a}
  \right],
  \label{eq:each-wald-arc-semi-elasticity}
\end{align}
where the arc semi-elasticity is
\begin{align*}
  \etaarc_{jt}^{a}
  \equiv
  \frac{
    y_{jt}\left(\bm{p}_{\ell(j)t}(z_{\ell(j)}^{a}), \bm{p}_{-\ell(j)t}\right)
    -
    y_{jt}\left(\bm{p}_{\ell(j)t}(z_{\ell(j)}^{a-1}), \bm{p}_{-\ell(j)t}\right)
  }{
    p_{jt}(z_{\ell(j)}^{a})
    -
    p_{jt}(z_{\ell(j)}^{a-1})
  },
\end{align*}
assuming that $p_{jt}(z_{\ell(j)}^{a}) \neq p_{jt}(z_{\ell(j)}^{a-1})$.\footnote{
  In cases where $p_{jt}(z_{\ell(j)}^{a}) = p_{jt}(z_{\ell(j)}^{a-1})$, the weight in \eqref{eq:each-wald-arc-semi-elasticity} is also zero.
  This is simply a consequence of multiplying and dividing by this quantity, and it means that \eqref{eq:each-wald-arc-semi-elasticity} can be read without qualification as long as we interpret $\etaarc_{jt}^{a} = 0$ whenever $p_{jt}(z_{\ell(j)}^{a}) = p_{jt}(z_{\ell(j)}^{a-1})$.
}

Finally, we substitute \eqref{eq:each-wald-arc-semi-elasticity} into \eqref{eq:appendix-iv-as-weighted-wald} and rearrange the order of summation and expectation to obtain
\begin{align*}
  \iv_{j}
  =
  \Expt\left[
    \sum_{a=2}^{n_{\ell(j)}}
    \frac{
      \varphi_{j}^{a}
      \left(
        p_{jt}(z_{\ell(j)}^{a}) - p_{jt}(z_{\ell(j)}^{a-1})
      \right)
    }{
      \Expt\left[
        p_{jt}(z_{\ell(j)}^{a})
        -
        p_{jt}(z_{\ell(j)}^{a-1})
      \right]
    }
    \etaarc_{jt}^{a}
  \right]
  \equiv
  \Expt\left[
    \sum_{a=2}^{n_{\ell(j)}}
    \omega_{jt}^{a}
    \etaarc_{jt}^{a}
  \right],
\end{align*}
which coincides with the definition of $\omega_{jt}^{a}$ given in \eqref{eq:lineariv-weights-def}.
To see that the weights integrate to one, note that $\varphi_{j}^{a}$ is non-stochastic and sums to one, while the remaining component, $\omega_{jt}^{a}/\varphi_{j}^{a}$, has mean one across markets.
The weights $\omega_{jt}^{a}$ are non-negative if larger assigned prices do not lead to smaller posted prices, that is, if $p_{jt}(z_{\ell(j)}^{a}) \geq p_{jt}(z_{\ell(j)}^{a-1})$ for every market and every $a$.
This makes the second factor of $\omega_{jt}^{a}$ non-negative directly.
Averaging over markets, it makes the first-stage differences in \eqref{eq:wald-weight-def} non-negative as well.
The covariances in \eqref{eq:wald-weight-def} are non-negative because the instrument values are indexed in increasing order.

\subsection{Specification test}
\label{sec:overid-test}

This appendix explains how we implement the formal statistical tests referenced in Section \ref{sec:toothpaste-lineariv-vs-ml}.
Let $\ivest_{j}$ denote the linear IV estimator.
Let $\mlivest_{j}$ denote a mixed logit estimator of the IV estimand \eqref{eq:lineariv-adjacent-walds}, assuming that the role of compliance is small as discussed in the main text.
Under weak statistical conditions, $\ivest_{j}$ will be consistent for $\iv_{j}$.
If the parametric assumptions underlying the mixed logit are correct, then $\mlivest_{j}$ will also be consistent for $\iv_{j}$.
Our test statistic is the difference $\hat{T}_{j} \equiv \ivest_{j} - \mlivest_{j}$.

The variance of each $\hat{T}_{j}$ depends on the variances of $\ivest_{j}$ and $\mlivest_{j}$ as well as their covariance.
Let $\Sigmaivhat_{j}$ denote the estimated variance of the first estimator, which we construct through standard cluster-robust estimation, and let $\Sigmamlhat_{j}$ denote the estimated variance of the second estimator, which we construct using the parametric bootstrap routine in \texttt{pyblp} with $199$ bootstrap draws.

We use two approaches to getting an upper bound on the variance of each $\hat{T}_{j}$, which we denote by $\Sigmahat_{j}$.
Our first approach is to assume that the correlation between each $\ivest_{j}$ and $\mlivest_{j}$ is non-negative, which seems reasonable under the null hypothesis that both are consistent, because both estimators are constructed from the same underlying data.
This results in taking $\Sigmahat_{j} = \Sigmaivhat_{j} + \Sigmamlhat_{j}$.
Our second approach is to use a Cauchy-Schwarz inequality; this requires no additional assumptions and results in taking $\Sigmahat_{j} = \bigl( (\Sigmaivhat_{j})^{1/2} + (\Sigmamlhat_{j})^{1/2} \bigr)^{2}$.
If $\Sigmahat_{j}$ is too large, then the tests that we conduct will still be valid, just conservative.

We implement single-product tests using an asymptotic t-test with test statistic $\hat{T}_{j}/\Sigmahat_{j}^{1/2}$, which we compare against standard normal critical values.
We implement the joint product tests using a Bonferroni correction applied to the combination of the single-product tests when based on the always-valid Cauchy-Schwarz bound.
Table \ref{tab:overid-test} gives the full results of the tests.
A large proportion of single-product tests reject across all specifications, even when using the highly conservative Cauchy-Schwarz variance bound.
The joint test rejects at any conventional significance level across all specifications, despite using the conservative Cauchy-Schwarz variance bound and a conservative Bonferroni correction.
Panels B and C show that restricting attention to products with higher compliance does not change these conclusions.

\subsection{Monte Carlo simulation}
\label{sec:monte-carlo}

We specify a class of data-generating processes designed to mimic the main features of the toothpaste application.
We start from a generalization of \eqref{eq:linear_utility} that allows $\alpha_{ij}$ to depend on $j$ as well as $i$.
The $c_{j}$ are product fixed effects with constant coefficients $\gamma$.
We collapse the non-price characteristics with random coefficients into a single variable $r_{j}$ that does not vary by market, with $\beta_{i}$ a mean-zero normal with standard deviation $1.2$.
We take $J = 20$ products, organized into $10$ lines as in the pricing test, where both products in a line always have the same price.
Each line $\ell$ has base price $\zbase_{\ell}$ taken on a uniform grid $[2, 5]$ and $n_{\ell} = 3$ assigned price points equal to $0.85 \zbase_{\ell}$, $\zbase_{\ell}$, and $1.15 \zbase_{\ell}$, assigned independently across lines and markets with equal probability.
We take $\xi_{jt}$ to be drawn from a mean-zero normal with standard deviation $0.25$.

We consider three data-generating processes (DGPs) that differ only in the distribution of the price coefficient:
\begin{itemize}
  \item \emph{DGP 1: Independent random coefficients:} $\alpha_{ij} = \alpha_{i}$ is independent of $\beta_{i}$ and has a normal distribution with mean $-1.2$ and standard deviation $0.4$.
  \item \emph{DGP 2: Correlated random coefficients:} $\alpha_{ij} = \alpha_{i}$ has the same marginal distribution as the independent specification, but now $\alpha_{i}$ and $\beta_{i}$ have correlation $-0.8$.
  \item \emph{DGP 3: Product-specific price coefficients:} We draw $a_{j}$ for $j = 1,\ldots,J$ from a standard normal distribution and regress it against $r_{j}$, $\zbase_{\ell(j)}$, and a constant.
    Let $\upsilon_{j}$ denote the residual, scaled so that the standard deviation of $\upsilon_{j}$ across $j = 1,\ldots,20$ is equal to $0.5$.
    Then we set $\alpha_{ij} = -1.2 + \upsilon_{j}$.
\end{itemize}
In each case, we calibrate the product fixed-effect coefficients $\gamma$ so that market shares at the middle price point are identical across the three DGPs when the random coefficients are set to their means.

\tab[\footnotesize]%
{exhibits/tables/mc_falsification_synthetic.tex}%
{tab:mc-synthetic}%
{Monte Carlo results}%
{
  Results are based on $500$ replications with $199$ bootstraps per replication.
  The first set of columns shows the absolute bias for $\iv_{j}$, the standard deviation, and the root mean-squared error, averaged over products.
  The second set of columns shows the rejection rate of the joint test discussed in Appendix \ref{sec:overid-test}.
  The third set of columns shows the R-squared with the linear IV estimator, with the average and standard deviation being over simulations.
  The mixed logit specifications are estimated by one-step GMM with the following instruments: assigned price, its square, its interaction with $r_{j}$, and the sums across rival products of their assigned prices and interactions with $r_{j}$.
}

Table \ref{tab:mc-synthetic} reports the performance of estimators of $\iv_{j}$ based on mixed logits with independent and correlated random coefficients, as well as the linear IV estimator for comparison.
The statistics are based on $500$ Monte Carlo replications with $T = 300$ markets.
The linear IV estimator is centered on $\iv_{j}$ in every DGP.
The mixed logit estimators are centered on $\iv_{j}$ only when they are correctly specified.
In DGP 2, the mixed logit estimator with correlated random coefficients is centered on $\iv_{j}$, but the misspecified estimator with independent random coefficients is centered away from it.
In DGP 3, both mixed logit estimators are centered away from $\iv_{j}$.

The second set of columns in Table \ref{tab:mc-synthetic} shows the properties of the joint specification test discussed in Appendix \ref{sec:overid-test}.
The test rejects at close to the nominal rate when using the infeasible oracle (true) standard deviation of the test statistic and is conservative when using the feasible Cauchy-Schwarz bound on the standard error.
When the mixed logit model is incorrectly specified, both the feasible and infeasible versions of the test tend to reject, with the feasible Cauchy-Schwarz version being less powerful, as expected.
The third set of columns in Table \ref{tab:mc-synthetic} shows that the R-squared between the mixed logit estimates and the linear IV estimates is high when the mixed logit model is correctly specified, but drops when it is incorrectly specified.
In DGP 3, the R-squareds for both mixed logit models are close to zero, similar to the empirical finding in Figure \ref{fig:toothpaste-arc-vs-arc}.

The bottom two sets of rows in Table \ref{tab:mc-synthetic} add non-compliance to DGP 1.
A proportion $\rho$ of stores (markets) that are assigned a low or high price comply; if they do not, then they post the middle price.
Stores assigned to the middle price always comply, so that the overall compliance rate is $(1 + 2\rho)/3$.
We set $\rho = .9$, which corresponds approximately to the compliance rate observed in the pricing test (Table \ref{tab:compliance-toothpaste}).
We consider two forms of non-compliance.
In the first, non-compliance is exogenous and random.
In the second, non-compliance is chosen deterministically to be as adversarial as possible: within each line and each direction of assigned price change, the $1-\rho$ proportion of non-complying markets are taken to be those whose true arc semi-elasticities for that price change (averaged over both products in the line) would be the most negative.
The results show that non-compliance has almost no effect in either case.
Intuitively, this is because the arc semi-elasticities created from a mixed logit model tend to be close to homogeneous across markets, since the mild nonlinearity of the logit functional form ensures that the heterogeneity created by the $\xi_{jt}$ terms is nearly differenced out.

\subsection{Bounds that account for non-compliance}
\label{sec:bounds}

In this appendix, we bound the discrepancy between the actual IV estimand, $\iv_{j}$, and what the IV estimand would be under full compliance, $\fc{\iv}_{j}$.
The former is always estimated by the linear IV estimator.
The latter is what would be estimated by a correctly specified mixed logit estimator of $\iv_{j}$ that is premised on full compliance.
The bounds allow us to quantify the difference between $\iv_{j}$ and $\fc{\iv}_{j}$ that could be created by non-compliance.

The full compliance estimand is defined as
\begin{align*}
  \fc{\iv}_{j}
  \equiv
  \sum_{a=2}^{n_{\ell(j)}}
  \fc{\varphi}_{j}^{a}
  \fc{\wald}_{j}^{a},
\end{align*}
with the full-compliance weights and full-compliance Wald estimands defined as
\begin{align*}
  \fc{\varphi}_{j}^{a}
  &\equiv
  \left(
    \frac{
      \Covt[z_{\ell(j)t}, \IndicSmall{z_{\ell(j)t} \geq z_{\ell(j)}^{a}}]
      \left(
        z_{\ell(j)}^{a}
        -
        z_{\ell(j)}^{a-1}
      \right)
    }{
      \sum_{e=2}^{n_{\ell(j)}}
      \Covt[z_{\ell(j)t}, \IndicSmall{z_{\ell(j)t} \geq z_{\ell(j)}^{e}}]
      \left(
        z_{\ell(j)}^{e}
        -
        z_{\ell(j)}^{e - 1}
      \right)
    }
  \right) \\
  \text{and}
  \quad
  \fc{\wald}_{j}^{a}
  &\equiv
  \frac{
    \Expt\left[
      y_{jt}(\bm{z}_{\ell(j)}^{a}, \bm{p}_{-\ell(j)t})
      -
      y_{jt}(\bm{z}_{\ell(j)}^{a-1}, \bm{p}_{-\ell(j)t})
    \right]
  }{
    \left(
      z_{\ell(j)}^{a}
      -
      z_{\ell(j)}^{a-1}
    \right)
  },
\end{align*}
using $\bm{z}_{\ell(j)}^{a}$ to denote the vector with price $z_{\ell(j)}^{a}$ for all products in line $\ell(j)$.
The difference between $\fc{\iv}_{j}$ and $\iv_{j}$ is simply that the stochastic $p_{jt}(z_{\ell(j)}^{a})$ and $p_{jt}(z_{\ell(j)}^{a-1})$ have been replaced everywhere by the deterministic $z_{\ell(j)}^{a}$ and $z_{\ell(j)}^{a-1}$ in both the weights $\fc{\varphi}_{j}^{a}$ and the Wald estimands $\fc{\wald}_{j}^{a}$.
Letting $Y_{jt}(p) \equiv y_{jt}(p\bm{1}_{\ell(j)}, \bm{p}_{-\ell(j)t})$ for shorthand, the full-compliance estimand is related to the Wald estimand through
\begin{align}
  \fc{\wald}_{j}^{a}
  &=
  \left(
    \frac{
      \Expt\left[
        p_{jt}(z_{\ell(j)}^{a})
        -
        p_{jt}(z_{\ell(j)}^{a-1})
      \right]
    }{
      z_{\ell(j)}^{a}
      -
      z_{\ell(j)}^{a-1}
    }
  \right)
  \left(
    \frac{
      \Expt\left[
        Y_{jt}(z_{\ell(j)}^{a})
        -
        Y_{jt}(z_{\ell(j)}^{a-1})
      \right]
    }{
      \Expt\left[
        p_{jt}(z_{\ell(j)}^{a})
        -
        p_{jt}(z_{\ell(j)}^{a-1})
      \right]
    }
  \right)
  \notag \\
  &=
  \left(
    \frac{
      \Expt\left[
        p_{jt}(z_{\ell(j)}^{a})
        -
        p_{jt}(z_{\ell(j)}^{a-1})
      \right]
    }{
      z_{\ell(j)}^{a}
      -
      z_{\ell(j)}^{a-1}
    }
  \right)
  \left(
    \wald_{j}^{a}
    +
    \frac{
      \Delta_{j}^{a-1}
      -
      \Delta_{j}^{a}
    }{
      \Expt\left[
        p_{jt}(z_{\ell(j)}^{a})
        -
        p_{jt}(z_{\ell(j)}^{a-1})
      \right]
    }
  \right)
  \notag \\
  &\equiv
  \left(
    \frac{
      \fs_{j}^{a}
    }{
      \fc{\fs}_{j}^{a}
    }
  \right)
  \left(
    \wald_{j}^{a}
    +
    \frac{
      \Delta_{j}^{a-1}
      -
      \Delta_{j}^{a}
    }{
      \fs_{j}^{a}
    }
  \right),
  \label{eq:wald-and-fcwald}
\end{align}
where we have defined
\begin{align*}
  \fc{\fs}_{j}^{a}
  &\equiv
  z_{\ell(j)}^{a}
  -
  z_{\ell(j)}^{a-1},
  \\
  \fs_{j}^{a}
  &\equiv
  \Expt[p_{jt} \vert z_{\ell(j)t} = z_{\ell(j)}^{a}]
  -
  \Expt[p_{jt} \vert z_{\ell(j)t} = z_{\ell(j)}^{a-1}]
  =
  \Expt\left[
    p_{jt}(z_{\ell(j)}^{a})
    -
    p_{jt}(z_{\ell(j)}^{a-1})
  \right], \\
  \text{and}
  \quad
  \Delta_{j}^{a}
  &\equiv
  \Expt\left[
    y_{jt}
    \vert
    z_{\ell(j)t}
    =
    z_{\ell(j)}^{a}
  \right]
  -
  \Expt\left[
    Y_{jt}(z_{\ell(j)}^{a})
  \right]
  =
  \Expt\left[
    Y_{jt}(p_{jt}(z_{\ell(j)}^{a}))
    -
    Y_{jt}(z_{\ell(j)}^{a})
  \right],
\end{align*}
noting that the latter two definitions depend on exclusion, exogeneity, and the assumption that the assignment of line $\ell(j)$ does not affect the prices of other lines.

The only quantities in \eqref{eq:wald-and-fcwald} that are not point identified from the data are $\Delta_{j}^{a}$ and $\Delta_{j}^{a-1}$.
We bound these quantities by maintaining the following a priori bound on the arc elasticity of product $j$ with respect to its line price:
\begin{align}
  -\epsub
  \leq
  \frac{
    Y_{jt}(p)
    -
    Y_{jt}(p')
  }{
    \log(p) - \log(p')
  }
  \leq
  0,
  \label{eq:elasticity-bound}
\end{align}
for every market $t$ and all $p \neq p'$ in the range spanned by the assigned and posted prices of line $\ell(j)$, where $\epsub$ is an assumed upper bound (in magnitude) on the arc elasticity.
Using \eqref{eq:elasticity-bound}, we can say that if $p_{jt}(z_{\ell(j)}^{a}) \geq z_{\ell(j)}^{a}$, then
\begin{align*}
  0
  \geq
  Y_{jt}(p_{jt}(z_{\ell(j)}^{a}))
  -
  Y_{jt}(z_{\ell(j)}^{a})
  \geq
  -\epsub
  \left(
    \log(p_{jt}(z_{\ell(j)}^{a}))
    -
    \log(z_{\ell(j)}^{a})
  \right),
\end{align*}
and similarly if $p_{jt}(z_{\ell(j)}^{a}) \leq z_{\ell(j)}^{a}$, then
\begin{align*}
  0
  \leq
  Y_{jt}(p_{jt}(z_{\ell(j)}^{a}))
  -
  Y_{jt}(z_{\ell(j)}^{a})
  \leq
  \epsub
  \left(
    \log(z_{\ell(j)}^{a})
    -
    \log(p_{jt}(z_{\ell(j)}^{a}))
  \right).
\end{align*}
The two cases together can be expressed jointly as
\begin{align*}
  Y_{jt}(p_{jt}(z_{\ell(j)}^{a}))
  -
  Y_{jt}(z_{\ell(j)}^{a})
  &\geq
  -\epsub
  \max
  \left\{
    0,\,
    \log(p_{jt}(z_{\ell(j)}^{a}))
    -
    \log(z_{\ell(j)}^{a})
  \right\} \\
  \text{and}
  \quad
  Y_{jt}(p_{jt}(z_{\ell(j)}^{a}))
  -
  Y_{jt}(z_{\ell(j)}^{a})
  &\leq
  \epsub
  \max
  \left\{
    0,\,
    \log(z_{\ell(j)}^{a})
    -
    \log(p_{jt}(z_{\ell(j)}^{a}))
  \right\}.
\end{align*}
Taking expectation, we get that
\begin{align}
  \label{eq:wald-numerator-bounds}
  -\epsub
  \chi_{j-}^{a}
  \leq
  \Delta_{j}^{a}
  &\equiv
  \Expt\left[
    Y_{jt}(p_{jt}(z_{\ell(j)}^{a}))
    -
    Y_{jt}(z_{\ell(j)}^{a})
  \right]
  \leq
  \epsub
  \chi_{j+}^{a}, \\
  \text{where}
  \quad
  \chi_{j+}^{a}
  &\equiv
  \Expt\left[
    \max\left\{
      0,\,
      \log(z_{\ell(j)}^{a}) - \log(p_{jt}(z_{\ell(j)}^{a}))
    \right\}
  \right]\notag \\
  \text{and}
  \quad
  \chi_{j-}^{a}
  &\equiv
  \Expt\left[
    \max\left\{
      0, \,
      \log(p_{jt}(z_{\ell(j)}^{a})) - \log(z_{\ell(j)}^{a})
    \right\}
  \right].\notag
\end{align}
Substituting \eqref{eq:wald-numerator-bounds} into \eqref{eq:wald-and-fcwald} yields the bounds
\begin{align*}
  \fc{\wald}_{j}^{a}
  &\geq
  \left(
    \frac{
      \fs_{j}^{a}
    }{
      \fc{\fs}_{j}^{a}
    }
  \right)
  \left(
    \wald_{j}^{a}
    -
    \epsub\left(
      \frac{
        \chi_{j-}^{a-1}
        +
        \chi_{j+}^{a}
      }{
        \fs_{j}^{a}
      }
    \right)
  \right)
  \equiv
  \fc{\wald}_{j-}^{a}
  \\
  \text{and}
  \quad
  \fc{\wald}_{j}^{a}
  &\leq
  \left(
    \frac{
      \fs_{j}^{a}
    }{
      \fc{\fs}_{j}^{a}
    }
  \right)
  \left(
    \wald_{j}^{a}
    +
    \epsub\left(
      \frac{
        \chi_{j+}^{a-1}
        +
        \chi_{j-}^{a}
      }{
        \fs_{j}^{a}
      }
    \right)
  \right)
  \equiv
  \fc{\wald}_{j+}^{a},
\end{align*}
which can be estimated from the data given a choice for $\epsub$.
The full-compliance IV weights $\fc{\varphi}_{j}^{a}$ are point identified and non-negative, so the bounds on the Wald estimand immediately transfer into bounds on $\fc{\iv}_{j}$:
\begin{align*}
  \sum_{a=2}^{n_{\ell(j)}}
  \fc{\varphi}_{j}^{a}
  \fc{\wald}_{j-}^{a}
  \leq
  \fc{\iv}_{j}
  \leq
  \sum_{a=2}^{n_{\ell(j)}}
  \fc{\varphi}_{j}^{a}
  \fc{\wald}_{j+}^{a}.
\end{align*}

We specify $\epsub$ conservatively to be $5$, considerably larger than any own-price elasticities estimated in the toothpaste data with the mixed logit model, and also larger than any of the individual linear IV estimates.
Even under this conservative choice, the mixed logit estimates do not lie within the bounds for 61\% of the products in Specification 3 and for 56\% of the products in Specification 5.
This suggests that non-compliance cannot explain the discrepancies found between the mixed logit and linear IV estimates.

\section{Additional Exhibits}
\label{sec:additional-exhibits}

\fig[0.93\textwidth][H]{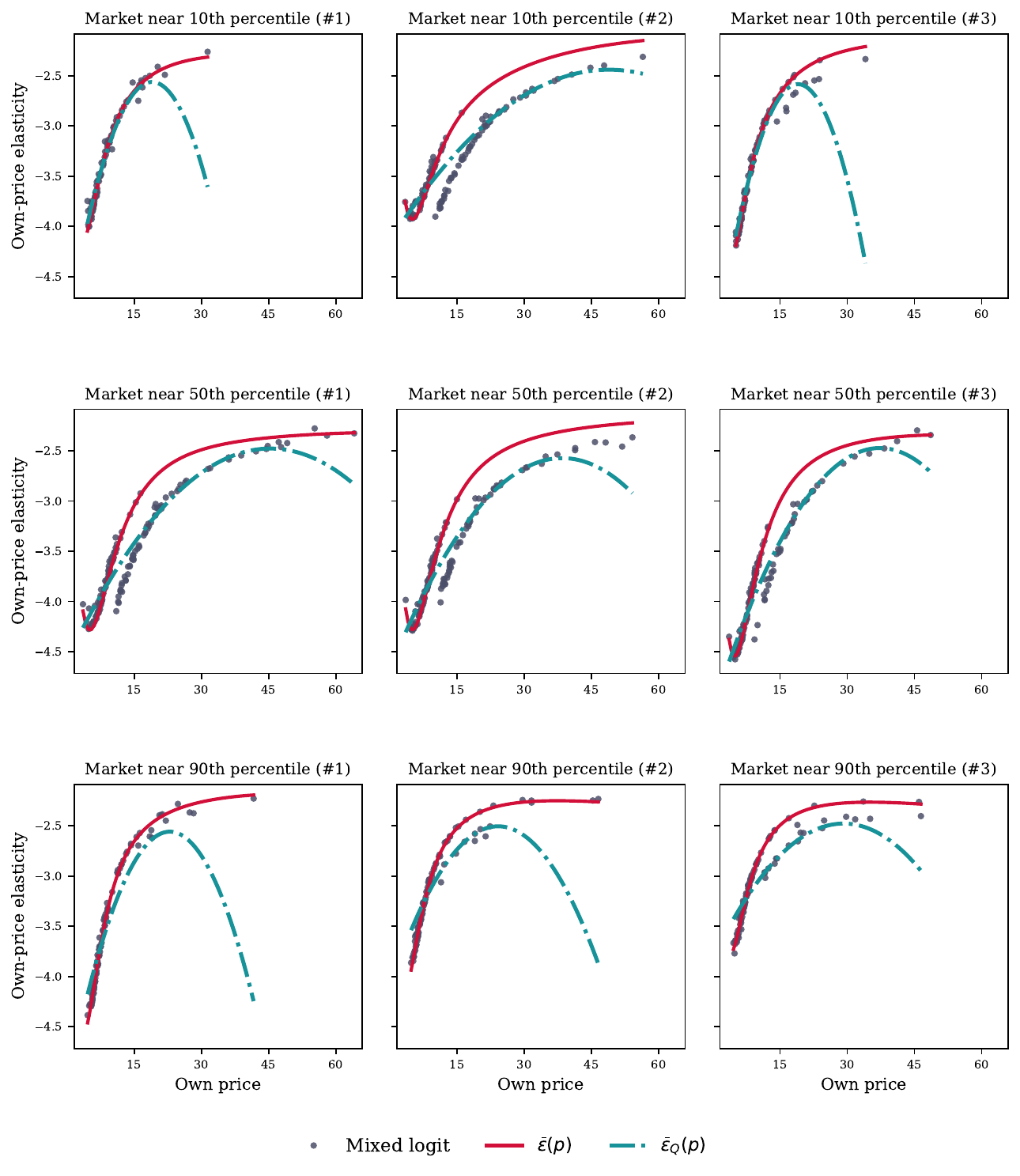}%
{fig:blp-nine-cell}%
{Elasticities for nine markets (US autos 1971--1990)}%
{%
  Actual elasticities against the price-only approximation $\epsilonbar(p)$ and the quadratic price-only approximation $\epsilonbarquad(p)$.
  The nine markets are the three closest to each of the 10th, 50th, and 90th percentiles of the market average (over products) relative error of the quadratic price-only approximation $\epsilonbarquad$.
}

\fig[0.93\textwidth][H]{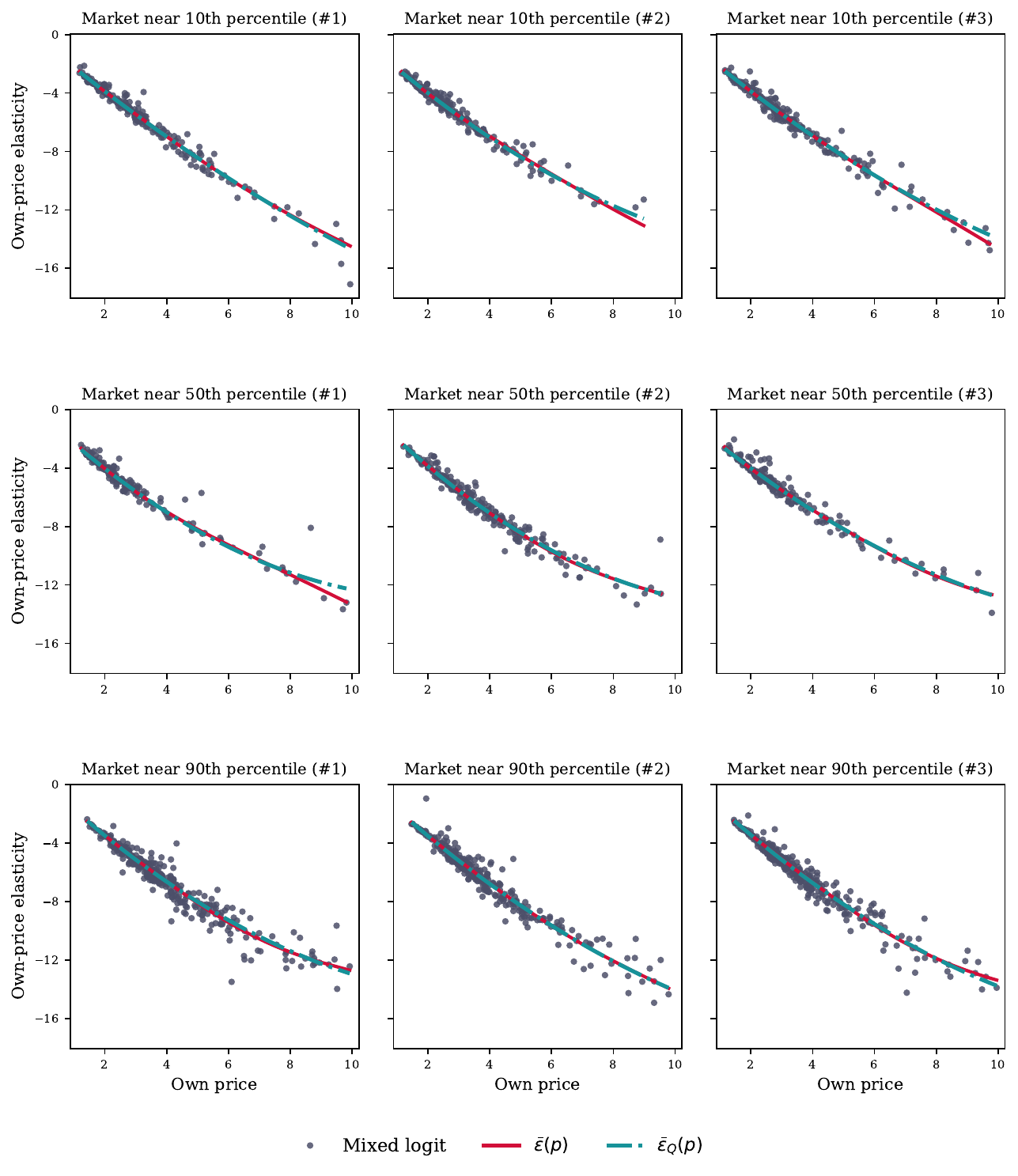}%
{fig:gmy-nine-cell}%
{Elasticities for nine markets (US autos 1980--2018)}%
{%
  See notes for Figure \ref{fig:blp-nine-cell}.
}

\fig[0.93\textwidth][H]{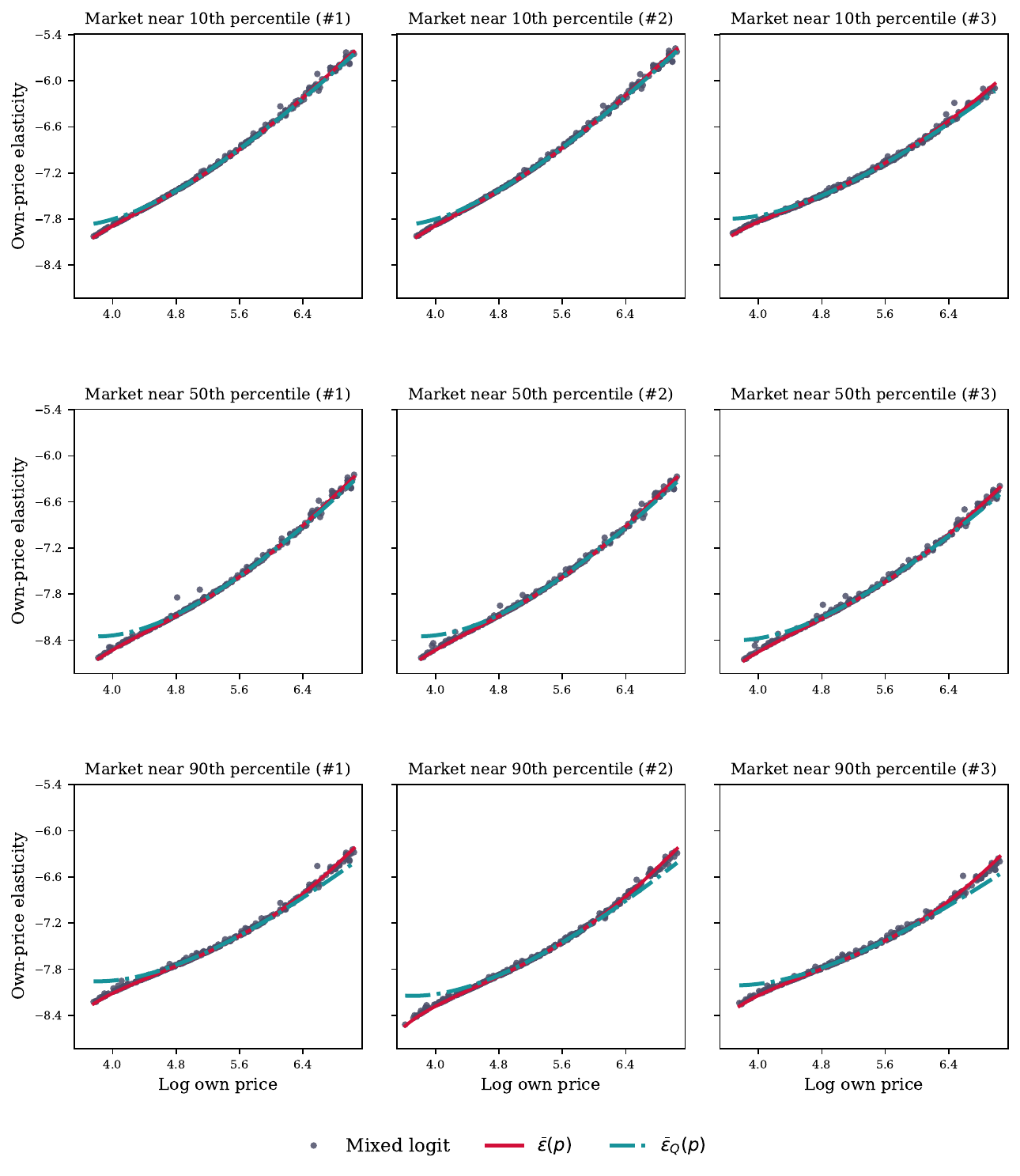}%
{fig:china-nine-cell}%
{Elasticities for nine markets (China autos)}%
{%
  See notes for Figure \ref{fig:blp-nine-cell}.
}

\fig[0.93\textwidth][H]{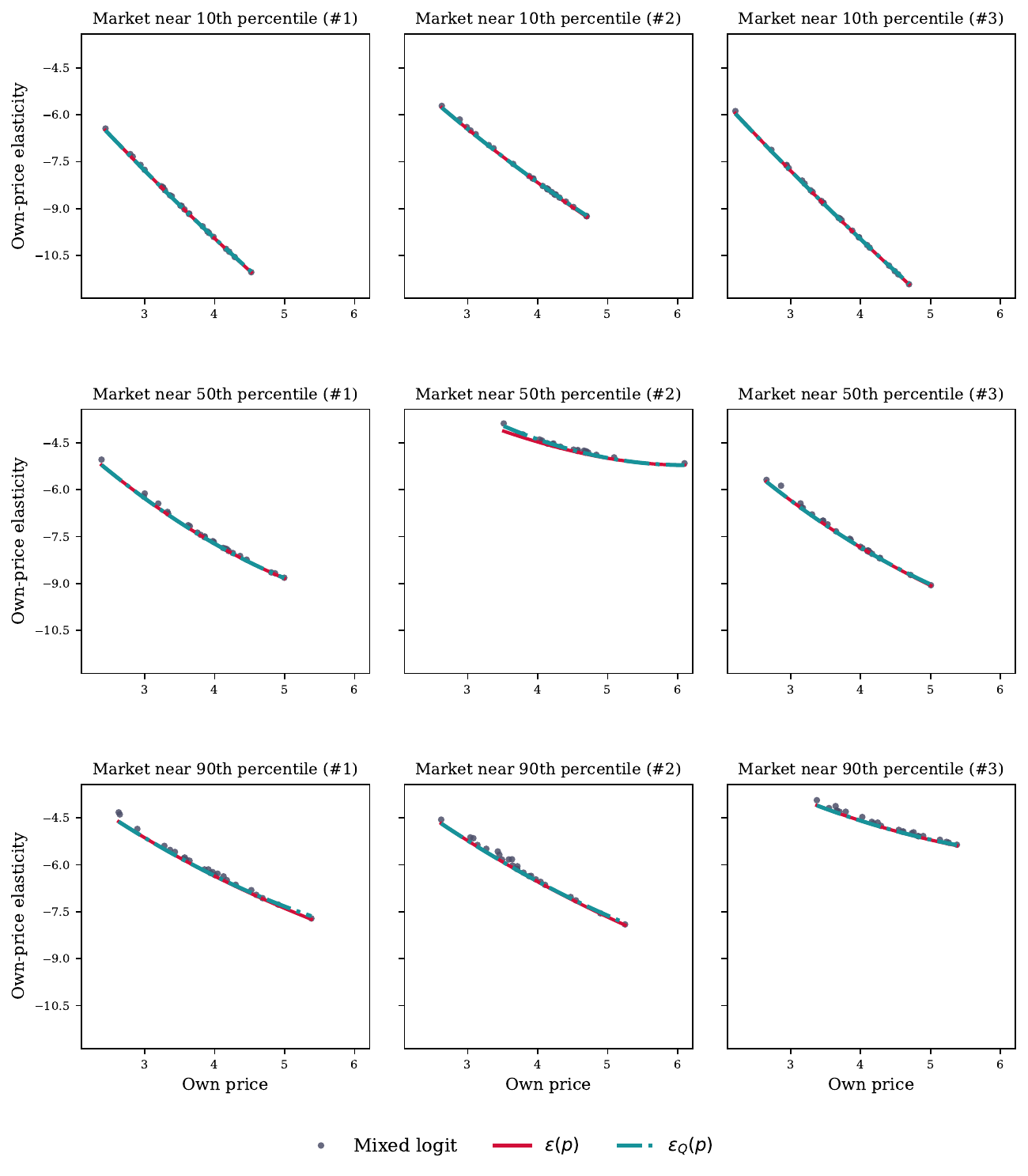}%
{fig:france-nine-cell}%
{Elasticities for nine markets (France autos)}%
{%
  See notes for Figure \ref{fig:blp-nine-cell}.
}

\fig[0.93\textwidth][H]{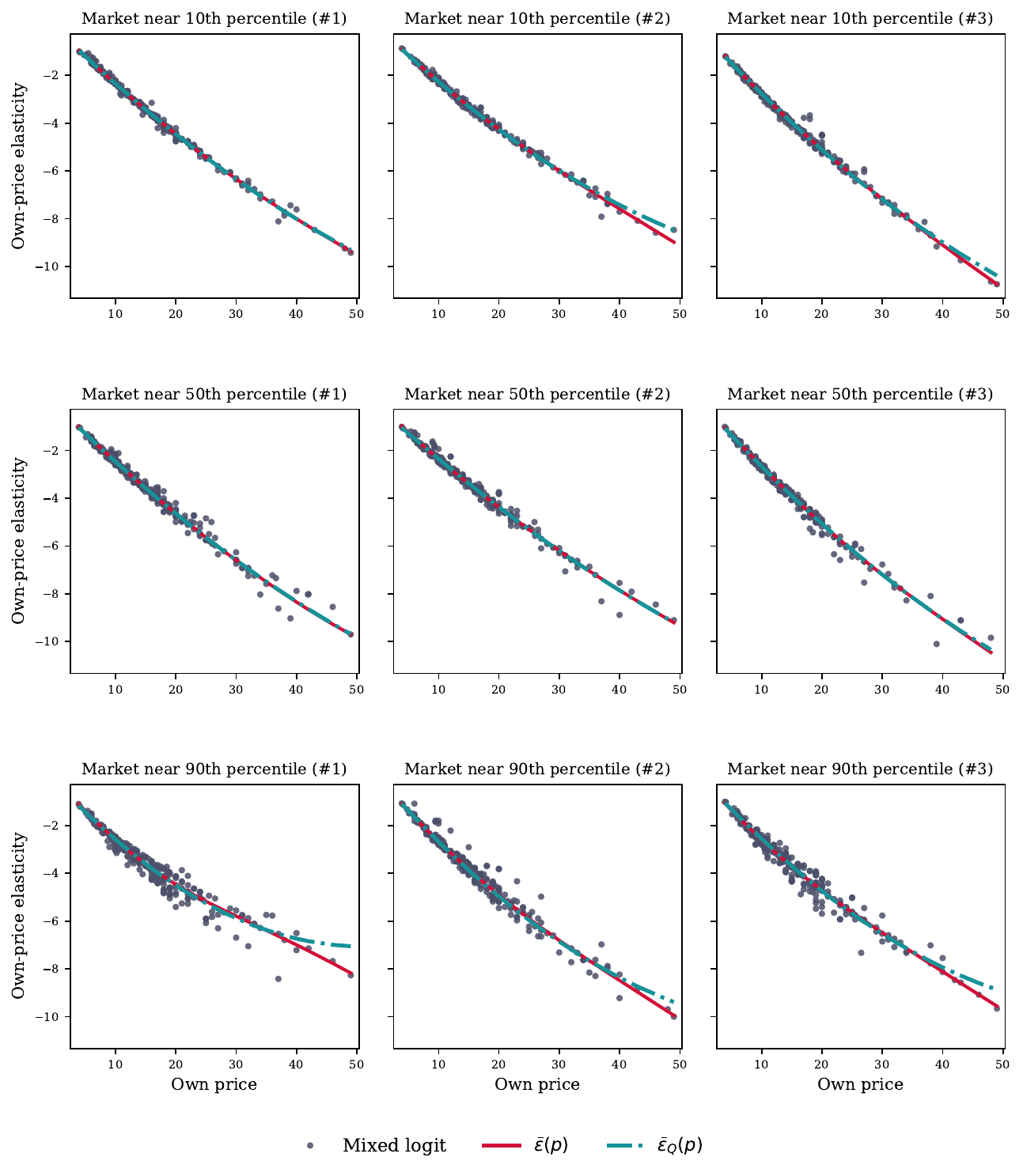}%
{fig:mst-nine-cell}%
{Elasticities for nine markets (liquor)}%
{%
  See notes for Figure \ref{fig:blp-nine-cell}.
}

\fig[0.93\textwidth][H]{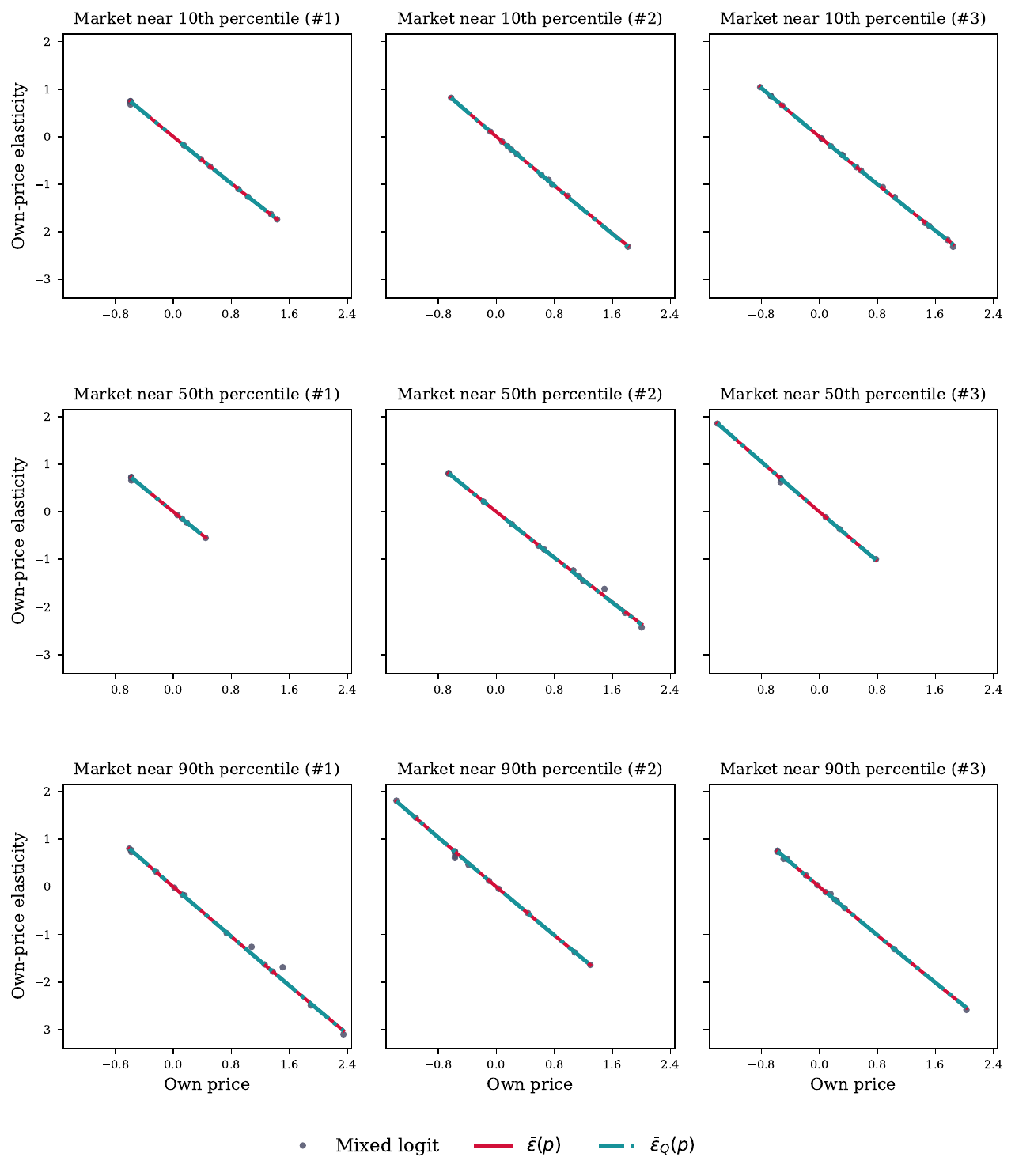}%
{fig:medicare-nine-cell}%
{Elasticities for nine markets (Medicare)}%
{%
  See notes for Figure \ref{fig:blp-nine-cell}.
}

\fig[0.93\textwidth][H]{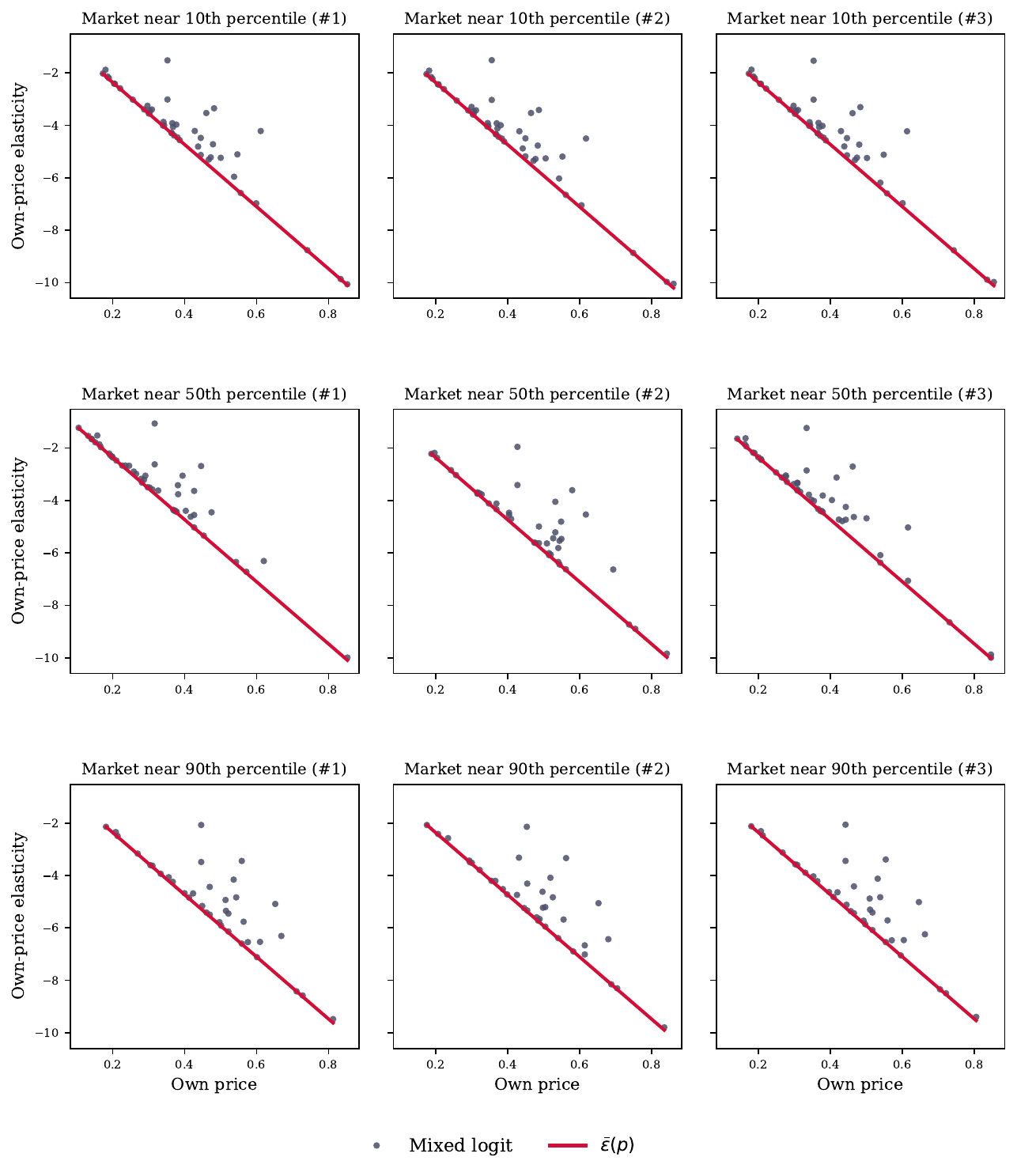}%
{fig:painkillers-nine-cell}%
{Elasticities for nine markets (painkillers)}%
{%
  See notes for Figure \ref{fig:blp-nine-cell}.
}

\fig[0.93\textwidth][H]{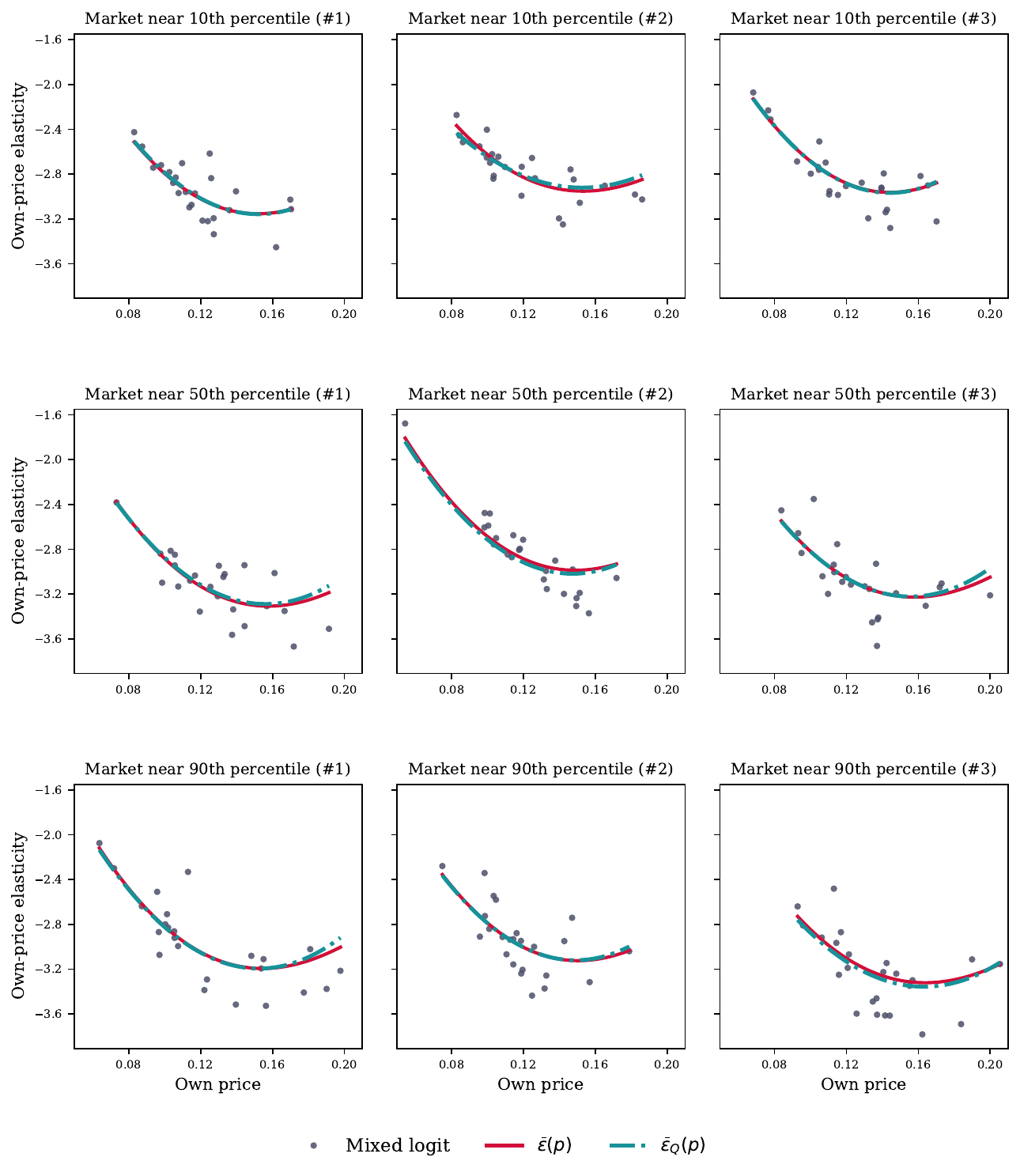}%
{fig:cereal-nine-cell}%
{Elasticities for nine markets (cereal)}%
{%
  Baseline cereal specification with independent random coefficients.
  See notes for Figure \ref{fig:blp-nine-cell}.
}

\tab[][\textwidth][t!]%
{exhibits/pricing_test/balance_toothpaste.tex}%
{tab:balance-toothpaste}%
{Balance tests for toothpastes in lines with three price variants}%
{%
  Each column reports a regression onto indicators for the assigned price variant.
  Each observation is a store-UPC pair.
  The sample is limited to products that are in lines with three price variants in the pricing test.
  Standard errors clustered by store cluster and product line in parentheses.
}

\tab[][\textwidth][t!]%
{exhibits/pricing_test/balance_toothpaste_price_fe.tex}%
{tab:balance-toothpaste-price}%
{Balance tests for all toothpastes}%
{%
  Each column reports a regression onto the assigned price, controlling for UPC fixed effects.
  Standard errors clustered by store cluster and product line in parentheses.
}

\tab[][\textwidth][t!]%
{exhibits/pricing_test/compliance_toothpaste.tex}%
{tab:compliance-toothpaste}%
{Compliance with the assigned toothpaste prices}%
{%
  For each of the $157$ products in the pricing test, we compute the share of
  stores whose average price over the test period equals the
  assigned price (up to a \$$0.005$ rounding tolerance) and the
  share of stores whose average price is within 1\% of the assigned price.
  The table reports percentiles of these two shares across products.
}

\tab[][\textwidth][t!]%
{exhibits/pricing_test/summary_toothpaste.tex}%
{tab:summary-toothpaste}%
{Summary statistics for toothpaste products}%
{%
  The 10th, 50th, and 90th percentiles of product-level statistics, calculated
  across store-weeks, for toothpaste products in the pre-test and test periods.
  Prices are measured in dollars per ounce and quantities in ounces.
}

\tab%
{exhibits/toothpaste/linear-iv-vs-blp/overid-test.tex}%
{tab:overid-test}%
{Specification tests for the toothpaste mixed logit models}%
{
  The first set of columns reports the percentage of products for which the product-specific t-test rejects at the 5\% level, using either an assumption of non-negative covariance between the estimators or a conservative Cauchy-Schwarz bound.
  The joint test is a Bonferroni test with test statistic given by the largest absolute t-statistic across products when using the conservative Cauchy-Schwarz bound.
  The p-value for this test is $J$ multiplied by the smallest single-product p-value.
  Panels B and C restrict the sample to products for which at least 80\% or 90\% of stores posted a price within \$$0.005$ of the assigned price.
}

\clearpage
\putunitbibliography[Supplemental References]{logit}
\end{bibunit}
\end{document}